%% file: main.tex
\documentclass[pdflatex,sn-basic]{sn-jnl}

\usepackage[T1]{fontenc}
\usepackage{amsmath,amssymb}
\usepackage{graphicx}
\usepackage{xcolor}
\usepackage{booktabs}
\usepackage{array}
\usepackage{microtype}

\usepackage{tikz}
\usetikzlibrary{arrows.meta,calc,patterns,positioning}
\usepackage{pgfplots}
\pgfplotsset{compat=1.18}

\definecolor{figblue}{RGB}{0,84,150}
\definecolor{figorange}{RGB}{190,85,0}
\definecolor{figgrey}{gray}{0.62}
\definecolor{figpale}{gray}{0.86}

\newcolumntype{L}[1]{>{\raggedright\arraybackslash}p{#1}}

\input{macros}

\theoremstyle{thmstyleone}
\newtheorem{theorem}{Theorem}[section]
\newtheorem{lemma}[theorem]{Lemma}
\newtheorem{proposition}[theorem]{Proposition}
\theoremstyle{thmstylethree}
\newtheorem{definition}[theorem]{Definition}

\makeatletter
\def\pgfutil@raggedright{\raggedright\parfillskip=0pt plus 1fil\relax}
\makeatother

\hypersetup{pdftitle={Reproducing A007764 and Extending Two Hamiltonian
  Sequences: An Out-of-Core Frontier Sweep with an Integrity Layer},
  pdfauthor={Keita Morisaki}}

\begin{document}

\title[Reproducing \seq{A007764} and Extending Two Hamiltonian Sequences]%
      {Reproducing \seq{A007764} and Extending Two Hamiltonian Sequences: An
       Out-of-Core Frontier Sweep with an Integrity Layer}

\author*[1]{\fnm{Keita} \sur{Morisaki}}\email{kmta1236@gmail.com}
\affil*[1]{\orgname{Independent researcher}, \orgaddress{\country{Japan}}}

\abstract{\input{sections/abstract}}


\maketitle

\input{sections/introduction}
\input{sections/notation}
\input{sections/background}
\input{sections/engine}
\input{sections/integrity}
\input{sections/variants}
\input{sections/results}
\input{sections/comparison}
\input{sections/discussion}
\input{sections/conclusion}

\backmatter

\section*{Declarations}

\bmhead{Funding}
No external funding was received.  The author paid for the rented servers and
cloud machines.  Part of the cloud cost was covered by the monthly cloud credit
that comes with a personal Google AI subscription.

\bmhead{Competing interests}
The author declares no competing interests.

\bmhead{Ethics approval and consent to participate}
Not applicable.

\bmhead{Consent for publication}
Not applicable.

\bmhead{Data availability}
The residues, manifests, attestations and logs of every finished campaign, and the data
behind every table and figure, are in the repository this paper was built from,
\url{https://github.com/k1832/saw-grid-counts}, archived at
\url{https://doi.org/10.5281/zenodo.25129602} (Section~\ref{sec:repro}).

\bmhead{Materials availability}
Not applicable.

\bmhead{Code availability}
All programs of Table~\ref{tab:programs} are in the same repository
(Section~\ref{sec:repro}).

\bmhead{Author contributions}
The paper has one author, who directed all of the work and is responsible for
it.  Section~\ref{sec:ai-use} describes the support of AI tools.

\bmhead{AI Use Declaration}
Generative AI tools were used in the research and in writing this paper, as
Section~\ref{sec:ai-use} describes.  The author takes full responsibility for
the content.

\begin{appendices}
\input{sections/appendix-glue}
\end{appendices}

\bibliography{refs}

\end{document}

%% file: macros.tex
\newif\ifdraftmode
\draftmodefalse

\newcommand{\Ncells}{N}                 %
\newcommand{\nverts}{n}                 %
\newcommand{\fw}{w}                     %
\newcommand{\Motz}[1]{M_{#1}}           %
\newcommand{\statespace}[1]{S(#1)}      %
\newcommand{\sawcount}[1]{a(#1)}        %
\newcommand{\growth}{\lambda}           %

\newcommand{\lanes}{k}                  %
\newcommand{\rnsrange}{R}               %
\newcommand{\truevalue}{V}              %

\newcommand{\splitcol}{j}               %

\newcommand{\seq}[1]{\textsc{#1}}

%% file: sections/abstract.tex
Counting self-avoiding walks between opposite corners of a square grid is a
standard test of exact enumeration.  The counts form \seq{A007764} of the
On-Line Encyclopedia of Integer Sequences.  Those at 26 and 27 vertices per
side were computed in 2013, the smaller on a server with 1.5\,TB of memory.
Two larger ones followed in December 2026.

To our knowledge, we report the first independent reproductions of the 2013
terms, the smaller on rented 64\,GB machines and the larger on a 128\,GB
server.  Each, computed modulo twenty primes, matches the
published value.  Our first technique, an out-of-core sweep built on an
invariant of earlier programs, keeps its count array on disk,
with contiguous reads and writes in two phases per row.  The second is
an integrity layer with a stated fault model and a measured detection cost.
It chains hashes of each phase's output, rechecks them on read-back,
re-executes randomly sampled work units at 1 to 2\% of wall clock, and uses
two more primes than the value needs.  These locate a wrong remainder modulo
one prime if no other is wrong and enough primes were fixed
in advance.

The sweep also gives four Hamiltonian terms new to our
knowledge: three of corner-to-corner paths, in memory on a 64\,GB desktop with
no hash chains or re-execution, and one of cycles, on disk on a second
server.  A separately written Hamiltonian program confirms two path terms
modulo two primes.  The other two terms rest on the engine alone.

%% file: sections/introduction.tex
\section{Introduction}
\label{sec:intro}

\subsection{A three-by-three grid, and why listing walks does not scale}

Take a grid of $3 \times 3$ vertices.  A self-avoiding walk from the
top-left corner to the bottom-right corner (the start corner and the end
corner) is a path along grid edges that never visits a vertex twice.  There are
twelve of them.  On a grid of $27 \times 27$ vertices, the largest in this
paper, their number has 164 digits, so no method that touches
one walk at a time can finish.

A sweep of the grid does scale.  It visits the vertices row by row, left to
right, and decides the grid edges as it goes.  The vertices that separate the
visited part from the unvisited part form the \emph{frontier}, three vertices
wide on the $3 \times 3$ grid.  The edges taken so far form a \emph{partial
drawing}, with no cycle and no vertex of degree above two
(Table~\ref{tab:vocabulary}).  Each connected piece of it with an edge is a
\emph{partial path}, and a frontier vertex at the end of one is a \emph{loose
end}.

The unvisited part needs to know which frontier vertices are loose ends and
which loose end is \emph{joined} to which, as the two ends of one partial
path.  That summary, with one detail that Section~\ref{sec:background} adds,
is a \emph{frontier state}.  Partial drawings with the same frontier state can be completed in the same ways, so
their counts can be added and the drawings thrown away.

On the $3 \times 3$ grid there are seven frontier states against twelve
walks, little gain.  On the $27 \times 27$ grid there are
$1.8 \times 10^{11}$ frontier states against about $1.7 \times 10^{163}$ walks.
The counts, one per frontier state, form the \emph{count array}.  Applying one
edge decision to every frontier state is a \emph{layer}, and each layer reads
the whole count array once.  Two questions remain hard at that size: where to
keep a count array of terabytes, and how to know that the arithmetic on it is
right.  They are the subject of this paper.

\subsection{Why reproduce the 2013 terms, and why the evidence behind them is thin}

The walk counts form sequence \seq{A007764} of the On-Line Encyclopedia of
Integer Sequences, the sequence database~\citep{oeis:A007764}.  We write
$\sawcount{\nverts}$ for the term at $\nverts$ vertices per side.  Exact terms
are the data for a fitted growth law: the counts are believed to grow like
$\growth^{\Ncells^2+b\Ncells+c}\Ncells^{g}$, where $\Ncells = \nverts - 1$ is
the number of cells per side, and the shape and its constants,
$\growth = 1.7445498$ and three more, $b$, $c$ and $g$, were fitted to the
known terms and to further terms extrapolated from them~\citep{guttmann2022domain}.  The
fit estimates the bit length of a term before it is computed, which
Section~\ref{sec:integrity} uses to size a computation of a new term.

From 2013 until December 2026 the sequence gained no term.  As far as we
can determine, before this work the largest term of that period,
$\sawcount{27}$, had been computed only once.  Recomputing it on modest current hardware shows how far such hardware can push
exact enumeration, and gives the published value an independent check.  Our
program, the \emph{engine}, also counts Hamiltonian paths and cycles, those
that visit every vertex~\citep{oeis:A001184,oeis:A003763}, after small changes
to its \emph{transition rule}, the rule that gives each frontier state's
successors (Appendix~\ref{app:rule} writes it out), and we report new terms
of both.

According to the database entry and its revision
history~\citep{oeis:A007764,oeis:A007764history}, the terms up to
$\sawcount{12}$ were computed by Van Rosendale in 1981 and $\sawcount{13}$ by
Knuth in 1995, and \citet{bousquetmelou2005saw} extended the sequence to
$\sawcount{20}$.  Iwashita, Kawahara and Minato computed $\sawcount{21}$ and
$\sawcount{22}$ in 2012~\citep{iwashita2012zdd}.  Spaans computed
$\sawcount{23}$ to $\sawcount{25}$ with an independent program that was never
written up~\citep{spaans2013}.  Iwashita and colleagues computed the next
two, $\sawcount{26}$ and $\sawcount{27}$, and released their
program~\citep{ggcount}.  Their technical report, the 2013
report~\citep{iwashita2013grid}, describes the smaller computation, on 30
cores of a server with 1.5\,TB of memory.  The database credits the larger
term to Iwashita.  One trial run toward it, on the same machine, used
1.4\,TB of memory, and the report projected three weeks for the whole.  The
larger term reached the sequence database nearly seven months after the
report, and as far as we can determine it was never written up.
\citet{guttmann2022domain} later wrote their own version of the report's
method and counted walks spanning a square and polygons crossing it on grids of up to 27 vertices per
side, but for \seq{A007764} itself they analysed the published terms and do
not report recomputing them.  In December 2026, after our campaigns had
finished, Fujiishi added $\sawcount{28}$, computed on graphics processors that
held the whole count array in their own memory, and with Hamada
$\sawcount{29}$~\citep{fujiishi2026,oeis:A007764}.  Section~\ref{sec:comparison} compares that work
with ours.

The 2013 report's only correctness argument is that earlier terms were
recomputed and matched.  As in the other lattice enumerations we surveyed, the
released program computes each count modulo several numbers, no two with a
common factor, the \emph{moduli}, and rebuilds the value from the remainders,
the \emph{residues}.  Its moduli are not all prime, while ours are.  Its driver adds a
mechanism the report does not mention: it computes one modulus more than its
upper bound on the value needs, and prints the value each time an added modulus
leaves the reconstruction unchanged.  One redundant modulus can notice a wrong
residue but not say which one.  To our
knowledge, before our campaigns no other program had recomputed
$\sawcount{27}$, and its 2013 computation had no released data or logs for
others to check.  Until then, the public evidence for $\sawcount{27}$ was a
164-digit decimal number in a table of values.

As far as we can determine, publishing a record with no data or logs is
common practice rather than an oversight, and $\sawcount{28}$, released in
December 2026 with its program, residues and log, is a recent exception
(Section~\ref{sec:comparison}).
Scale is the reason to change that practice.  On
consumer hardware such as our desktop, a computation of this size would stream
hundreds of terabytes through memory without error-correcting codes over
several weeks, and a field study of a large server fleet found memory error
rates orders of magnitude higher than previously
reported~\citep{schroeder2009dram}.  Our computations of $\sawcount{26}$,
$\sawcount{27}$ and the new Hamiltonian cycle count ran on rented machines
that have error-correcting memory, by our own reading for the $\sawcount{27}$
server and by the providers' statements for the others (Table~\ref{tab:ecc}).
That memory does not protect against processors that compute wrong results,
sometimes reproducibly, at low but not negligible
rates~\citep{dixit2021sdc,hochschild2021cores,wang2023sdc}, or against storage
that corrupts data silently~\citep{bairavasundaram2008corruption}.

One remedy is to run the computation twice and compare.  That doubles the
cost, and on the same hardware it is not sound, because two executions of the
same program can agree and both be wrong.  Distributed prime searches such as
the Great Internet Mersenne Prime Search (GIMPS) instead pair a cheap check
inside the computation with a proof that is checked far faster than a second
computation (\citealp{gimps:math}; Section~\ref{sec:integrity}).  We bring the
in-computation half of that pattern to combinatorial enumeration.

Their check does not carry over to our sweep, and we implemented none of the
checksums that do (Section~\ref{sec:integrity} estimates their costs).
Instead, we re-execute a random sample of the work and compare the two
results, which we call \emph{spot-check re-execution}.  It runs on the same
hardware, so it shares the weakness of running twice.  Residues computed on
different machines, as for $\sawcount{26}$, address that weakness.  Residues
all computed on one machine, as for $\sawcount{27}$ and the new Hamiltonian
cycle count, do not.  For $\sawcount{27}$ the published value, which a
different program computed on different hardware, is an external check.

\subsection{Contributions}

A \emph{pass} is one sweep of the grid carrying one or two residues, a
\emph{campaign} is the set of passes that compute one term, and a
\emph{transition} is one edge decision applied to one frontier state
(Section~\ref{sec:notation} lists all fixed terms).

\begin{enumerate}
\item \textbf{To our knowledge, the first independent reproductions of
  $\sawcount{26}$ and $\sawcount{27}$} (Section~\ref{sec:results}), finished
  in September and October 2026.  They are
  independent in code, hardware and arithmetic.  The engine follows the
  method of the 2013 report, which Section~\ref{sec:report2013} credits.
\item \textbf{Four new terms of two Hamiltonian sequences}
  (Section~\ref{sec:results}): three of Hamiltonian paths between opposite
  corners and one of Hamiltonian cycles.  The engine computes the path counts
  after two changes to its transition rule, and the cycle counts after a third
  change and different bookkeeping (Section~\ref{sec:variants}).  At every
  published size we computed, it matches the published value: exactly at small
  sizes, and modulo one or more primes at larger ones.
\item \textbf{A sweep that keeps its count array on disk}
  (Section~\ref{sec:engine}).  It builds on an invariant that earlier
  programs
  use~\citep{conway1993algebraic,jensen2003parallel,guttmann2022domain}: a layer can change whether
  a frontier vertex is a loose end only at the vertices its edge touches.
  \citet{conway1993algebraic} already proposed and tested a scheme that uses it
  to keep the count array on disk, read and written in order once for every
  vertex added.  We
  process each grid row in two \emph{phases}, over the columns left of a fixed
  \emph{split column} and over the rest.  In each phase the states fall into
  groups that no layer of the phase moves a state out of, and the array is ordered so that every read and
  every write is contiguous and no reshuffling step is needed.  We call this
  the \emph{disk schedule}.  It reads and writes the array twice per grid row
  instead of once per vertex.  The engine's count of bytes written per pass
  equals a formula, eq.~\eqref{eq:iobudget}, and the drives' own counters on
  one server read 0.995 times that count.
\item \textbf{An integrity layer with a stated fault model and a measured
  detection cost} (Section~\ref{sec:integrity}).  Each pass keeps a
  \emph{manifest}, a file of hash-chained lines that records \emph{digests},
  cryptographic hashes, of the bytes each phase writes.  The phase that reads
  those bytes recomputes their digests (\emph{read-back digests}).
  Spot-check re-execution repeats randomly sampled units of work.  Redundant
  moduli locate a single wrong residue if the value is below the provisioned
  range and no other residue is wrong.  We treat a located verdict as an
  instruction to rerun that pass and do not accept the corrected value.
  Table~\ref{tab:mechanisms} states which of these four mechanisms catches
  which fault, and Section~\ref{sec:discussion} what the integrity layer leaves
  open.
\item \textbf{A costed account of the half-grid alternative}
  (Section~\ref{sec:discussion}).  It cuts the grid across the middle into a
  top part and a bottom part and combines the two parts' count arrays at the
  cut, the \emph{boundary vectors}.  The \emph{joining step}, which combines
  the two vectors, pairs top and bottom frontier states that hold loose ends in
  the same positions.  After preliminary experiments, \citet{iwashita2013grid}
  judged that the alternative ``might be at a disadvantage'' in running time,
  without publishing numbers.  We state and prove which pairs the joining step
  must count, and we supply the numbers.  Done pair by pair, at $\sawcount{28}$
  the joining step would cost about three orders of magnitude more than the cut
  saves, and by our count a faster evaluation still costs about 28 times what the
  cut saves.
  We state as open whether the joining step can be made near-linear in the
  number of states that share one \emph{occupancy pattern}, one such set of
  positions (Section~\ref{sec:halfgrid}).
\end{enumerate}

\subsection{What we claim}

$\sawcount{26}$ and $\sawcount{27}$ were both reconstructed from residues
modulo twenty primes and match the published values (Section~\ref{sec:results}).  For
$\sawcount{27}$ the value lies within a factor of one modulus of the largest
value for which a wrong residue can be located, so the reconstruction tool,
which rebuilds the value from the residues, warned.  As for every reproduced
term, the bound on the value that locating a wrong residue needs comes from
the published value (Section~\ref{sec:integrity}).  To our knowledge, no
other computation of a term of \seq{A007764}, including those of December 2026,
carried an in-computation integrity layer with a stated
fault model and a measured detection cost (Section~\ref{sec:comparison}).

To our knowledge none of the four Hamiltonian terms has been published
before.  Three are terms of \seq{A001184}, which counts Hamiltonian paths
between opposite corners, at 19, 21 and 23 vertices per side.  The separately
written Hamiltonian program (Table~\ref{tab:programs}) confirmed the first two
modulo two primes.  The third rests on the engine alone, because both attempts
at the same check were stopped before they finished.  The fourth is
\seq{A003763}(14), the number of Hamiltonian cycles on a grid of
$28 \times 28$ vertices.  It also rests on the engine alone, because the
separately written Hamiltonian program cannot hold that grid in memory.  For
these two terms the evidence covers hardware faults confined to one pass, but
neither a fault that the machine repeats nor a logic error in a Hamiltonian
rule that shows only on grids wider than those checked
(Section~\ref{sec:results}).  In the work we surveyed, each new record term
likewise came from a single program.

We do not prove that our value is correct.  The integrity layer is built to
detect, with high probability, a random fault that changes the value, mainly
through the redundant moduli.  We measure its cost, not its detection probability
(Section~\ref{sec:discussion}).  Some computational results come with a
stronger guarantee: a proof checked by a separate, formally verified
program~\citep{bryant2023cpog} or by a proof assistant~\citep{bbchallenge2025bb5}.
Ours does not.

We claim no component of the integrity layer as new.  Chaining hashes, so
that each link carries a hash of the one before, goes back at least to
\citet[Sec.~5.1]{haber1991timestamp}.  Computing with more moduli than the value needs, so that errors
can be detected, has been studied since the 1960s as the redundant residue
number system~\citep{watson1966selfchecked,mandelbaum1972residue,barsi1973rrns},
and its theory is standard~\citep{krishna1992rrns}.  In the work we surveyed,
moduli serve mainly for precision~\citep{clisby2012transfer}, and where redundant moduli appear, in
\citet[Sec.~4]{pettersson2014hamiltonian}, in the released driver of the
2013 program~\citep{ggcount} and in the December 2026
computations~\citep{fujiishi2026}, they detect a wrong residue and do not locate one.
Our claim is the systematic use of that redundancy: moduli fixed in advance
from the bit length of the value, obtained independently before the campaign, stated hypotheses
under which a wrong residue is located, and a reconstruction tool that
reports the verdict.  We also claim its combination with the other mechanisms,
the cost measurement, and its application to a kind of computation in which,
in the work we surveyed, no such combination or measurement has been reported.

\subsection{Summary of claims}

Table~\ref{tab:scoreboard} gives, for each result, how the arithmetic was
done, where the count array lived, and whether the claim is proven, measured
or predicted.

\begin{table}[t]
\caption{Summary of claims.  Grid sizes are in vertices per side.
``Proven'' means a proof here or in a cited source, ``conditional'' that it
assumes stated hypotheses, ``measured'' an instrumented execution, ``predicted''
an extrapolation from the fitted growth law, and ``derived'' a figure computed
from exact counts of frontier states without running the step it describes.
``Matches the published value'' means as an integer or modulo every prime
used.  ``Confirmed'' means that the separately written Hamiltonian program
(Table~\ref{tab:programs}) computed the same value modulo two primes, and
``engine alone'' that only the engine has computed it.  The test machine is
the hosted machine that runs the test suite on every change pushed to the
repository.}
\label{tab:scoreboard}
\footnotesize
\setlength{\tabcolsep}{3pt}
\begin{tabular}{@{}L{132pt}L{46pt}L{40pt}L{84pt}L{40pt}@{}}
\toprule
Quantity & Arithmetic & Array lives & Status & Machine \\
\midrule
Number of frontier states, the state-count formula, eq.~\eqref{eq:statespace}
  & --- & --- & proven & --- \\
Bytes written per pass, the write formula, eq.~\eqref{eq:iobudget}
  & --- & disk & proven.  The engine's count equals it, and
  drive counters measured 0.995 of it & desktop, rented \\
$\sawcount{2}$ to $\sawcount{14}$, the test suite
  & exact & memory & measured & test machine, desktop \\
$\sawcount{24}$
  & residues & memory & measured & desktop \\
$\sawcount{25}$
  & residues & disk & measured & desktop \\
$\sawcount{26}$, reproduction
  & residues & disk & measured, matches the published value & rented \\
$\sawcount{27}$, reproduction
  & residues & disk & measured, matches the published value & rented \\
Size of $\sawcount{28}$ from the growth law
  of~\citet{guttmann2022domain}, $\log_{10} = 176.039$, so 177 digits
  & --- & --- & predicted.  The published value has $\log_{10} = 176.0385$ & --- \\
New \seq{A001184} terms
  & residues & memory & measured, two confirmed, one engine alone & desktop \\
\seq{A003763} reproductions
  & residues & memory & measured, matches the published value & desktop \\
New \seq{A003763} term, 28 vertices per side
  & residues & disk & measured, engine alone & rented \\
Location of one wrong residue
  & residues & --- & proven, conditional & --- \\
Detection cost, 1 to 2\% of wall clock
  & residues & disk & measured & desktop, rented \\
Joining lemma, Lemma~\ref{lem:glue}
  & --- & --- & proven, App.~\ref{app:glue}; a count read off the sweep also
  needs property (S), that the sweep counts partial drawings correctly, which
  is unproved and checked state by state at small sizes & --- \\
Cost of the joining step, pair by pair and by a faster evaluation
  & --- & --- & derived & --- \\
Read and write rates per phase, Table~\ref{tab:ioclass}
  & residues & disk & measured & rented \\
Reading overlapped with computing, Sec.~\ref{sec:overlap}
  & residues & disk & measured & desktop, rented \\
Injected faults caught, Table~\ref{tab:tamper}
  & residues & disk & measured & desktop \\
\bottomrule
\end{tabular}
\end{table}

%% file: sections/notation.tex
\section{Notation and terminology}
\label{sec:notation}

We write $\sawcount{\nverts}$ for the published term at $\nverts$ vertices per
side, the index the sequence database and this paper use.  The largest term we
compute, $\sawcount{27}$, is a grid of $27 \times 27$ vertices, and
$\sawcount{28}$, which we size but did not compute, is a grid of
$28 \times 28$ vertices.  The engine's size parameter is the number of
\emph{cells} per side, $\Ncells = \nverts - 1$, and $\Ncells$ appears here only in the fitted growth
law.

Table~\ref{tab:notation} lists the symbols, and Table~\ref{tab:vocabulary} the
words used in one fixed sense.  A \emph{Motzkin number} $\Motz{\ell}$ counts the
paths of $\ell$ steps, each up, down or level, that start and end at height
zero and never go below it.  Differences of Motzkin numbers count the frontier
states (Section~\ref{sec:background}).  A \emph{minimal perfect hash} maps a
known finite set onto $0, 1, \ldots$ up to one less than the size of the set,
with no collisions and no gaps.

\begin{table}[t]
\caption{Symbols.  The last column gives the value at $\sawcount{28}$, as a
reference for scale.  For $\lanes$, it gives the $20 + 2$ moduli planned while
$\sawcount{28}$ was a new term.  Now that $\sawcount{28}$ is published,
$19 + 2$ suffice (Section~\ref{sec:threats}).  A dash
means the symbol has no single value there.}
\label{tab:notation}
\small
\begin{tabular}{@{}lL{166pt}ll@{}}
\toprule
Symbol & Meaning & Introduced in & At $\sawcount{28}$ \\
\midrule
$\nverts$ & vertices per side, the published index & Sec.~\ref{sec:intro} & 28 \\
$\Ncells$ & cells per side, $\Ncells = \nverts - 1$ & Sec.~\ref{sec:intro} & 27 \\
$\fw$ & frontier width in slots, $\fw = \nverts$ & Sec.~\ref{sec:background} & 28 \\
$\sawcount{\nverts}$ & term $\nverts$ of \seq{A007764} & Sec.~\ref{sec:intro} & 177 digits \\
$\growth$ & growth constant of \seq{A007764} & Sec.~\ref{sec:intro} & $1.7445498$ \\
$b$, $c$, $g$ & further constants of the fitted growth law & Sec.~\ref{sec:intro} & --- \\
$\Motz{\ell}$ & the $\ell$th Motzkin number & Sec.~\ref{sec:notation} & --- \\
$\statespace{\nverts}$ & states a single layer operates on & Sec.~\ref{sec:background} & $5.207 \times 10^{11}$ \\
$\rho$ & ratio of the two state sets, eq.~\eqref{eq:iobudget} & Sec.~\ref{sec:engine} & $0.741$ \\
$\splitcol$ & split column between the two phases & Sec.~\ref{sec:engine} & 13 or 14 \\
$\lanes$ & prime moduli used for one term & Sec.~\ref{sec:integrity} & $20 + 2$ (planned) \\
$\rnsrange$ & the provisioned range, the product of the $\lanes - 2$ smallest moduli & Sec.~\ref{sec:integrity} & --- \\
$\truevalue$ & the value a campaign reconstructs & Sec.~\ref{sec:integrity} & $\sawcount{28}$ \\
$s$ & bytes per array entry & Sec.~\ref{sec:engine} & 4 or 8 \\
$B$ & bytes written per pass, eq.~\eqref{eq:iobudget} & Sec.~\ref{sec:engine} & 203\,TB at $s = 8$ \\
$m$ & middle row of the grid, Lemma~\ref{lem:glue} & Sec.~\ref{sec:discussion} & --- \\
$u$, $y$ & numbers of partial drawings by frontier state, Lemma~\ref{lem:glue}; the sweep computes them if it counts partial drawings correctly, property (S) of App.~\ref{app:glue} & Sec.~\ref{sec:discussion} & --- \\
$x$ & loop weight given to each cycle in the joining step & Sec.~\ref{sec:discussion} & --- \\
$h$ & number of loose ends in one occupancy pattern of the joining step & Sec.~\ref{sec:discussion} & --- \\
$C$ & number of frontier states on each side for one occupancy pattern & Sec.~\ref{sec:discussion} & --- \\
$\sigma$, $\tau$ & top state, and bottom state turned; $\bar\tau$ is its half turn & Sec.~\ref{sec:discussion} & --- \\
$i$ & index of \seq{A001184} and of \seq{A003763} & Sec.~\ref{sec:variants} & --- \\
$d$ & the constant in a modulus written $2^{31} - d$ & Sec.~\ref{sec:results} & --- \\
\bottomrule
\end{tabular}
\end{table}

\begin{table}[tp]
\caption{Vocabulary: words used in one fixed sense throughout the paper.  The
four groups describe the algorithm, the passes and the schedule on disk, the
integrity layer, and the joining lemma of Section~\ref{sec:discussion}.}
\label{tab:vocabulary}
\footnotesize
\setlength{\tabcolsep}{4pt}
\begin{tabular}{@{}L{82pt}L{278pt}@{}}
\toprule
Word & Meaning \\
\midrule
frontier & the vertices between the visited and unvisited parts, $\fw$ wide \\
partial drawing & a set of taken edges the sweep can still extend: no cycle, no degree above
  two, and degree 0 or 2 (1 at the start corner) at each vertex whose edges are all decided \\
partial path & a connected piece of a partial drawing with at least one edge \\
loose end & a frontier vertex of degree one, an end of a partial path.  Its slot holds a loose end \\
corner-linked end & the loose end whose partial path runs back to a corner \\
frontier state & which frontier vertices are loose ends, which are joined, and the blocked position; ``state'' for short.  In the joining lemma, without the blocked position \\
slot & one position of a frontier state, one per frontier vertex \\
free & said of a slot that does not hold a loose end \\
join & the pairing of the two loose ends of one partial path \\
blocked position & the one slot, if any, inside a partial path that can take no edge to its right (Fig.~\ref{fig:frontier}) \\
layer & one edge decision applied to all states \\
transition & one edge decision applied to one state \\
transition rule & for one edge decision, maps a state to its successor states and their counts \\
row & one grid row of the sweep, a fixed list of layers \\
sweep & processing the grid row by row, one layer at a time \\
count array & the flat array of counts, one per state \\
live states & the reachable states, those with a non-zero count \\
walk & used alone, a self-avoiding walk from the start corner to the end corner \\
state-count formula & equation~\eqref{eq:statespace}, the number of states a layer operates on \\
write formula & equation~\eqref{eq:iobudget}, the bytes a pass writes \\
\midrule
pass & one sweep carrying one or two residues, executed by one or more operating-system runs \\
campaign & the passes that together compute one term \\
disk schedule & the two-phase method of Section~\ref{sec:engine} for an array on disk \\
phase & a row's layers with edges left of $\splitcol$, plus the one crossing it (first phase), or the rest (second) \\
split column & the column $\splitcol$ that divides each row into its two phases \\
bucket & the states that share one prefix key, the loose-end bits left of $\splitcol$ \\
unit & the part of the array in memory at one time; the item of work \\
span & one contiguous read or write inside a unit: one bucket's share of it \\
occupancy pattern & which slots of a state hold a loose end \\
memory budget & the setting that caps the memory for unit buffers \\
\midrule
residue & the remainder of a count modulo one modulus \\
modulus & one of the primes a campaign computes modulo \\
redundant moduli & the two moduli beyond those the value needs \\
provisioned range & $\rnsrange$, the product of the $\lanes - 2$ smallest moduli \\
margin & the bit length of $\rnsrange$ less that of the value \\
provisioning rule & the rule that fixes the number of moduli before a campaign starts \\
reconstruction & rebuilding the value from its residues \\
spot-check re-execution & recomputing a randomly sampled unit and comparing the results \\
digest & a cryptographic hash of the bytes of one bucket a phase writes \\
read-back digest & the digest a phase recomputes from the bytes it reads and compares \\
manifest & the append-only, hash-chained file of a pass; one line is a manifest line \\
running hash & the hash a pass folds each phase's digests into; its last value is the final hash \\
attestation & the verifier's report on a finished pass (Section~\ref{sec:verifier}) \\
integrity layer & manifest, read-back digests, spot-check re-execution and redundant moduli \\
\midrule
top part, bottom part & the two edge sets into which Lemma~\ref{lem:glue} cuts the grid \\
top state, bottom state & the state on the middle row of the top part, and of the bottom part, turned \\
joining step & combining the count arrays of the top part and the bottom part \\
joining condition & conditions (J1) to (J3) of the joining lemma, Lemma~\ref{lem:glue} \\
legal pair & a top state and a bottom state that satisfy the joining condition \\
alternating sequence & the slots visited by following joins alternately in the two states \\
\bottomrule
\end{tabular}
\end{table}

%% file: sections/background.tex
\section{Background and prior work}
\label{sec:background}

\subsection{The sweep, and what a frontier state has to record}

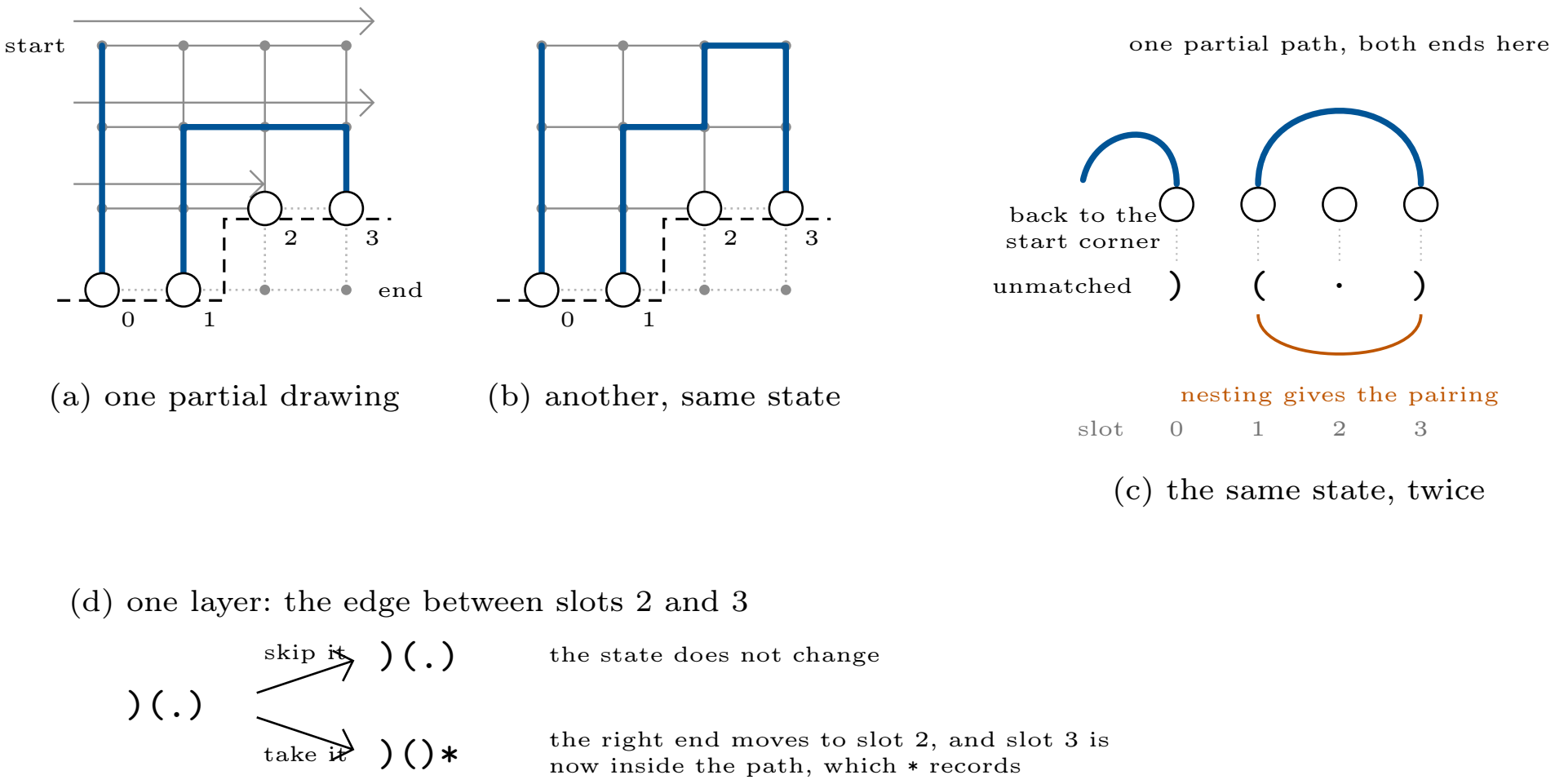
\begin{figure}[t]
\centering
\begin{tikzpicture}[
  x=6.6mm, y=6.6mm,
  decided/.style={black!45, line width=0.45pt},
  undecided/.style={black!28, line width=0.5pt, densely dotted},
  walk/.style={figblue, line width=1.4pt, line cap=round, line join=round},
  ring/.style={circle, draw=black, fill=white, inner sep=0pt,
               minimum size=2.7mm, line width=0.5pt},
  vdot/.style={circle, fill=black!45, inner sep=0pt, minimum size=0.85mm},
  cut/.style={black, densely dashed, line width=0.6pt},
  order/.style={black!45, line width=0.45pt, -{Straight Barb[length=1.1mm]}},
  lbl/.style={font=\footnotesize},
  tny/.style={font=\tiny},
  code/.style={font=\ttfamily\small},
  arrowto/.style={-{Straight Barb[length=1.3mm]}, line width=0.5pt}]

\begin{scope}
\begin{scope}[shift={(0,3)}, yscale=-1]

  \foreach \a/\b/\c/\d in {0/0/1/0, 1/0/2/0, 2/0/3/0,
                           0/1/1/1, 1/1/2/1, 2/1/3/1, 0/2/1/2, 1/2/2/2,
                           0/0/0/1, 1/0/1/1, 2/0/2/1, 3/0/3/1,
                           0/1/0/2, 1/1/1/2, 2/1/2/2, 3/1/3/2,
                           0/2/0/3, 1/2/1/3}
    \draw[decided] (\a,\b) -- (\c,\d);
  \foreach \a/\b/\c/\d in {2/2/3/2, 0/3/1/3, 1/3/2/3, 2/3/3/3,
                           2/2/2/3, 3/2/3/3}
    \draw[undecided] (\a,\b) -- (\c,\d);
  \foreach \x in {0,1,2,3} \foreach \y in {0,1,2,3} \node[vdot] at (\x,\y) {};
  \foreach \y in {0,1} \draw[order] (-0.35,\y-0.30) -- (3.35,\y-0.30);
  \draw[order] (-0.35,1.70) -- (2.00,1.70);
  \draw[walk] (0,0) -- (0,3);
  \draw[walk] (1,3) -- (1,1) -- (3,1) -- (3,2);
  \draw[cut] (-0.55,3.13) -- (1.5,3.13) -- (1.5,2.13) -- (3.55,2.13);
  \foreach \x/\y/\s in {0/3/0, 1/3/1, 2/2/2, 3/2/3} {
    \node[ring] at (\x,\y) {};
    \node[tny] at (\x+0.32,\y+0.36) {\s};}
  \node[tny, anchor=east] at (-0.25,0) {start};
    \node[tny, anchor=west] at (3.2,3) {end};
\end{scope}
  \node[lbl, anchor=north] at (1.5,-0.95) {(a) one partial drawing};
\end{scope}

\begin{scope}[shift={(5.4,0)}]
\begin{scope}[shift={(0,3)}, yscale=-1]

  \foreach \a/\b/\c/\d in {0/0/1/0, 1/0/2/0, 2/0/3/0,
                           0/1/1/1, 1/1/2/1, 2/1/3/1, 0/2/1/2, 1/2/2/2,
                           0/0/0/1, 1/0/1/1, 2/0/2/1, 3/0/3/1,
                           0/1/0/2, 1/1/1/2, 2/1/2/2, 3/1/3/2,
                           0/2/0/3, 1/2/1/3}
    \draw[decided] (\a,\b) -- (\c,\d);
  \foreach \a/\b/\c/\d in {2/2/3/2, 0/3/1/3, 1/3/2/3, 2/3/3/3,
                           2/2/2/3, 3/2/3/3}
    \draw[undecided] (\a,\b) -- (\c,\d);
  \foreach \x in {0,1,2,3} \foreach \y in {0,1,2,3} \node[vdot] at (\x,\y) {};
  \draw[walk] (0,0) -- (0,3);
  \draw[walk] (1,3) -- (1,1) -- (2,1) -- (2,0) -- (3,0) -- (3,2);
  \draw[cut] (-0.55,3.13) -- (1.5,3.13) -- (1.5,2.13) -- (3.55,2.13);
  \foreach \x/\y/\s in {0/3/0, 1/3/1, 2/2/2, 3/2/3} {
    \node[ring] at (\x,\y) {};
    \node[tny] at (\x+0.32,\y+0.36) {\s};}
  \end{scope}
  \node[lbl, anchor=north] at (1.5,-0.95) {(b) another, same state};
\end{scope}

\begin{scope}[shift={(13.2,1.05)}]
  \node[tny, anchor=south] at (2,1.65) {one partial path, both ends here};
  \draw[walk] (1,0.25) .. controls (1,1.45) and (3,1.45) .. (3,0.25);
  \draw[walk] (0,0.25) .. controls (0,1.1) and (-1.0,1.0) .. (-1.15,0.3);
  \node[tny, anchor=north, align=center, text width=17mm] at (-1.15,0.16)
    {back to the\\ start corner};
  \foreach \x in {0,1,2,3} \node[ring] at (\x,0) {};
  \foreach \x in {0,1,2,3} \draw[black!28, densely dotted] (\x,-0.3) -- (\x,-0.7);
  \foreach \x/\s in {0/{)}, 1/{(}, 2/{.}, 3/{)}}
    \node[code] at (\x,-1.0) {\s};
  \draw[figorange, line width=0.7pt]
    (1,-1.35) .. controls (1,-2.0) and (3,-2.0) .. (3,-1.35);
  \node[tny, figorange, anchor=north] at (2,-2.05) {nesting gives the pairing};
  \foreach \x in {0,1,2,3} \node[tny, black!55] at (\x,-2.75) {\x};
  \node[tny, black!55, anchor=east] at (-0.45,-2.75) {slot};
  \node[tny, anchor=east] at (-0.35,-1.0) {unmatched};
  \node[lbl, anchor=north] at (1.5,-3.15) {(c) the same state, twice};
\end{scope}

\begin{scope}[shift={(0,-4.8)}]
  \node[lbl, anchor=west] at (-0.6,0.95)
    {(d) one layer: the edge between slots 2 and 3};
  \node[code, anchor=west] at (0.1,-0.3) {)(.)};
  \draw[arrowto] (1.9,-0.15) -- (3.1,0.25);
  \draw[arrowto] (1.9,-0.45) -- (3.1,-0.85);
  \node[tny, anchor=south] at (2.5,0.02) {skip it};
  \node[tny, anchor=north] at (2.5,-0.62) {take it};
  \node[code, anchor=west] at (3.2,0.3) {)(.)};
  \node[code, anchor=west] at (3.2,-0.9) {)()*};
  \node[tny, anchor=west, text width=46mm] at (5.3,0.3)
    {the state does not change};
  \node[tny, anchor=west, text width=46mm] at (5.3,-0.9)
    {the right end moves to slot 2, and slot 3 is now inside the path, which
     \texttt{*} records};
\end{scope}
\end{tikzpicture}
\caption{A frontier state, and one layer applied to it, on a grid of
$4 \times 4$ vertices.  Panels (a) and (b) freeze the sweep at the same point,
with decided edges solid and undecided ones dotted.  The four ringed vertices
above the dashed line are the frontier.  The grey arrows give the sweep order and
stop at the edge that panel~(d) decides next.  The two
drawings differ but leave loose ends in the same slots, joined the same way, so
they have the same frontier state and their counts are added.  Four partial
drawings share this state here.  Panel (c) draws the state as its loose ends
and as the string the engine stores: \texttt{.} is a free slot, \texttt{(} a
left end and \texttt{)} a right end.  Nesting gives the pairing, so no partner
index is stored, and the corner-linked end is an unmatched right end.  Panel
(d) applies the next layer, one edge decision applied to every state, which
gives one successor per way to decide the edge.  In the second, \texttt{*}
marks the blocked position: slot 3 now has two edges.  Inside a row the marker
forbids the next horizontal edge.  Here slot 3 is the last column, which has
none.  Every state, string and count here was computed with the Python
prototype (Table~\ref{tab:programs}) and checked by enumerating all partial
drawings.}
\label{fig:frontier}
\end{figure}

The sweep visits the vertices row by row, starting from the row of the start
corner, and left to right within a row.  Papers on lattice enumeration call
such a sweep a transfer-matrix method~\citep{jensen2003parallel}.  Partway
along a row, the frontier is the vertices of the next row below the part of
the row already handled, followed by the vertices of the current row from the
sweep's position on (Figure~\ref{fig:frontier}(a), ringed).  It
is always $\fw = \nverts$ vertices wide.

A frontier state has one \emph{slot} per frontier vertex.  It records which
slots hold a loose end, and which loose ends are joined.  The one loose end
whose partial path runs back to the start corner has no partner on the
frontier.  We call it the \emph{corner-linked end}.

The \emph{blocked position} is the vertex at the sweep's position once the
edge that reached it has brought it to degree two, so that its next horizontal
edge must be left out.  It is the only frontier vertex with its left edge
decided and its right edge not, so a state has at most one.  A slot that does
not hold a loose end is \emph{free}: its vertex has degree zero, or two at the
blocked position.

For one edge decision, the \emph{transition rule} maps a frontier state to its
successor states and their counts (Figure~\ref{fig:frontier}(d)).  Two facts
keep the sweep cheap.  First, vertical edges are forced: the edge down
into a new row is present exactly when the vertex above it is a loose end, so
all branching comes from horizontal edges~\citep[Sec.~3.1]{iwashita2013grid}.

Second, partial paths in the plane cannot cross, so the joins nest like
brackets, and a state need not store which loose end goes with which.  Each
slot records one of four things: free and not blocked, a left end, a right
end, or the blocked position.  A left end opens a pair, and a right end either
closes one or is the corner-linked end.  Table~\ref{tab:rule} in
Appendix~\ref{app:rule} writes out the transition rule on these four symbols,
case by case.

\subsection{How many frontier states there are}

Because the joins nest, counting states becomes counting paths of up, down and
level steps, which the Motzkin numbers $\Motz{\ell}$ count
(Section~\ref{sec:notation}).  The states with no blocked position
number $\Motz{\nverts+1} - \Motz{\nverts}$, those with a blocked position,
which in a given layer can only be the slot at the sweep's position, number
$\Motz{\nverts} - \Motz{\nverts-1}$, and the set a layer operates on
has
\begin{equation}
\label{eq:statespace}
\statespace{\nverts} \;=\; \Motz{\nverts+1} - \Motz{\nverts-1}
\end{equation}
members~\citep[eq.~4]{iwashita2013grid}.  We call
equation~\eqref{eq:statespace} the \emph{state-count formula}.  It is exact
at every grid size, so the count array can be addressed by a minimal perfect
hash (Section~\ref{sec:report2013}) and a campaign sized without
extrapolating.  The formula is also a
correctness check.  The engine allocates exactly $\statespace{\nverts}$
entries, and the test suite checks for every engine version
(Section~\ref{sec:impl}) that its count of \emph{live states}, the states
that are reachable and so carry a non-zero count, reaches that number.  At $\nverts = 28$
the formula gives $5.207 \times 10^{11}$ states, and the log of the computation of
$\sawcount{28}$ published in December 2026 reports the same number,
520\,735\,012\,027~\citep{fujiishi2026}.

\begin{figure}[t]
\centering
\begin{tikzpicture}
\begin{axis}[
  name=main,
  width=0.86\linewidth, height=66mm,
  scale only axis,
  ymode=log,
  xmin=4.3, xmax=29.7, ymin=20, ymax=2e13,
  xlabel={$\nverts$, vertices per side},
  ylabel={frontier states $\statespace{\nverts}$ in one layer},
  xtick={5,8,11,14,17,20,23,26,29},
  ytick={1e2,1e4,1e6,1e8,1e10,1e12},
  yminorticks=false,
  tick label style={font=\footnotesize},
  label style={font=\footnotesize},
  legend style={font=\footnotesize, at={(0.5,-0.19)}, anchor=north,
                draw=black!30, fill=white, legend columns=2, column sep=7pt,
                row sep=1pt, inner sep=3pt},
  axis line style={black!60},
  tick style={black!60},
  clip=false]

  \draw[black!45, densely dashed] (axis cs:26,1e8) -- (axis cs:26,2e13);
  \node[font=\footnotesize, rotate=90, anchor=west, inner sep=1.5pt]
    at (axis cs:26,1.7e13) {\sawcount{26}};
  \draw[black!45, densely dashed] (axis cs:27,1e8) -- (axis cs:27,2e13);
  \node[font=\footnotesize, rotate=90, anchor=west, inner sep=1.5pt]
    at (axis cs:27,1.7e13) {\sawcount{27}};
  \draw[black!45, densely dashed] (axis cs:28,1e8) -- (axis cs:28,2e13);
  \node[font=\footnotesize, rotate=90, anchor=west, inner sep=1.5pt]
    at (axis cs:28,1.7e13) {\sawcount{28}};

  \draw[black!55, dashdotted] (axis cs:4.3,1.6e10) -- (axis cs:29.7,1.6e10);
  \node[font=\footnotesize, anchor=south west, inner sep=1.5pt]
    at (axis cs:5.0,1.75e10) {64\,GB of memory at 4 bytes an entry};
  \draw[black!55, dashdotted] (axis cs:4.3,5e11) -- (axis cs:29.7,5e11);
  \node[font=\footnotesize, anchor=south west, inner sep=1.5pt]
    at (axis cs:5.0,5.5e11) {2\,TB drive at 4 bytes an entry};

  \addplot[figblue, line width=0.9pt] table[x=n,y=states]
    {figures/statecounts-closed.dat};
  \addlegendentry{state-count formula, eq.~\eqref{eq:statespace}}
  \addplot[only marks, mark=*, mark size=1.25pt, figblue] table[x=n,y=states]
    {figures/statecounts-compact.dat};
  \addlegendentry{measured peak, two bits per slot}
  \addplot[only marks, mark=square, mark size=1.6pt, figorange, line width=0.6pt]
    table[x=n,y=states] {figures/statecounts-partner.dat};
  \addlegendentry{measured peak, partner index per slot}

  \node[figorange, font=\footnotesize, anchor=west, align=left]
    at (axis cs:11.6,300) {partner index per slot:\\
                           1.286 times the formula\\
                           at $\nverts=5$, 1.264 at $\nverts=18$};
  \draw[figorange, line width=0.5pt, -{Straight Barb[length=1.2mm]}]
    (axis cs:11.4,420) -- (axis cs:9.6,7000);
  \node[font=\footnotesize, anchor=east, inner sep=3pt]
    at (axis cs:25.8,1.6e12) {$\statespace{28} = 5.207 \times 10^{11}$};
\end{axis}

\begin{axis}[
  at={($(main.south east)+(-2mm,9mm)$)}, anchor=south east,
  width=36mm, height=19mm, scale only axis,
  xmin=4.3, xmax=29.7, ymin=2.4, ymax=2.95,
  xtick={5,17,29}, ytick={2.5,2.8},
  tick label style={font=\tiny}, label style={font=\tiny},
  title style={font=\tiny, yshift=-4pt, align=center},
  title={growth per added vertex per side,\\
         $\statespace{\nverts}/\statespace{\nverts-1}$},
  axis background/.style={fill=white}, axis line style={black!60},
  tick style={black!60}, yminorticks=false]
  \addplot[figblue, line width=0.7pt] table[x=n,y=ratio]
    {figures/statecounts-step.dat};
\end{axis}
\end{tikzpicture}
\caption{Frontier states against grid size.  The line is
the state-count formula, equation~\eqref{eq:statespace}, for 5 to 29 vertices
per side.  The filled circles are the peak numbers of live states the engine
reported at 5 to 24 vertices per side.  They lie on the line, so the engine
fills exactly the formula's state set.  The open squares are
the same peaks, measured up to $\nverts = 18$, for an encoding about 1.27 times
larger that stores a partner index in every slot instead of two bits.
The inset, the formula
divided by its value one size smaller, rises from 2.47 to 2.86.  It is the
factor by which one more vertex per side multiplies storage and the work of
each layer.  Running time grows faster, because the number of layers grows
too.}
\label{fig:growth}
\end{figure}
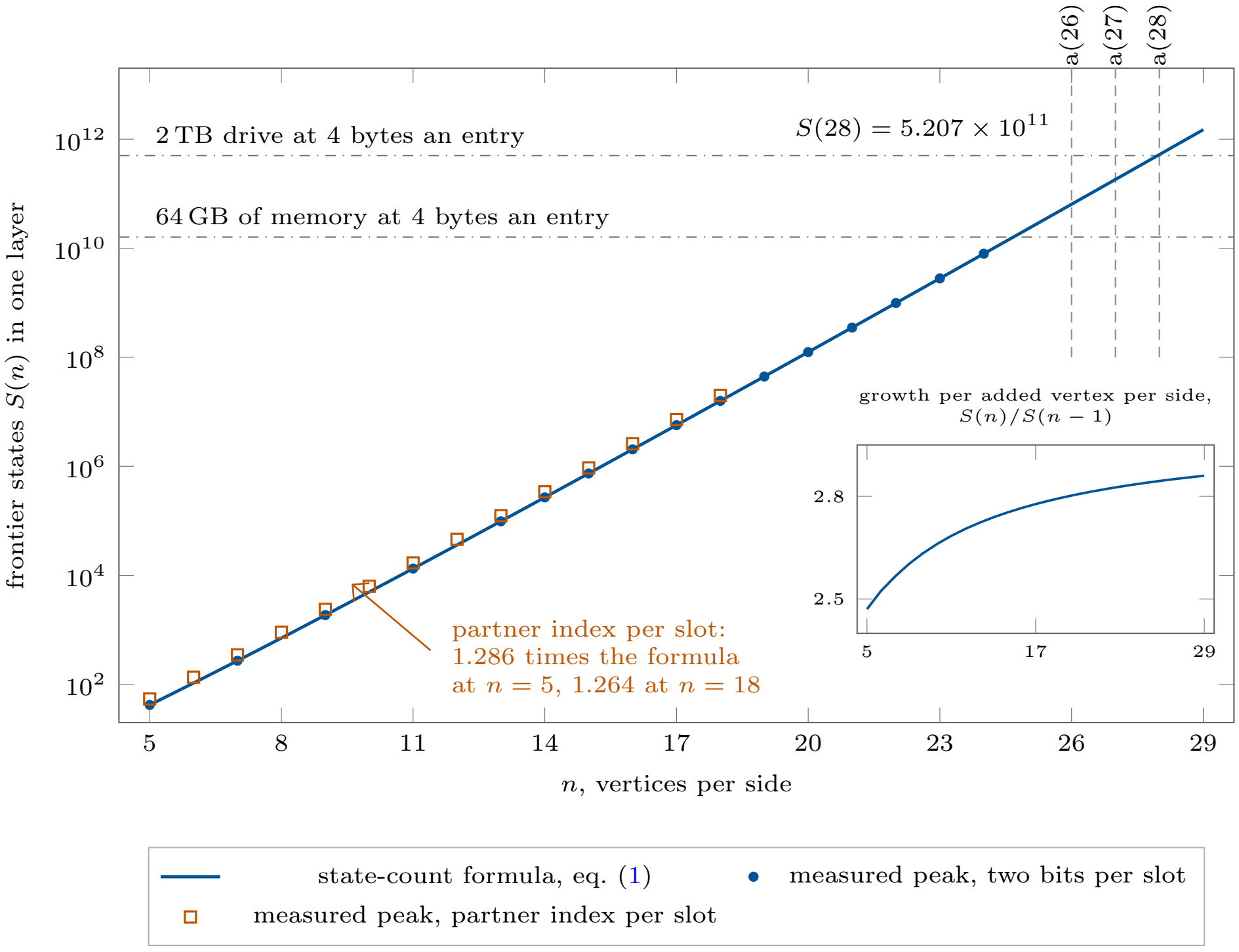

\subsection{The 2013 computation}
\label{sec:report2013}

The method of \citet{iwashita2013grid} descends from Knuth's
procedure for enumerating the paths between two vertices of a
graph~\citep[Sec.~7.1.4, exercise~225]{knuth2011taocp4a}, which their earlier
report~\citep{iwashita2012zdd} turned from building a decision diagram, a
compressed representation of a family of sets, into a direct count.

The 2013 report documents its computation of $\sawcount{26}$ on 30 cores of a
server with 1.5\,TB of memory, and one trial computation toward
$\sawcount{27}$ on the same machine, both with the array in memory
(Table~\ref{tab:comparison}).  Every memory figure in the report equals the
state-count formula times the size of one array entry, to within rounding,
which is how we checked our reading of their design.

The engine uses four ideas of the report, the second only when the array is in
memory.
\begin{enumerate}
\item Because the state-count formula is exact, a flat array addressed by a
  minimal perfect hash can replace a hash table, with no keys stored beside the
  counts.  The report computes the hash as two table lookups, one per half of
  the state string.
\item The states with and without a blocked position can share one array, so
  the sweep updates in place instead of writing a second copy.
\item States can be enumerated without being stored, from a small table of
  half-states, the possible left and right halves of a state string.
\item States can be grouped by the bits that a given layer cannot change, so
  threads can process the groups in parallel without coordination.
\end{enumerate}
The fourth idea predates the report.  It rests on an invariant, that a layer
can change whether a slot holds a loose end only at the slots its edge touches
(Section~\ref{sec:inmemory}).  \citet[Sec.~4]{conway1993algebraic} proposed grouping
the states by it to keep the array on disk in nearly sequential order, and to
split the work between processors.  They tested the disk scheme but did not
use it.  Jensen's parallel
algorithm~\citep{jensen2003parallel} and the program of
\citet{guttmann2022domain} rest on it too, and redistribute the data between
processors or cores twice per column.  Section~\ref{sec:engine} applies it to
an array on disk with two traversals per grid row and no redistribution.

\subsection{Where the half-grid alternative comes from}
\label{sec:halfgrid-origin}

Cutting the grid across the middle, sweeping the two parts, and combining
their boundary vectors, the count arrays at the cut, is an old idea of
uncertain origin, and we do not claim it.  For this
problem, Section~6.2 of the 2013 report~\citep{iwashita2013grid} describes it,
rotating the bottom part by half a turn so that one sweep serves both parts.
The report notes that it halves the memory, because the counts need only half as many bits, and judges
that it ``might be at a disadvantage'' in running time, because in preliminary
experiments the joining step, which combines the two vectors, grew faster with
grid size than the sweep.  The report gives the joining condition by one
example, on a grid with an even number of vertices per side cut between two
rows.  Section~\ref{sec:halfgrid} and Appendix~\ref{app:glue} state the
condition, prove it for both odd and even numbers of vertices per side, with a
cut through the middle row when the number is odd, and give the costs.

Neither the series-analysis papers~\citep{bousquetmelou2005saw,guttmann2022domain}
nor Jensen's parallel algorithm~\citep{jensen2003parallel} cuts the grid.  They
sweep the whole lattice, and Jensen's algorithm splits the states of one sweep
between processors.  The series-analysis papers base their method on the
transfer-matrix method for walks of \citet{conway1993algebraic}, which
advances a cross-section line through a strip one vertex at a time and
combines strips by algebraic relations between their generating functions,
not through boundary vectors.  Conway's survey of
dynamic-programming and transfer-matrix techniques~\citep{conway2017design}
catalogues optimisations of these techniques at length, and a recent implementation
paper~\citep{kauers2022gerrymander} has a section on them, yet neither
describes such a cut.  Both omissions are weak evidence that this line of work does not cut the
grid.

Two further methods do combine partial results, though not through boundary vectors.
The finite-lattice method of \citet{enting1980finite} adds up counts from
rectangles of many sizes, each swept by one boundary line.  We could not obtain
the body of Enting's paper, so this account rests on two later papers that
trace their method to it~\citep{jensen1999polygons,jensen2003parallel}.  Neither describes a cut.
The length-doubling method for free
walks~\citep{schram2011sawdoubler} combines walks of half the length by
inclusion and exclusion over their intersections.

Outside this literature the construction is standard.  Exact algorithms on
planar graphs routinely combine tables of partial solutions indexed by
non-crossing pairings across a separator, a vertex set whose removal splits
the graph~\citep{dorn2010spherecut}.
\citet{cai2022cycles} index how cycles cross a planar separator by Motzkin
paths.  That is structurally the same joining step, in recursive form, and
they note~\citep[arXiv version, footnote~1]{cai2022cycles} that their approach
differs from the grid algorithm of \citet{bousquetmelou2005saw}.  We
therefore claim only the problem-specific statements of
Section~\ref{sec:discussion}.

Two older sources might have described such a cut, and neither does.  Exercise 225 of
Knuth's Section 7.1.4 asks for a decision diagram of all simple paths between
two vertices of a graph.  Its answer, which we read in the 2008 public
draft~\citep{knuth2008fasc1b} later published in
Volume 4A~\citep{knuth2011taocp4a}, carries one frontier through the whole
graph, edge by edge.  Two of Karavaev's 2011
papers~\citep{karavaev2011cycles,karavaev2011paths} count Hamiltonian cycles
and paths by sweeping one frontier across the whole grid.  Where they reduce
the state count by about half, they use the mirror symmetry of the frontier
row, not a cut.

%% file: sections/engine.tex
\section{Computing a term: the sweep in memory and on disk}
\label{sec:engine}

\subsection{In memory}
\label{sec:inmemory}

The engine stores a frontier state as a code of two bits per slot.  It finds
the state's entry in the count array by ranking the code, that is, by mapping
each valid code to its own position, with the minimal perfect hash of
\citet[Sec.~4.2]{iwashita2013grid} (Section~\ref{sec:background}): a base
offset plus one table lookup per half of the code.  At the frontier width of
$\sawcount{28}$, the lookup tables take 3.4\,GiB of address space, where a GiB is $2^{30}$ bytes and a MiB
is $2^{20}$.  Only about 245\,MiB of it is resident, because the tables are
written only at valid codes.

A pass carries one 61-bit residue or two 31-bit residues per 64-bit array
entry.  The two-residue mode costs 6\% in transitions per second and carries
about as many bits of modulus as one 61-bit residue, but as two moduli.  The
campaigns use it so that the redundant moduli of Section~\ref{sec:integrity}
come two to a pass.

Threads divide the set of states, using the invariant of earlier parallel
programs (Section~\ref{sec:report2013}): a layer can change
whether a slot holds a loose end only at the slots its edge touches.  Map each
slot to a bit, one when it holds a loose end.  A layer writes the slots of its
edge and at most one more, the other end of a partial path, which it may switch
between a left and a right end without changing its bit.  So grouping the
states by their bits outside the slots the edge touches, as
\citet[Sec.~4.4]{iwashita2013grid} do, gives groups that no transition leaves.
The groups are therefore independent.  At every thread count we
tested, 1, 2, 4, 10 and 20, the result is identical bit for bit to a
single-threaded sweep.  Throughput (Table~\ref{tab:engine-perf}) is limited by
memory latency, not bandwidth: halving the array entry does not double the
rate.

\begin{table}[t]
\caption{In-memory performance on the desktop (Table~\ref{tab:hardware}), 20
threads, one pass per table row.  ``Transitions'' are edge decisions applied to
single states.  The first three rows carry two 31-bit residues per eight-byte
entry.  The last carries one 31-bit residue per four-byte entry and updates one
array in place, the only way that size fits in memory, and is the fastest
configuration this engine has run.  Every residue matches the published value
modulo its modulus.}
\label{tab:engine-perf}
\small
\begin{tabular}{@{}rrrrr@{}}
\toprule
Vertices $\nverts$ & Term & Array entries & Transitions/s & Peak resident memory \\
\midrule
21 & $\sawcount{21}$ & $3.499 \times 10^{8}$ & $1.15 \times 10^{9}$ & 5.2\,GiB \\
22 & $\sawcount{22}$ & $9.872 \times 10^{8}$ & $1.15 \times 10^{9}$ & 14.7\,GiB \\
23 & $\sawcount{23}$ & $2.792 \times 10^{9}$ & $1.12 \times 10^{9}$ & 41.7\,GiB \\
24 & $\sawcount{24}$ & $7.914 \times 10^{9}$ & $1.47 \times 10^{9}$ & 41.6\,GiB \\
\bottomrule
\end{tabular}
\end{table}

\subsection{On disk: two phases over sets of states that no layer of the phase can leave}

Beyond $\nverts = 24$ vertices per side the count array does not fit in
64\,GB, so the engine keeps it on disk and holds only part of it in memory,
which is what out-of-core means in the title.  Each traversal of the array
writes terabytes against a drive's endurance, the total it can write before it
wears out, so the schedule should traverse the array as few times per grid row
as possible, in long sequential reads and writes.

The disk schedule applies the same invariant to many
layers at once.  Fix a split column $\splitcol$.  Layers whose edge touches
only slots left of $\splitcol$ leave unchanged the bits of the slots from
$\splitcol$ on, the \emph{suffix key}.  Layers from $\splitcol$ on leave
unchanged the bits left of $\splitcol$, the \emph{prefix key}.  So a grid row
divides into two phases.  In the second phase no layer moves a state out of its
prefix bucket, the states that share one prefix key.  In the first phase no
layer changes a state's suffix key, except one.

That layer's edge connects the slot just left of the split column to the split
column's own slot, so it belongs to neither phase, and an earlier version of
this design was wrong because of it.  We run it in the first phase and group
that phase by \emph{key pairs}, pairs of suffix keys that differ only in the
bit at the split column.  The layer writes only that bit of the suffix key, so
no state leaves its key pair.

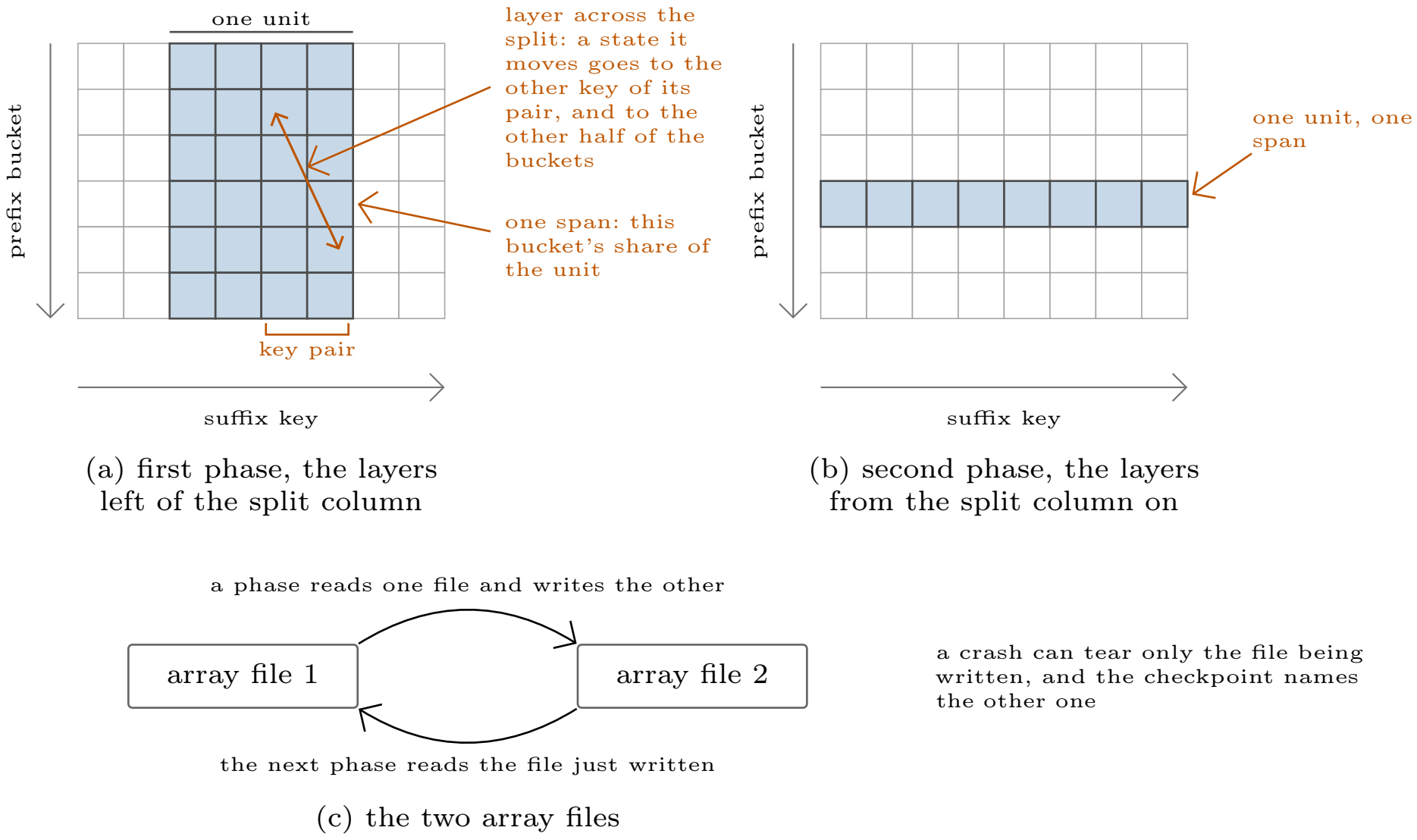
\begin{figure}[t]
\centering
\begin{tikzpicture}[
  x=4.0mm, y=4.0mm,
  cell/.style={draw=black!35, line width=0.3pt, fill=white,
               minimum size=4.0mm, inner sep=0pt},
  hot/.style={draw=black!70, line width=0.5pt, fill=figblue!22,
              minimum size=4.0mm, inner sep=0pt},
  order/.style={black!55, line width=0.4pt, -{Straight Barb[length=1.2mm]}},
  lbl/.style={font=\footnotesize},
  tny/.style={font=\tiny},
  arrowto/.style={-{Straight Barb[length=1.4mm]}, line width=0.5pt},
  filebox/.style={draw=black!60, rounded corners=1pt, line width=0.5pt,
                  minimum width=20mm, minimum height=5.5mm, font=\footnotesize}]

\begin{scope}
  \foreach \r in {0,...,5} \foreach \c in {0,...,7} \node[cell] at (\c,-\r) {};
  \foreach \r in {0,...,5} \foreach \c in {2,...,5} \node[hot] at (\c,-\r) {};
  \draw[black!70, line width=0.5pt] (1.5,0.75) -- (5.5,0.75);
  \node[tny, anchor=south, inner sep=1pt] at (3.5,0.8) {one unit};
  \draw[figorange, line width=0.5pt] (3.6,-5.6) -- (3.6,-5.85) -- (5.4,-5.85)
    -- (5.4,-5.6);
  \node[tny, figorange, anchor=north, inner sep=1pt] at (4.5,-5.9) {key pair};
  \draw[figorange, line width=0.6pt,
        {Straight Barb[length=0.8mm]}-{Straight Barb[length=0.8mm]}]
    (3.8,-1) -- (5.2,-4);
  \draw[arrowto, figorange] (8.5,-0.45) -- (4.5,-2.2);
  \node[tny, figorange, anchor=west, align=left, text width=19mm]
    at (8.5,-0.45) {layer across the split: a state it moves goes to the other
    key of its pair, and to the other half of the buckets};
  \draw[arrowto, figorange] (8.5,-3.6) -- (5.6,-3.0);
  \node[tny, figorange, anchor=west, align=left, text width=19mm]
    at (8.5,-3.9) {one span: this bucket's share of the unit};
  \draw[order] (-1.1,0.5) -- (-1.1,-5.5);
  \node[tny, rotate=90, anchor=south] at (-1.35,-2.5) {prefix bucket};
  \draw[order] (-0.5,-7.0) -- (7.5,-7.0);
  \node[tny, anchor=north] at (3.5,-7.2) {suffix key};
  \node[lbl, anchor=north, align=center] at (3.5,-8.2)
    {(a) first phase, the layers\\ left of the split column};
\end{scope}

\begin{scope}[shift={(16.2,0)}]
  \foreach \r in {0,...,5} \foreach \c in {0,...,7} \node[cell] at (\c,-\r) {};
  \foreach \c in {0,...,7} \node[hot] at (\c,-3) {};
  \draw[order] (-1.1,0.5) -- (-1.1,-5.5);
  \node[tny, rotate=90, anchor=south] at (-1.35,-2.5) {prefix bucket};
  \draw[order] (-0.5,-7.0) -- (7.5,-7.0);
  \node[tny, anchor=north] at (3.5,-7.2) {suffix key};
  \draw[arrowto, figorange] (8.9,-1.9) -- (7.6,-2.8);
  \node[tny, figorange, anchor=west, align=left, text width=17mm]
    at (8.6,-1.4) {one unit, one span};
  \node[lbl, anchor=north, align=center] at (3.5,-8.2)
    {(b) second phase, the layers\\ from the split column on};
\end{scope}

\begin{scope}[shift={(0.5,-13.3)}]
  \node[filebox] (fone) at (2.6,0) {array file 1};
  \node[filebox] (ftwo) at (12.4,0) {array file 2};
  \draw[arrowto] (fone.north east) to[out=32,in=148] node[tny, above, pos=0.5]
    {a phase reads one file and writes the other} (ftwo.north west);
  \draw[arrowto] (ftwo.south west) to[out=-148,in=-32] node[tny, below, pos=0.5]
    {the next phase reads the file just written} (fone.south east);
  \node[tny, anchor=west, align=left, text width=40mm] at (17.4,0)
    {a crash can tear only the file being written, and the checkpoint names
     the other one};
  \node[lbl, anchor=north] at (7.5,-2.5) {(c) the two array files};
\end{scope}
\end{tikzpicture}
\caption{The disk schedule for one grid row.  The rectangle is the count array
on disk, stored line by line along the grey arrows.  Each line is a prefix
bucket, the states that share the bits of the slots left of the split column
(the prefix key), and position along a line is the suffix key, the bits of the
other slots.  A unit is the part of the array held in memory at one time.  A
\emph{key pair} is two
suffix keys that differ only in the bit of the split column's own slot, so they
are neighbours on a line.  (a)~In the first phase every layer but one leaves
the suffix key alone, and that one, whose edge crosses the split column, moves
a state only within its key pair.  A state it moves to the other key of the
pair also lands in another bucket, half the buckets away, because the edge
also changes the bit of the slot just left of the split column, the highest
bit of the prefix key.  So a unit is a window of whole key pairs
across every bucket, one span per bucket.  (b)~In the second phase every layer
leaves the prefix key alone, so a unit is one whole bucket, one contiguous
span.  No phase writes outside the unit it holds in memory.  Table~\ref{tab:spans} gives measured span lengths.}
\label{fig:schedule}
\end{figure}

Each array file holds the states in order of prefix key, then suffix key, then rank
among the states that share both keys.  The second phase then reads whole
prefix buckets in file order, and the first phase reads a \emph{window}, a
range of whole key pairs, from every bucket (Figure~\ref{fig:schedule}).  So
every read and every write is one contiguous span of the file, and the schedule
has no reshuffling step, no traversal that only reorders the array.

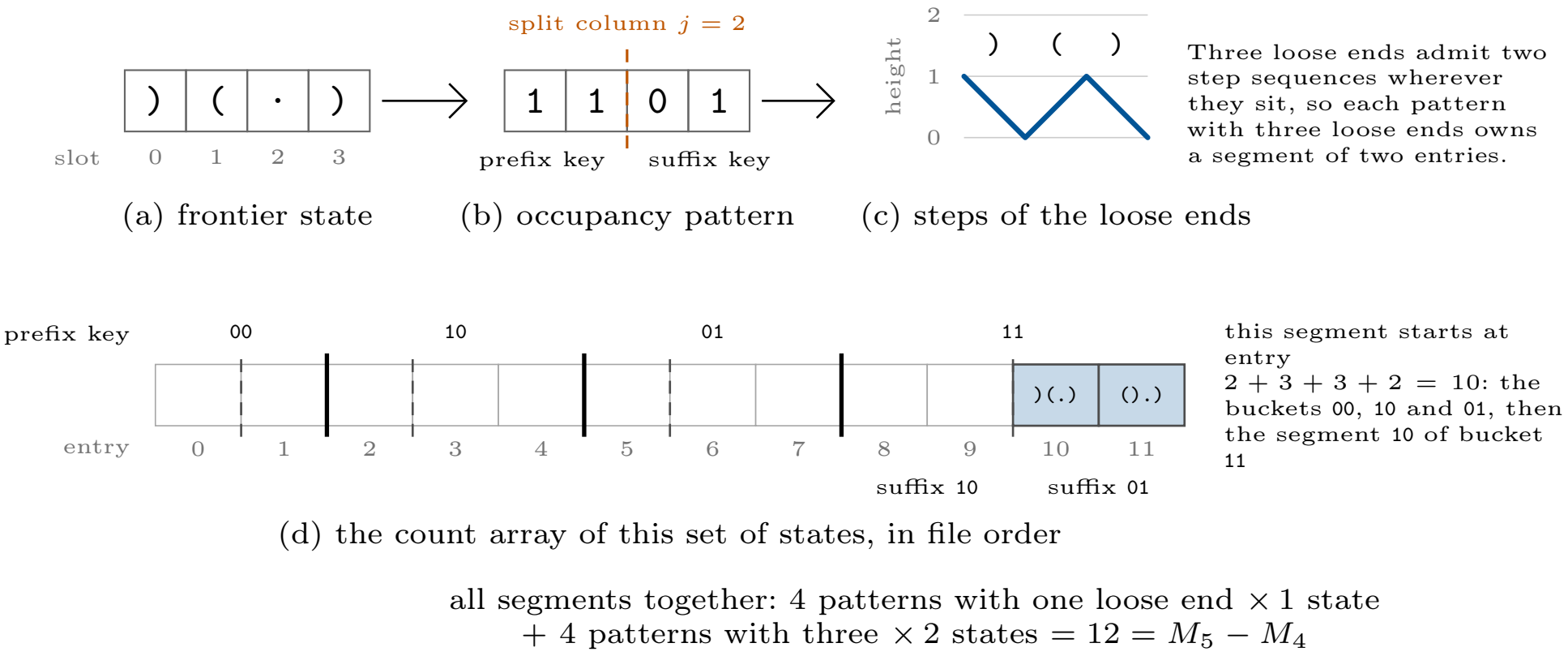
\begin{figure}[t]
\centering
\begin{tikzpicture}[
  x=1mm, y=1mm,
  slotbox/.style={draw=black!60, line width=0.4pt, minimum width=5mm,
                  minimum height=5mm, inner sep=0pt, font=\ttfamily\small},
  entry/.style={draw=black!35, line width=0.3pt, fill=white,
                minimum width=7mm, minimum height=5mm, inner sep=0pt},
  hotentry/.style={draw=black!70, line width=0.5pt, fill=figblue!22,
                   minimum width=7mm, minimum height=5mm, inner sep=0pt},
  walk/.style={figblue, line width=1.2pt, line cap=round, line join=round},
  lbl/.style={font=\footnotesize},
  tny/.style={font=\tiny},
  arrowto/.style={-{Straight Barb[length=1.4mm]}, line width=0.5pt}]

\foreach \c/\s in {0/{)},1/{(},2/{.},3/{)}} {
  \node[slotbox] at (5*\c,0) {\s};
  \node[tny, black!55] at (5*\c,-4.6) {\c};}
\node[tny, black!55, anchor=east] at (-3.2,-4.6) {slot};
\node[lbl, anchor=north] at (7.5,-7) {(a) frontier state};
\draw[arrowto] (18.5,0) -- (25.5,0);

\begin{scope}[shift={(31,0)}]
  \foreach \c/\b in {0/1,1/1,2/0,3/1} \node[slotbox] at (5*\c,0) {\b};
  \draw[figorange, densely dashed, line width=0.6pt] (7.5,4.2) -- (7.5,-4.2);
  \node[tny, figorange, anchor=south] at (7.5,4.2) {split column $\splitcol = 2$};
  \node[tny, anchor=north east] at (7,-2.9) {prefix key};
  \node[tny, anchor=north west] at (8,-2.9) {suffix key};
  \node[lbl, anchor=north] at (7.5,-7) {(b) occupancy pattern};
\end{scope}
\draw[arrowto] (49.5,0) -- (55.5,0);

\begin{scope}[shift={(66,-3)}]
  \foreach \h in {0,1,2} {
    \draw[black!20, line width=0.3pt] (0,5*\h) -- (15,5*\h);
    \node[tny, black!55, anchor=east] at (-0.6,5*\h) {\h};}
  \node[tny, black!55, anchor=south, rotate=90] at (-3.6,5) {height};
  \draw[walk] (0,5) -- (5,0) -- (10,5) -- (15,0);
  \foreach \x/\s in {2.5/{)},7.5/{(},12.5/{)}}
    \node[font=\ttfamily\footnotesize] at (\x,7.6) {\s};
  \node[lbl, anchor=north] at (7.5,-4) {(c) steps of the loose ends};
\end{scope}
\node[tny, anchor=south west, align=left, text width=30mm] at (83,-6.6)
  {Three loose ends admit two step sequences wherever they sit, so each
   pattern with three loose ends owns a segment of two entries.};

\begin{scope}[shift={(0,-24)}]
  \foreach \i in {0,...,11} {
    \node[entry] at (7*\i+3.5,0) {};
    \node[tny, black!55] at (7*\i+3.5,-4.4) {\i};}
  \foreach \i in {10,11} \node[hotentry] at (7*\i+3.5,0) {};
  \node[font=\ttfamily\tiny] at (73.5,0) {)(.)};
  \node[font=\ttfamily\tiny] at (80.5,0) {().)};
  \foreach \x in {14,35,56} \draw[black, line width=1.0pt] (\x,-3.4) -- (\x,3.4);
  \foreach \x in {7,21,42,70} \draw[black!70, densely dashed, line width=0.5pt]
    (\x,-3.4) -- (\x,3.4);
  \foreach \x/\p in {7/00,24.5/10,45.5/01,70/11}
    \node[tny, anchor=south] at (\x,3.4) {\texttt{\p}};
  \node[tny, anchor=east] at (-0.8,4.9) {prefix key};
  \node[tny, anchor=north] at (63,-5.6) {suffix \texttt{10}};
  \node[tny, anchor=north] at (77,-5.6) {suffix \texttt{01}};
  \node[tny, black!55, anchor=east] at (-0.8,-4.4) {entry};
  \node[tny, anchor=west, align=left, text width=28mm] at (86,0)
    {this segment starts at entry\\ $2 + 3 + 3 + 2 = 10$: the buckets
     \texttt{00}, \texttt{10} and \texttt{01}, then the segment \texttt{10}
     of bucket \texttt{11}};
  \node[lbl, anchor=north] at (42,-9) {(d) the count array of this set of
    states, in file order};
\end{scope}

\node[lbl, anchor=north, align=center] at (62,-38.5)
  {all segments together: $4$ patterns with one loose end $\times\, 1$
   state\\ $+$ $4$ patterns with three $\times\, 2$ states
   $= 12 = \Motz{5} - \Motz{4}$};
\end{tikzpicture}
\caption{How the engine places a frontier state in its count array, for the
state of Figure~\ref{fig:frontier}: $\nverts = 4$ vertices per side, no blocked
position, split column $\splitcol = 2$.  (a)~The stored state: \texttt{(} a
left end, \texttt{)} a right end, \texttt{.} a free slot.  (b)~Its occupancy
pattern: the bits left of the split column are the prefix key, the rest the
suffix key.  (c)~The loose ends as steps, a
left end up and a right end down, from height one to zero, never below zero.
The number of such
step sequences depends only on how many loose ends there are, so each occupancy
pattern owns a segment of known length.  (d)~The segments in order of prefix
key, then suffix key, each key a binary number whose lowest bit is its leftmost
slot.  Solid lines separate prefix buckets, dashed lines segments.  This state
is the first entry of the segment starting at entry 10, the total length before
it.  Patterns with an even number of loose ends hold no states.  The 12 entries
are $\Motz{5} - \Motz{4}$, the states without a blocked position in
equation~\eqref{eq:statespace}.  Those with one add $\Motz{4} - \Motz{3} = 5$,
so $\statespace{4} = 17$.  We checked every number here by enumerating the 12
states.}
\label{fig:layout}
\end{figure}

The two-phase structure is not new.  \citet[Sec.~2.2]{jensen2003parallel}
distributes the states across processors by the occupancy pattern of the lower
half of the boundary, updates the top half of a new column, redistributes the
states by the pattern of the upper half, and updates the bottom half: two
redistributions for every column added.  \citet[Sec.~2.6]{guttmann2022domain}
do the same on shared memory.  Our array is on disk and is read and written
back in every phase anyway, and its layout (Figure~\ref{fig:layout}) makes both groupings readable from one file
order, so no redistribution is needed.

Keeping such groups on disk is not new either.
\citet[Sec.~4]{conway1993algebraic} group the states by which of the slots that
adding one vertex does not touch hold a loose end, and write the new states into two files that the
next vertex reads back in order, so that the array stays on disk in nearly
sequential order and is never sorted.  They tested this scheme and did not use
it for their results~\citep[Sec.~5]{conway1993algebraic}.  It reads and
writes the whole array once for every vertex added, $\nverts$ times per grid
row.  Our phases extend the grouping from one vertex to all the layers of a phase:
the states are grouped by which of the slots that no layer of the phase
touches hold a loose end, so one
traversal of the array serves every layer of the phase, and the array is read
and written twice per grid row.

The standard alternative, the hash-based delayed duplicate detection of
\citet{korf2004frontier}, scatters the states into memory-sized partitions.  By
our estimate it would about double the bytes written per pass, because each
state is written once into its partition and again after it is processed.
Our grouping is a special case of a second idea from external-memory search,
structured duplicate detection~\citep{zhou2004sdd}.  It groups the states by a
coarser description of each state, chosen so that the successors of one group
fall into a few known groups, and keeps those groups in memory while it
processes the group, so equal states meet in memory and are merged at once.
In each phase of our schedule the successors of a group stay in that group,
and the file order of Figure~\ref{fig:layout} lets both phases read their
groups as contiguous spans.

\paragraph{The array layout.}
A valid state splits into two parts: its \emph{occupancy pattern}, which
slots hold a loose end, and which of those loose ends are left ends and which
right ends.  Read from
left to right, the loose ends are $\pm 1$ steps from the \emph{start height} to
zero that never go below zero (Figure~\ref{fig:layout}).  The start height is
one, because the corner-linked end is a right end with no left end to match it.
The number of such sequences depends only on how many slots hold a loose end,
so the file holds one \emph{segment}, a contiguous stretch of entries, per
occupancy pattern.  Each segment's length is a table lookup, and its position
is a running total over two small tables.  At 25 vertices per side the larger table is 9.4\,MB against a 180\,GB array.

When a layer's states may carry a blocked position, every pattern that leaves
free the slot where it would sit has two segments, without and with it.  Half
of the possible patterns have a number of loose ends of the wrong parity, hold
no states, and are skipped.

\paragraph{Units and spans.}
A unit is the part of the count array held in memory at one time, and the item
of work for parallel processing and for spot-check re-execution
(Section~\ref{sec:integrity}).  The engine chooses the largest unit that fits
the \emph{memory budget}, a setting that caps the memory for unit buffers, so
that spans stay long.  The spans of the second phase are adjacent, so it reads
its file in order.

\paragraph{Two array files, each holding one set of states.}
States at a row boundary have no blocked position, and states at a phase
boundary may have one, at the split column.  Each of these two sets of states
has its own file, and a phase reads one file and writes the other.  So a crash
can leave only the file being written half-written, the checkpoint written
after every phase names the other, and a resume redoes the interrupted phase,
with no extra copy.  Peak disk use, both files at once, is 1.74 times the larger file.

\subsection{What a pass costs}

Bytes written decide whether a campaign is affordable, so we derive them
exactly.  Every phase writes what the next one reads, and a row writes the set
of states without a blocked position once and the set including them once, so
a pass writes
\begin{equation}
\label{eq:iobudget}
B \;=\; 2\nverts \cdot \frac{1 + \rho}{2} \cdot \statespace{\nverts} \cdot s,
\qquad
\rho \;=\; \frac{\Motz{\nverts+1} - \Motz{\nverts}}
                {\Motz{\nverts+1} - \Motz{\nverts-1}},
\end{equation}
bytes, where $s$ is the number of bytes in an array entry.  We call
equation~\eqref{eq:iobudget} the \emph{write formula}: $2\nverts$ phases each
write on average the fraction $(1+\rho)/2$ of the larger set of states, $0.870$
at $\nverts = 25$.  In terms of the two array files, with $S_0$ entries in the
file of states without a blocked position and $S_1$ in the other, the write
formula is $B = \nverts (S_0 + S_1) s$.  Equation~\eqref{eq:iobudget} is this
with the state counts of \seq{A007764}, $S_0 = \Motz{\nverts+1} -
\Motz{\nverts}$ and $S_1 = \Motz{\nverts+1} - \Motz{\nverts-1} =
\statespace{\nverts}$, so that $\rho = S_0/S_1$.  The Hamiltonian cycles of
Section~\ref{sec:variants} have smaller files, and a pass for them at 28
vertices per side carrying two residues writes 109.55\,TB.  The verifier compares the byte counter in each
manifest with this form of the write formula (verifier check~9,
Table~\ref{tab:checks}).

One pass at 25 vertices per side carrying two residues wrote 7.82\,TB
(Table~\ref{tab:budget}), and both residues matched the published value.  The
7.82\,TB is exactly the write formula's value.  It is the engine's own count of
the bytes each phase hands to the operating system.  Each phase writes one
whole set of states, so this count must equal the write formula exactly, and
the agreement checks the engine's bookkeeping, not the drive.  Section~\ref{sec:cost-term}
compares the count with the drives' own counters.

We ran no other on-disk method as a baseline.  So that a reader can compare
the engine on disk with the in-memory rates of Table~\ref{tab:engine-perf},
we give its rates on disk.  It applied $8.6 \times 10^{8}$ transitions per
second over the $\sawcount{25}$ pass.  The uninterrupted campaign passes ran at $3.3$ to $3.7 \times 10^{8}$ on the
eight-core cloud machines for $\sawcount{26}$, $6.2 \times 10^{8}$ on the
sixteen-core server for $\sawcount{27}$, and $2.5 \times 10^{8}$ for
\seq{A003763}(14), whose passes write more bytes per transition.

The time per grid row of the $\sawcount{25}$ pass was
nearly constant.  From the tenth to the twenty-fourth of the 25 grid rows, the
first phase of a row took 360 to 365 seconds, except one row at 402 seconds,
and the second phase took 607 to 615 seconds.  The first nine rows, while the
array fills, vary more, and the last row has fewer layers.  This near-constant
time per row is what makes extrapolation to larger grids credible.

\begin{table}[t]
\caption{Cost of one pass carrying two residues.  The first three rows are
measured: $\sawcount{25}$ on the desktop, the other two from the ten passes of
Table~\ref{tab:a26-passes} and of Table~\ref{tab:a27-passes}, except that
``Written'' is the engine's own byte count, which equals the write formula
because each phase writes one whole set of states (Section~\ref{sec:cost-term}).  The last row, $\sawcount{28}$, is the
write formula, equation~\eqref{eq:iobudget}, which gives no wall clock.
``Files'' is peak disk use, both array files at once.  The $\sawcount{26}$ wall clock is a range because
some of those machines are interruptible (the provider may reclaim them), and
its upper end is a lower bound
because the log of one resumed pass omits part of its first run.  The upper end
for $\sawcount{27}$ includes an interruption.}
\label{tab:budget}
\small
\setlength{\tabcolsep}{4pt}
\begin{tabular}{@{}llrrrrl@{}}
\toprule
Term & Vertices & Array entries & Files & Written & Wall clock & Status \\
\midrule
$\sawcount{25}$ & 25 & $2.248\times10^{10}$ & 313\,GB & 7.82\,TB & 6.28\,h & measured \\
$\sawcount{26}$ & 26 & $6.396\times10^{10}$ & 890\,GB & 23.15\,TB & 45.2 to at least 51.1\,h & measured \\
$\sawcount{27}$ & 27 & $1.824\times10^{11}$ & 2.54\,TB & 68.55\,TB & 82.9 to 84.6\,h & measured \\
$\sawcount{28}$ & 28 & $5.207\times10^{11}$ & 7.25\,TB & 203\,TB & --- & write formula \\
\bottomrule
\end{tabular}
\end{table}

\subsection{The memory plan}
\label{sec:rambound}

Before a pass applies a single transition, the engine's sizing mode reports the
smallest usable unit at the chosen split column, the budget that unit needs,
and an estimate of the peak resident memory the pass will reach, which leaves
out the engine's tables.  That estimate includes reading
overlapped with computing, that is, reading the next unit while computing the
current one (Section~\ref{sec:overlap}), which keeps one extra unit buffer,
and spot-check re-execution (Section~\ref{sec:integrity}), which keeps two
unit-sized snapshots.  Table~\ref{tab:sizing} gives the plan for
$\sawcount{28}$ and for \seq{A003763}(14).

For $\sawcount{28}$, the plan with both reading overlap and spot-check
re-execution on needs 128\,GB.  By the plan, a 64\,GB machine suffices only with spot-check
re-execution off, which gives up that coverage (Section~\ref{sec:integrity}),
or with the overlap off as well, and a report of the result would have to
state that choice.

The Hamiltonian-cycle term of Section~\ref{sec:variants} is smaller.  Its plan
fits a 64\,GB machine such as the desktop with both reading overlap and
spot-check re-execution on.  Its campaign ran on a dedicated server with
128\,GB (Section~\ref{sec:results}), where each uninterrupted pass, with both
on, peaked at 44.8\,GB (41.7\,GiB) resident, about 6\% above the plan of
42.3\,GB.  It is the only campaign run from such a plan, so the plan's other
figures, including those for $\sawcount{28}$ above, carry the same
uncertainty.  The measured peak is below 64\,GB, and below the 53.7\,GB that the engine's
documentation tells an operator to provide in this configuration, 2.5 times
the 20\,GiB memory budget.

\begin{table}[t]
\caption{Plan from the engine's sizing mode at 28 vertices per side for
$\sawcount{28}$, which we did not compute, and \seq{A003763}(14), which
we did, with reading overlapped with computing and spot-check
re-execution at its default rate on.  ``Planned resident'' is the estimate
at the split column given, not a bound for every split.  The memory budget is in GiB ($2^{30}$
bytes), as the engine reads it, and other figures in decimal gigabytes (GB).}
\label{tab:sizing}
\small
\setlength{\tabcolsep}{4pt}
\begin{tabular}{@{}lrrrrL{110pt}@{}}
\toprule
Term & \begin{tabular}[b]{@{}r@{}}Split\\column\end{tabular}
  & \begin{tabular}[b]{@{}r@{}}Smallest\\unit\end{tabular}
  & \begin{tabular}[b]{@{}r@{}}Memory\\budget\end{tabular}
  & \begin{tabular}[b]{@{}r@{}}Planned\\resident\end{tabular} & Memory needed \\
\midrule
$\sawcount{28}$ & 13 or 14 & 15.9\,GB & 32\,GiB & 79\,GB
  & 128\,GB, or 64\,GB with spot-check re-execution off ($\approx$48\,GB) or
    with the overlap off as well ($\approx$32\,GB) \\
\seq{A003763}(14) & 13 & 8.4\,GB & 20\,GiB & 42.3\,GB
  & 64\,GB, such as the desktop \\
\bottomrule
\end{tabular}
\end{table}

\subsection{Overlapping the reading with the computing}
\label{sec:overlap}

The first version of the engine on disk read, computed and wrote each unit in
sequence, so every byte of input and output delayed the computation.  Phase 0
of the desktop $\sawcount{25}$ pass (Table~\ref{tab:budget}) applies almost no
transitions, so its 121.5 seconds are almost all reading and writing.  By our
estimate, which assumes every phase spends as long reading and writing as
phase 0, the 50 phases of that pass spent about a quarter of its 6.28-hour
wall clock waiting for the disk.  The engine now reads the next unit
while it computes the current one.

We measured the change only on the desktop, on a pass at 21 vertices per side
whose array fits in the page cache, the kernel's copy in memory of recently
used file pages.  With the overlap off, the computation waited for all
32.3 seconds of reading and writing.  With it on, it waited 6.2 seconds, but
the wall clock went only from 249.4 to 246.2 seconds, a difference too small
to separate from run-to-run variation with one pass each.  The two passes wrote manifests
identical byte for byte.

We have no pass on disk with the overlap off.  The campaign logs show what the
overlap hides there: in pass 0 of $\sawcount{27}$, an 82.9-hour pass, the
reading and writing stages, which also decode, encode and hash, took
48.0 hours, and the computation waited for the disk for 4.6 hours.

\subsection{Four causes of slow input and output on rented volumes}
\label{sec:ioclass}

Our first attempt at $\sawcount{27}$ ran on six cloud machines
(Table~\ref{tab:hardware}) and was abandoned when our cloud credits ran out.
It found four separate causes of slow input and output.  The machines used two classes of network volume, the slower backed by
hard disk drives (HDD) and the faster by solid-state drives (SSD).  We report
the four together.  Table~\ref{tab:ioclass} gives the rates and phase times before and after the
changes for causes 2 to 4.

\paragraph{Cause 1: one request at a time.}
A unit of the first phase reads one span per bucket, and the first version of
the reader issued those reads one after another.  Spans shorten as the split
column rises and the memory budget falls (Table~\ref{tab:spans}).  In the cloud
attempt a unit read one span of about 32\,KB from each of eight thousand
buckets.  Thousands of such reads, one outstanding at a time, would be limited by
the latency of a network volume, not its bandwidth.  Apart from phase 0, which
reads the starting array, no first phase ran with one request outstanding at
27 vertices per side, so the effect of this cause was not measured on its own, and
Table~\ref{tab:ioclass} has no row for it.

We now spread a unit's spans over several reader threads, sixteen at first
in the cloud attempt, each with its own
buffer and its own part of the destination.  The digests of
Section~\ref{sec:integrity} are unchanged, because a unit contributes exactly
one contiguous span to each bucket, so each bucket still receives one ascending
range of bytes per unit.  We also moved the split column from 13 to 12, which
doubles the span at the same memory budget.

\paragraph{Cause 2: a read-ahead size fixed when the file is opened.}
Even with many requests outstanding and long spans, a plain sequential read of
an array file ran at about 25\,MB/s on the slower class.  The request size made no difference.
The cause is read-ahead: when a program reads a file in order, the kernel
fetches the next stretch of the file, of the read-ahead size, before the
program asks for it.  The kernel copies the volume's read-ahead size into each
file when the file is opened and advances a sequential read by that much per
round trip.  At the default of 128\,KB and a round trip near 5\,ms that is about
25\,MB/s, whatever the program asks for.

We tested the diagnosis two ways.  The system call in progress was waiting on
the next read-ahead, and the same read with a read-ahead size of 16\,MB ran ten
times faster.  The setting has to be widened on the volume before the engine
starts, because a value set afterwards does not reach a file already open.

With the wider read-ahead, a second phase on the slower class streams at the
volume's rated throughput, reading and writing at once, and took 2.7 hours
where it had taken 13.7.  We attribute this gain to the read-ahead size, because a plain sequential
read on that volume became ten times faster with it (Table~\ref{tab:ioclass}).  At split
column 12 each unit of a second phase is one bucket, read as one span by one
thread, so the reader threads of cause~1 do not act on it.  Neither of the two
changes alters a result.  The
concurrent reader gives the same final hash (Section~\ref{sec:integrity}) and
manifests identical byte for byte, and the read-ahead size is a setting of the
operating system, outside the engine.

\paragraph{Cause 3: writes that end inside a page.}
On the slower class, one first phase was on course for about 47 hours.  The volume reported small random reads that the phase
had never asked for, and whenever we looked, the writer thread was inside the
kernel path that prepares a page for a partial write.

The first version of the writer issued one positioned write per span at the
span's own offset.  A span starts at a multiple of eight bytes, one array
entry, which is in general not a multiple of the 4\,KB page.  In the cloud
attempt the writes of a phase ran from 28 to 178\,KB, so the ends of a span
almost never fell on a page boundary.  The first write of an array file costs
nothing, because the file has no pages there yet.  Every later phase writes into
pages that exist, and the file system reads each end page back, one at a time,
before it changes part of it.

The writer now holds back the tail of each bucket's span, the bytes past its
last 4\,KB boundary, and puts them in front of that bucket's next span, which is
adjacent because consecutive units write adjacent spans.  Every write is then a
whole number of pages, except the first and the last that a bucket receives in
a phase.  A pass at 17 vertices per side with many units touches 64 times fewer
page boundaries.  The bytes on disk, the digests, the manifest and the final
hash are unchanged.  We checked this against the previous engine version, and
by resuming a pass across the two versions in both directions.  The phase then
took 8.0 hours, and the time still lost led us to the fourth cause.

\paragraph{Cause 4: a large read-ahead on reads out of file order.}
The 16\,MB read-ahead size is a setting of the open file, so it applies to every
request on it, and a first phase reads spans scattered across the file.  Every
64\,KB span request reached the volume as a read of about 230\,KB, three to four
times the bytes the phase used.  Raising the outstanding requests from sixteen
to sixty-four did not change the rates, so the queue was not the limit.

One advisory call removes this cause.  The engine tells the kernel that the
file a first phase reads is read at random, which on Linux switches read-ahead
off for that open file alone~\citep{manpages:posixfadvise}.  The file a second
phase reads keeps it, and so does the re-read that a resume performs to check a
digest.  The call changes the size and the order of the requests, and no byte
of the file.

On the faster class the phase was then limited by the processor: of its
4\,726 seconds, 3\,768 were computing.  On the slower class the average
read reaching the volume fell to about 40\,KB, close to a span, and the phase
took 4.3 hours, and later first phases 4.3 to 4.5 (Table~\ref{tab:ioclass} gives the stream rates).

None of the four causes appears on the desktop drive.  The desktop's page cache
holds the pages a phase has just written, so no page is read back before a
write, and a short span often costs no request at all.  What does reach the
drive returns in tens of microseconds, at a request rate a network volume does
not offer.

So on a network volume, a schedule that works well on local storage can run
about five times slower than it needs to, and by one projection more than ten
times slower, for reasons outside the schedule.  On the slower class, a second phase took 13.7 hours before the
first two fixes, at split column 13, and 2.7 hours after them, at split
column 12.  A first phase was on course for 47 hours before the third fix,
where later first phases of the same pass took 4.3 to 4.5 hours after all
four.  The symptoms looked like
a bandwidth limit but were not one.  Each kind of phase has to be measured on
its own: the read-ahead size has no single right value (cause~4), and the memory
budget and the split column set the request size, which decides which of the
four causes a phase meets.

Concurrent reading also helped on the desktop, a little.  On
a pass at 21 vertices per side, sixteen reader threads instead of one cut the
time spent reading from 32.2 to 7.0 seconds, with manifests identical byte for
byte.  Unlike the 32.3 seconds of Section~\ref{sec:overlap}, which count
reading and writing with the overlap off, these count reading alone, with the
overlap on.

None of the four changes was in any engine version that ran the ten passes of
$\sawcount{26}$ (Table~\ref{tab:a26-passes}), so their wall clock is what a pass
costs without them.  All four were in place on the two dedicated servers,
rented physical machines (Table~\ref{tab:hardware}) that computed
$\sawcount{27}$ and \seq{A003763}(14): causes 1, 3 and 4 in their engine
version, and cause~2 in the server setup script of the same repository
revision, which sets the read-ahead size before the engine starts.  Both
campaigns wrote to local solid-state drives, at split column 13 with 64 reader
threads.

\begin{table}[!tp]
\caption{Read and write rates on the two classes of rented volume, before and
after the changes for causes 2 to 4 of Section~\ref{sec:ioclass}, at 27 vertices per side, in
megabytes per second except in rows that say hours or kilobytes.  The
sequential-read rows are a plain read of one array file, and every other row is
a phase of a pass.  A write row that names a read ran in the same phase.  In
the last group of rows the two reader settings were measured in different
phases, and rates count the bytes a phase used rather than the bytes the volume
moved.  HDD-backed and SSD-backed volumes are network volumes on hard disk
drives and on solid-state drives.  In the first two groups the phase is a
second phase, which reads whole buckets in file order: before the fixes at
split column 13, with one request at a time, and after them at split column 12.  After the fixes each of its units is one
bucket, read as one span by one thread, so of the reader changes only the wider
read-ahead can act on it.  In the last two it is a first phase, which
reads one 64\,KB span per bucket, so its reads are slower at the same reader
settings.  A dash marks a measurement not taken.}
\label{tab:ioclass}
\small
\setlength{\tabcolsep}{4pt}
\begin{tabular}{@{}L{200pt}rr@{}}
\toprule
Measurement & \begin{tabular}[b]{@{}r@{}}HDD-backed\\volume\end{tabular}
  & \begin{tabular}[b]{@{}r@{}}SSD-backed\\volume\end{tabular} \\
\midrule
\multicolumn{3}{@{}l}{\emph{Cause 2, before: 128\,KB read-ahead, split column 13}} \\
Second-phase read & 30 & 280 \\
Phase write, beside that read & --- & 46 \\
Sequential read, 128\,KB read-ahead size & 24 & --- \\
Time for that phase, in hours & 13.7 & 1.6 \\
\multicolumn{3}{@{}l}{\emph{Cause 2, after: 16\,MB read-ahead, split column 12}} \\
Sequential read, 16\,MB read-ahead size & 249 & --- \\
Second-phase read, whole buckets, one span per unit & 193 & 574 \\
Phase write, beside that read, into a file not yet fully written & 152 & 903 \\
Time for that phase, in hours & 2.7 & 1.0 \\
\midrule
\multicolumn{3}{@{}l}{\emph{Cause 3: writing where the file already has pages}} \\
Phase write, spans at any offset & 5 & 46 \\
Phase write, spans starting on a page boundary & 72 & 782 \\
Time for that phase before, in hours & 47, projected & --- \\
Time for that phase after, in hours & 8.0 & 1.9 \\
\midrule
\multicolumn{3}{@{}l}{\emph{Cause 4: reading spans out of file order}} \\
Phase read with a 16\,MB read-ahead size & 46 & 175 \\
Average read reaching the volume then, in kilobytes & 230 & --- \\
Phase read with random-access advice, sixteen requests outstanding & 70 & --- \\
Phase read with random-access advice, sixty-four requests outstanding & 77 & 973 \\
Phase write, beside the sixteen-request read & 184 & --- \\
Phase write, beside the sixty-four-request read & --- & 625 \\
Average read reaching the volume with the advice, in kilobytes & 40 & --- \\
Time for that phase, in hours & 4.3 & 1.3 \\
\bottomrule
\end{tabular}
\end{table}

\begin{table}[t]
\caption{Span length, set by the split column and the memory budget together,
decides whether the latency or the bandwidth of a volume limits a phase.  In
the first phase of a row a unit reads one span from each bucket.  ``Span'' is
their average length: the size of the array file that phase reads, divided by
the number of buckets and by the units per phase.  ``Vertices'' is vertices per side.  The row at 26
vertices is the $\sawcount{26}$ campaign.  The rows at 27 vertices are the
abandoned cloud attempt at $\sawcount{27}$, and the last is the setting its
machines moved to after the measurements of Table~\ref{tab:ioclass}.}
\label{tab:spans}
\small
\begin{tabular}{@{}lrrrr@{}}
\toprule
Machine & Vertices & Split column & Units per phase & Span \\
\midrule
Desktop & 25 & 8 & 128 & 4.1\,MB \\
Cloud & 26 & 10 & 512 & 720\,KB \\
Cloud & 27 & 13 & 4096 & 32\,KB \\
Cloud & 27 & 12 & 4096 & 64\,KB \\
\bottomrule
\end{tabular}
\end{table}

\subsection{Checkpoint and resume}

After every phase the engine writes a checkpoint under a temporary name,
flushes it to the drive and renames it into place, so it survives a power loss
as well as a killed process.  The checkpoint records the moduli, the grid size,
the split column, the number of phases done, the running hash, the byte
counter, and the digest of the array file that the next phase reads.  A resume
redoes the interrupted phase from its start.  It refuses a checkpoint whose
moduli, grid size or split column differ from the ones it was given, or whose
array file has the wrong size.  Before it continues it re-derives the digest
of that array file from the drive, at the cost of one read of the file, so a
resume onto a damaged array stops instead of carrying the damage into the
computed value.

Every resume appends a manifest line naming the phase it rewinds to, the
running hash and the array digest at that point, and the engine version that
resumed.  The verifier checks each rewind against the manifest's own history
(verifier check~2, Table~\ref{tab:checks}) and warns when a pass was resumed
onto a different engine version, as pass~0 of $\sawcount{26}$ was
(Section~\ref{sec:results}).  The bytes an interrupted phase wrote before it
stopped are not in the byte counter, and the resume line records an upper
bound on them.

A test in the default suite stops a pass partway and resumes it, and the
residue, final hash and bytes written equal those of an uninterrupted pass.
Three more tests resume when the other array file is the one to be read,
resume with a changed modulus or split column (refused), and resume onto a
checkpointed array with one bit flipped (stopped).  A separate script kills a
pass at 20 vertices per side mid-phase and resumes it, and the residue, final
hash, bytes written and transitions again equal the uninterrupted pass's.
When the provider reclaims an interruptible cloud machine, the pass therefore loses only the interrupted
phase and one read of an array file.

\subsection{Implementation and testing}
\label{sec:impl}

Table~\ref{tab:programs} lists the programs.  The engine is written in Rust, and its only code
marked unsafe is the system call that passes the read-ahead advice of cause~4
to the kernel.

\begin{table}[t]
\caption{The programs, one name each, and the programs whose source each one
uses (a dash means none).  The verifier and the reconstruction tool use the
engine's library for the array layout, the manifest and the residue
arithmetic.}
\label{tab:programs}
\small
\setlength{\tabcolsep}{4pt}
\begin{tabular}{@{}L{78pt}L{138pt}lL{58pt}@{}}
\toprule
Program & Role & Language & Shares code with \\
\midrule
Python prototype & the reference sweep that the engine was ported from & Python & --- \\
half-grid prototype & sweeps the two parts of the grid and tests the joining
  condition of Section~\ref{sec:discussion} & Python & Python prototype \\
engine & the sweep, in memory or on disk, with the integrity layer & Rust & --- \\
verifier & checks a finished pass against its manifest and prints the
  attestation (Section~\ref{sec:verifier}) & Rust & engine \\
reconstruction tool & reconstructs the value from the residues of a campaign
  and locates a single wrong residue (Section~\ref{sec:integrity}) & Rust &
  engine \\
reconstruction re-check & repeats the reconstruction, and every reconstruction
  that leaves out two moduli & Python & --- \\
separately written Hamiltonian program & Hamiltonian cycles and paths with its own
  state encoding and a hash map, ported from a Python program of the same design
  & Rust & engine's modular-arithmetic types only \\
drawing check & enumerates partial drawings directly and compares them with the
  prototypes' counts and joining condition & Python & both prototypes \\
separately written lemma check & checks the joining lemma and the lemmas
  of its proof on small grids, from the definitions of
  Appendix~\ref{app:glue} alone & Python & --- \\
\bottomrule
\end{tabular}
\end{table}

On every change pushed to the repository, the test machine, a hosted Linux
machine, checks formatting and compiler warnings and runs the 188 tests of the
default suite.  They include the exact values $\sawcount{2}$ to $\sawcount{14}$ under the present state encoding and
under the engine's first one, which stored a partner index in every slot
(Figure~\ref{fig:growth}), and the array size against the state-count formula
at the same sizes.  Other tests compare every state and its count with the
Python prototype on three small grids, compare the two encodings layer by layer
up to 10 vertices per side, and require results identical bit for bit across
thread counts and, for each change of Section~\ref{sec:ioclass}, manifests
identical byte for byte to the previous engine version's.  From the third push
of 1~September to 12~December 2026, the warning check failed on every push and
stopped each run before the tests.  In that time the suite ran on the desktop,
from 3~September within the regression test below, and on each rented machine
before its campaign, as a step of the setup scripts.  The test machine now uses
the desktop's compiler version, and the suite passes there.

The regression test, a longer set of tests that we run after every engine
change, checks the residues of $\sawcount{15}$ to $\sawcount{21}$ modulo
$2^{61}-1$ against the published values, runs one on-disk pass at 21 vertices
per side whose final hash must equal a recorded value, and runs the verifier on
that pass.  Its long form adds $\sawcount{22}$, $\sawcount{23}$ and
\seq{A003763}(10).

The Hamiltonian tests check the rule changes of Section~\ref{sec:variants}
against the published values: \seq{A003763}(1) to \seq{A003763}(7) exactly and
\seq{A003763}(9) modulo $2^{61}-1$, \seq{A001184}(1) to \seq{A001184}(6)
exactly and \seq{A001184}(7) and \seq{A001184}(8) modulo $2^{61}-1$, and zero
at every size where parity rules out a solution.  They also compare the
separately written Hamiltonian program with the published values and the
engine's residues.

\subsection{Use of AI tools}
\label{sec:ai-use}

The author chose the problem and its goals, chose among the designs, decided
the campaigns and what to spend on them, and reviewed and changed the code.  AI tools did
much of the work at the author's direction, as follows.

\paragraph{Code, runs and text.}  We used Claude Code (Anthropic), a coding
agent, with the models Claude Opus~5 and~5.5, Claude Fable~5 and~5.1 and Claude
Sonnet~5 and~5.5, and for a few hours of campaign monitoring Claude Opus~4.8
as an automatic fallback, from 31 August 2026 until this paper was posted.  It wrote
every program of Table~\ref{tab:programs} except the two Python prototypes,
which existed before this work began, and it extended the half-grid
prototype to an odd number of vertices per side.  The prototypes themselves came from an earlier
chat with an AI assistant, most likely Claude and possibly Gemini; we kept no
record of which.

Claude Code also wrote the tests, the campaign
drivers and deployment scripts, and the scripts that generate the figures and
the generated tables.  It launched and monitored the campaigns and helped
diagnose the causes of slow input and output of Section~\ref{sec:ioclass}.  It
proposed designs that the author then chose among, including the disk
schedule and the cut of Lemma~\ref{lem:glue}, which gives the middle row's
horizontal edges to the top part.  It
searched the literature and checked our citations against their sources.  It
drafted the proofs of Appendix~\ref{app:glue} and most of the text of this
paper.

\paragraph{Reviews.}  Gemini Deep Think (Google) reviewed two parts of the
design adversarially: the disk schedule of Section~\ref{sec:engine} and the
argument behind the joining lemma for an odd number of vertices per side.  Its
first review of the disk schedule found a real flaw, which was fixed before the
schedule was built.  It also gave one of the reviews of the written proof
of Appendix~\ref{app:glue}.
Fresh Claude Code sessions, which had not seen the work, reviewed the proof of Appendix~\ref{app:glue} and audited drafts of this paper.  One of
them wrote the separately written lemma check, which we adopted unchanged apart from its comments.

\paragraph{What this means for the results.}  Each reproduced term matches a
value that others computed and published, so for those terms the tools'
output is checked against work done without them.  The new terms are
different.  They rest on programs the tool wrote, checked by the means that
Table~\ref{tab:results-ham} and Section~\ref{sec:threats} describe.  The
programs we call separately written came from separate sessions of the same
tool.  They share no code beyond what
Table~\ref{tab:programs} lists, but they may share the tool's habits, so we do not
count them as independent in the sense of two human teams.  The proofs of
Appendix~\ref{app:glue} were reviewed by the tools above, in sessions separate
from the one that drafted them, and tested by programs at small sizes.  No
human has checked them line by line.  The author is
responsible for all of the paper, including what the tools produced.

%% file: sections/integrity.tex
\section{An integrity layer with a stated fault model}
\label{sec:integrity}

\subsection{The fault model}

We defend against random hardware faults: a processor that occasionally
computes a wrong result, a memory word that flips, a byte that changes on disk
between the phase that writes it and the phase that reads it.  Fleet studies
find processor cores that return wrong answers, sometimes
reproducibly~\citep{dixit2021sdc,hochschild2021cores,wang2023sdc}.  In a large server fleet with error-correcting memory, more than 8\% of
memory modules saw at least one correctable error per year~\citep{schroeder2009dram}.  A
study of 1.53 million hard disk drives over 41 months found more than
400\,000 checksum mismatches, blocks read back changed with no error reported
by the drive~\citep{bairavasundaram2008corruption}.  Those were hard
disks, not the solid-state drives we used.

Such faults matter at campaign scale.  The ten passes that reproduce
$\sawcount{27}$, the largest term we reproduce, took 34.7 days of
wall clock, $1.85 \times 10^{15}$ transitions and 685.5\,TB of writes
(Section~\ref{sec:results}).  The campaigns that reconstruct $\sawcount{26}$,
$\sawcount{27}$ and \seq{A003763}(14) ran on rented machines with
error-correcting memory (Section~\ref{sec:faults-observed}).  Our desktop, a
consumer machine without it, computed $\sawcount{25}$ and the Hamiltonian terms
held in memory (Section~\ref{sec:results}).

We do not defend against a dishonest operator, one who runs the computation
and wants a wrong value accepted.  Every digest we check comes from the computing
process, which could therefore produce a consistent manifest of a wrong
computation.  Nor do we defend against a deterministic mistake in the
program, since two executions of the same wrong code agree.
Section~\ref{sec:discussion} returns to both.

Three older lines of work bear on the mechanisms below.  Algorithm-based fault
tolerance builds checksums into the algorithm itself, starting with matrix
operations~\citep{huang1984abft}.  Memory checking tests that an unreliable memory
returns what was stored in it, using only a small amount of trusted
memory~\citep{blum1994memories}.  Certifying algorithms emit something a
reader can check~\citep{mcconnell2011certifying}.

The nearest prior work in practice is distributed primality search, which
replaced a second, independent computation of every result, judged too
expensive, with a cheap check inside the computation and a certificate
checked far faster than the computation.  GIMPS added the
in-computation check, due to Gerbicz, to its software in version 29.4 and
began using it for first tests in 2018~\citep{prime95:whatsnew,gimps:math}.
In 2020 it began replacing the second test of such a result with a proof, based
on a scheme of Pietrzak~\citep{pietrzak2019vdf}, that is verified at a small fraction of the
cost of a second test~\citep{gimps:math,gimps:news2020}.  PrimeGrid, another
distributed prime search, deployed a generalization of the proof scheme to
other exponents~\citep{li2022modexp}.

The Gerbicz check relies on the multiplicative structure of modular
exponentiation, which lets a product of checkpoint values be computed two ways
and compared~\citep[Sec.~1.1]{li2022modexp}.  Our sweep has no such structure, so the check does not carry
over.  Each layer of the sweep is, however, a linear map on the count array
modulo $p$, so the checksums of algorithm-based fault
tolerance~\citep{huang1984abft} apply.  In its plain form such a checksum
compares the sum of the counts a layer of the sweep writes with the sum
predicted from the counts it reads, each weighted by its number of allowed
successors.  It costs about one addition per state, as in stencil
computations~\citep{cavelan2019stencil}, and exact arithmetic needs no
rounding tolerance.  It detects a wrong count, a count corrupted in memory or
on disk between writing and reading, and a lost write.  It misses a count
added to the wrong state, which leaves the sum unchanged.

A randomized weighting in the manner of
Freivalds~\citep{freivalds1977probabilistic} also detects misrouted counts, but
evaluating it re-derives the successor of every state, repeating the index
computation of the layer itself.  Sparse checksum schemes afford this by
computing column checksums once per matrix and reusing them across
iterations~\citep{scholl2016sparse}, but our sweep has a different matrix for
each layer and stores none.  We implemented neither checksum, have not
measured their cost in the engine, and sample re-executions instead.

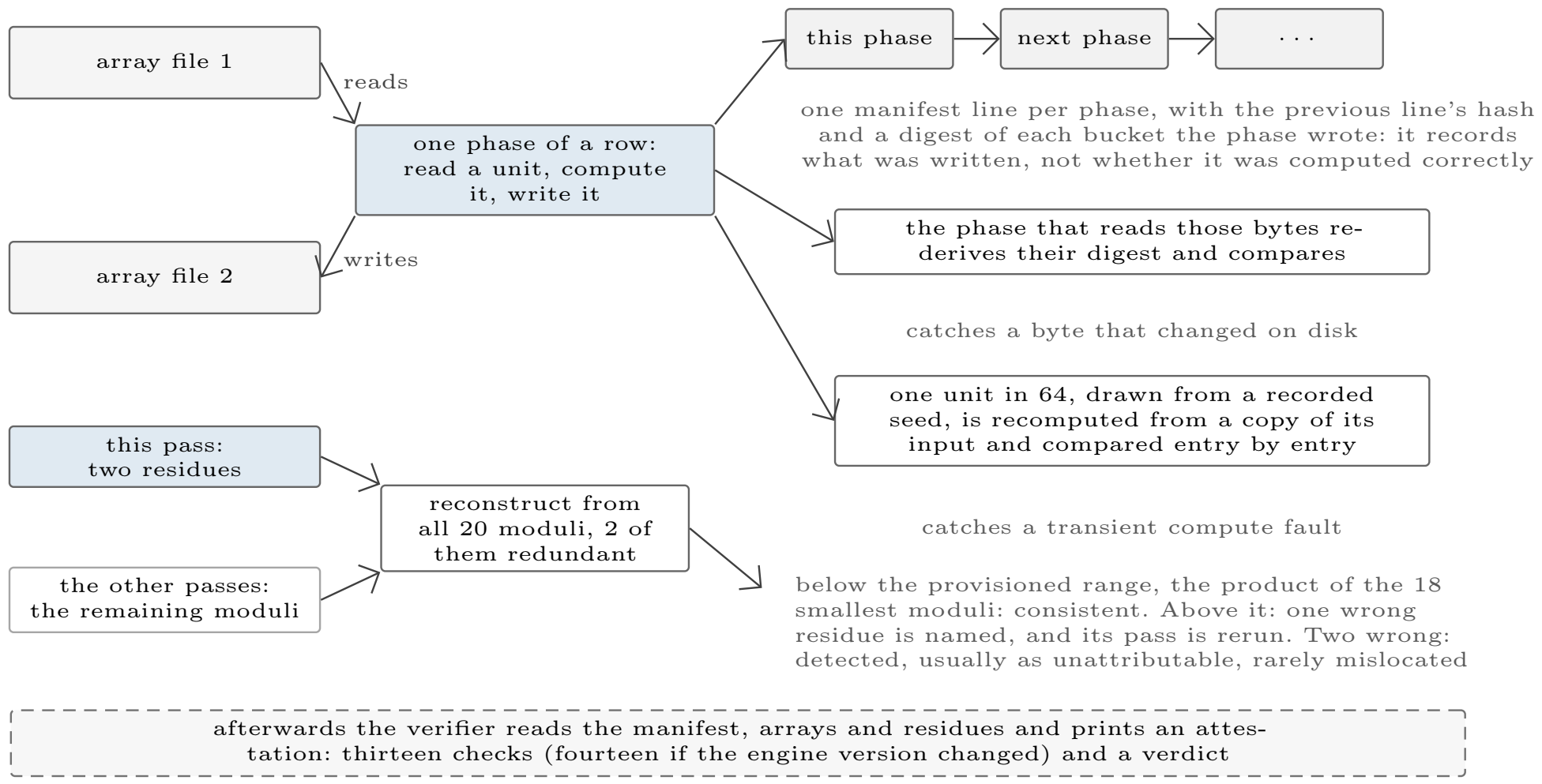
\begin{figure}[t]
\centering
\begin{tikzpicture}[
  x=1mm, y=1mm,
  bx/.style={draw=black!60, rounded corners=1pt, line width=0.45pt,
             font=\tiny, align=center, inner sep=2.5pt},
  file/.style={bx, fill=black!4, minimum width=26mm, minimum height=6mm},
  work/.style={bx, fill=figblue!12, minimum width=30mm},
  ins/.style={bx, text width=48mm},
  link/.style={bx, fill=black!5, minimum width=14mm, minimum height=5mm},
  arrowto/.style={-{Straight Barb[length=1.3mm]}, line width=0.45pt, black!75},
  cat/.style={font=\tiny, black!65, align=center}]

\node[file] (fa) at (17,60) {array file 1};
\node[file] (fb) at (17,42) {array file 2};
\node[work] (ph) at (48,51) {one phase of a row:\\ read a unit, compute\\ it, write it};
\draw[arrowto] (fa.east) -- node[font=\tiny, anchor=south west, pos=0.5,
  inner sep=1pt] {reads} (ph.north west);
\draw[arrowto] (ph.south west) -- node[font=\tiny, anchor=north west, pos=0.5,
  inner sep=1pt] {writes} (fb.east);

\node[link] (l1) at (76,62) {this phase};
\node[link] (l2) at (94,62) {next phase};
\node[link] (l3) at (112,62) {$\cdots$};
\draw[arrowto] (l1) -- (l2);
\draw[arrowto] (l2) -- (l3);
\draw[arrowto] (ph.north east) -- (l1.west);
\node[cat, anchor=north, text width=62mm] at (101,58)
  {one manifest line per phase, with the previous line's hash and a digest of
   each bucket the phase wrote: it records what was written, not whether it
   was computed correctly};

\node[ins] (rb) at (98,45)
  {the phase that reads those bytes re-derives their digest and compares};
\draw[arrowto] (ph.east) -- (rb.west);
\node[cat, anchor=north] at (98,39.5) {catches a byte that changed on disk};

\node[ins] (au) at (98,30)
  {one unit in 64, drawn from a recorded seed, is recomputed from a copy of its
   input and compared entry by entry};
\draw[arrowto] (ph.south east) -- (au.west);
\node[cat, anchor=north] at (98,23) {catches a transient compute fault};

\node[bx, fill=figblue!12, minimum width=26mm] (res) at (17,27)
  {this pass:\\ two residues};
\node[bx, minimum width=26mm, draw=black!35] (other) at (17,15)
  {the other passes:\\ the remaining moduli};
\node[bx, text width=24mm] (crt) at (48,21)
  {reconstruct from all 20 moduli, 2 of them redundant};
\draw[arrowto] (res.east) -- (crt.north west);
\draw[arrowto] (other.east) -- (crt.south west);
\draw[arrowto] (crt.east) -- (67,16);
\node[font=\tiny, black!65, anchor=west, align=left, text width=58mm] at (68.5,13)
  {below the provisioned range, the product of the 18 smallest moduli:
   consistent.  Above it: one wrong residue is named, and its pass is rerun.
   Two wrong: detected, usually as unattributable, rarely mislocated};

\node[bx, densely dashed, draw=black!55, text width=120mm, fill=black!3]
  (ver) at (65,3)
  {afterwards the verifier reads the manifest, arrays and residues and prints an
   attestation: thirteen checks (fourteen if the engine version changed) and a
   verdict};
\end{tikzpicture}
\caption{How the mechanisms of the integrity layer fit around one phase of a
pass, which reads one array file and writes the other.  The phase folds a
digest of each bucket it writes into the manifest, an append-only file whose
every line carries the hash of the line before.  Along the bottom, the value is reconstructed from the
residues of all passes, and two redundant moduli let the reconstruction name a
wrong residue, not only notice it.  The sampling rate is that of all
three campaigns of Table~\ref{tab:exposure}, and the count of moduli that of
the $\sawcount{26}$ and $\sawcount{27}$ campaigns (the \seq{A003763}(14)
campaign used sixteen).}
\label{fig:integrity}
\end{figure}

\subsection{Four mechanisms}

Figure~\ref{fig:integrity} shows how the four mechanisms fit around one phase
of a pass, and Table~\ref{tab:mechanisms} states what each catches and what it
cannot.

\begin{table}[t]
\caption{The four mechanisms of the integrity layer and the boundary of
each.}
\label{tab:mechanisms}
\small
\setlength{\tabcolsep}{4pt}
\begin{tabular}{@{}L{106pt}L{124pt}L{120pt}@{}}
\toprule
Mechanism & Catches & Does not catch \\
\midrule
Manifest of a pass & a manifest that disagrees with itself, or is damaged,
  truncated or reordered & anything about the arithmetic \\
Read-back digests & a byte changing on disk between the
  phase that wrote it and the phase that reads it & a fault inside memory or
  the processor \\
Spot-check re-execution & a transient compute fault, within the sampled
  fraction & a repeatable wrong answer, since both executions agree \\
Redundant moduli & one wrong residue among $\lanes$, located if the value
  is below $\rnsrange$ and no other residue is wrong (Theorem~\ref{thm:rns})
  & two wrong, with the value below $\rnsrange$, are always detected, usually
  as unattributable and rarely mislocated; three or more may be missed or
  mislocated \\
\bottomrule
\end{tabular}
\end{table}

\paragraph{The manifest.}
Every run of a pass appends to the pass's manifest, a plain-text file flushed
to disk as it grows.  Each manifest line ends with a \emph{chaining value}, a
BLAKE3 hash~\citep{oconnor2020blake3} of the previous line's chaining value and this line's text, so a
later edit to any line is visible.  Every digest of the integrity layer uses
this same cryptographic hash.  The lines record the pass's
parameters, every resume and the point it rewound to, the residues the pass
produced, and one line per phase carrying that phase's digests folded into a
\emph{running hash}.  The running hash after the last phase is the pass's
\emph{final hash}.

\paragraph{Read-back digests.}
Each phase re-derives the digest of the array it reads, bucket by bucket in
the writing side's order, and compares it with what the writing phase
committed to.  It compares at the end of the phase, before the phase commits
anything, so a resume reads the same damaged input and stops again.  Both
sides hash the bytes as they pass: the writing side hashes each bucket with
several threads, and each reader thread hashes the buckets it reads.  The check
reads nothing extra, because the bytes already flow through memory into the unit
buffer.  In our measurement the check's cost was too small to separate from run-to-run
variation with one pass each (Table~\ref{tab:cost}).  A separate
verification read would read every array file a second time.

\paragraph{Spot-check re-execution.}
With probability $1/64$ a unit is recomputed from a copy of its input taken
before the first execution, and the two results are compared entry by entry.
The copy is taken first, so a disagreement is a compute fault and cannot come
from the input changing between the two executions.  The sample is drawn from a seed, the number that fixes the
random choice, recorded in the manifest.  A reader can therefore say which
units were re-executed, a resume re-executes exactly the units the interrupted
run would have, and the verifier (Section~\ref{sec:verifier}) redraws the
count for every phase line, including lines a resume superseded, so a pass
cannot inflate its own coverage.  Sampling does not change the result: passes
at rates $0$, $1/8$ and $1$ produce one final hash, one residue, one byte count
and one transition count.

Spot-check re-execution samples whole units.  The expected fraction of
computation repeated equals the sampling rate at any memory budget, but the
budget decides whether the sample is non-empty.  With a budget that holds the
whole array, each phase is a single unit, and a rate of $1/64$ samples
nothing.  A sampling rate therefore means nothing without its unit count, and
the verifier fails a pass whose positive rate sampled nothing.

\paragraph{Redundant moduli.}
The computation is done modulo $\lanes$ primes, and the value is reconstructed
from the residues by the Chinese remainder theorem, which recovers an integer
from its remainders whenever the integer is below the product of the moduli.
All the counts of paths and polygons on lattices that we surveyed compute
with residues in this way, mainly to fit large numbers into machine words,
though their moduli are not always prime, only free of common
factors~\citep{clisby2012transfer,ggcount}.  Conway notes in
passing that it also gives some redundancy, because a fault in one modulus
usually produces a large inconsistency~\citep[Sec.~6.1]{conway2017design}.
Redundant residue number systems, which use more moduli than the value needs so
that errors can be detected, have been studied as error-correcting codes since
the 1960s~\citep{watson1966selfchecked,mandelbaum1972residue,barsi1973rrns}.

Our part is to make that redundancy systematic.  Two redundant moduli are fixed
in advance by the provisioning rule below, the result
is read as an error-correcting code under stated hypotheses, and the
reconstruction tool reports the verdict.  The decoding is
standard~\citep{barsi1973rrns,krishna1992rrns}.  Let $\rnsrange$, the \emph{provisioned
range}, be the product of the $\lanes - 2$ smallest moduli.  If the
reconstruction from all $\lanes$ residues is below $\rnsrange$, the set is
consistent.  Otherwise the tool reconstructs from each subset of
$\lanes - 1$ residues.  If exactly one of these omissions lands below
$\rnsrange$, the tool names the residue it leaves out as the wrong one.  If
none or several do, it reports the set as unattributable.

\begin{theorem}[location of a single wrong residue]
\label{thm:rns}
Let the $\lanes$ moduli be distinct primes.  Suppose the true value
$\truevalue$ is an integer with $0 \le \truevalue < \rnsrange$, and at most
one of the $\lanes$ residues differs from $\truevalue$ modulo its prime.
Then reconstructing from all
$\lanes$ residues lands below $\rnsrange$ if and only if no residue is wrong.
If one is wrong, then exactly one omission lands below $\rnsrange$, the omitted
index is the wrong one, and that reconstruction equals $\truevalue$.
\end{theorem}

The argument is exact, not probabilistic.  A reconstruction from a set of
residues is the unique integer from zero up to the product of those moduli that
has those residues.  If no residue is wrong, the reconstruction from all of them
is $\truevalue$, which is below $\rnsrange$.

Suppose one residue is wrong.  The reconstruction from all $\lanes$ residues
agrees with $\truevalue$ on the $\lanes - 1$ correct moduli but is not
$\truevalue$, so it equals $\truevalue + tP$, where $P$ is the product of those
moduli and $t$ is a non-zero integer.  Omitting the wrong index leaves only
correct residues, whose reconstruction is $\truevalue$, because $\truevalue$ is
below $\rnsrange$ and so below the product of their moduli.  Omitting any other
index leaves the wrong residue in play, and that reconstruction is again
$\truevalue + tP$, now with $P$ the product of the $\lanes - 2$ correct moduli
that remain.  In the reconstruction from all $\lanes$ residues and in each
omission of a correct index, $P \geq \rnsrange$, because $\rnsrange$ is the
product of the $\lanes - 2$ \emph{smallest} moduli.  So $t \geq 1$ puts the
reconstruction at or above $\rnsrange$, and $t \leq -1$ puts it below zero,
which a reconstruction cannot be.

For two wrong residues the same counting works only in part.  The
reconstruction from all $\lanes$ residues still agrees with $\truevalue$ on
$\lanes - 2$ correct moduli, so it lands at or above $\rnsrange$ and the set is
reported as inconsistent.  Every omission leaves a wrong residue in play, so
the set is usually reported as unattributable.  Rarely, omitting a correct
residue lands below $\rnsrange$, for random wrong residues with probability
about $(\lanes-2)/2^{31}$, under $10^{-8}$ at our sizes.  The tool then names
that correct residue as the wrong one and returns a wrong value.  Three or more
wrong residues may be missed or mislocated.  Both residues of one pass are
computed together, so a fault inside one pass, such as a count sent to the
wrong state, can corrupt both of them.  Such a fault is always detected, but it
is never located correctly.  Locating a faulty pass would need four redundant
moduli and a reconstruction that leaves out a pass's two residues together.

\paragraph{What the residues cannot establish.}
The same residues arise when the value is below $\rnsrange$ and one modulus
carries a wrong residue, and when nothing is wrong but the value is larger than
the set of moduli was provisioned for.  No arithmetic on the residues separates
the two.  A located fault therefore means only: \emph{if} the value is below
$\rnsrange$ and only one residue is wrong, the wrong residue is the one named.
The residues can show neither.  A fault-free campaign that fixed too few moduli
may be reported as a located fault, and so may a faulty pass, as above.  We
therefore treat a located verdict as an instruction to rerun the named pass,
and we do not accept the corrected value as a result.

To keep the value below $\rnsrange$, we fix the number of moduli in advance by the
\emph{provisioning rule}: $\lanes - 2$ must exceed $\log_2\truevalue$ divided
by $\log_2$ of the smallest modulus, which for our moduli, all just below
$2^{31}$, is slightly less than 31.  The rule takes the bit length of the
value, obtained independently before the campaign starts: from the published
value when we reproduce a term, from an estimate for a new term.  For
\seq{A003763}(14) the estimate came from the ratios of consecutive published
terms: holding the last ratio fixed gives 387 bits, and letting it keep growing
as it did over the step before gives 391, against the 434 bits of provisioned
range that sixteen moduli give.  For a new term of \seq{A007764} it would come
from the fitted growth law.

Choosing the number of moduli after seeing the reconstruction would be
circular.  So for each campaign on rented machines the number of passes, and
with it the number of moduli, is fixed in its driver script, which entered the repository before
the campaign started.  Of the desktop runs, only \seq{A001184}(11) changed its number of moduli:
its script first planned fourteen moduli, and we cut them to twelve for memory
after the 8-byte run reached 51\,GB, a change committed after the passes began
but before any reconstruction.
On every verdict the reconstruction tool prints the bit lengths of
$\rnsrange$ and of the reconstruction, and it warns when the \emph{margin},
the bit length of $\rnsrange$ less that of the value, here taken from the
reconstruction, is under one modulus.  Because an estimate can be off, the provisioning rule also asks of a
new term a margin of at least one modulus, computed from its estimate.  The
reconstructed value of every new term in this paper has such a margin
(Section~\ref{sec:results}).

\subsection{The verifier}
\label{sec:verifier}

The verifier reads the manifest of a pass and prints a one-page attestation
of the thirteen checks of Table~\ref{tab:checks}.  A pass whose manifest names
more than one engine version gets a fourteenth check, which warns.  The
verifier runs in 0.14 seconds on a pass of $\sawcount{20}$.  On a campaign pass
it reports checks 11 and 12 as skipped by design.  Check 12 instead runs once,
over the residues of all passes, when the term is reconstructed.

\begin{table}[t]
\caption{The thirteen checks of the verifier.  A failed check makes the verdict ``FAILED''.  With no failure and
no warning, the verdict says that the pass's record is internally consistent
and matches the artifacts on disk.  Check~6 warns for a pass run with sampling
switched off and fails for a positive sampling rate that drew no unit.  The
fourteenth check, for a manifest naming more than one engine version, also
warns.  Either warning gives the verdict ``consistent, BUT NOT FULLY
COVERED'', the not-fully-covered verdict.}
\label{tab:checks}
\footnotesize
\setlength{\tabcolsep}{4pt}
\begin{tabular}{@{}rL{82pt}L{246pt}@{}}
\toprule
& Check & What it compares \\
\midrule
1 & manifest chain & each line's chaining value against the hash of the
  previous one and the line's text \\
2 & running hash & each phase line's running hash against the hash of the
  previous one and that phase's digest, and each resume against the point it
  rewound to \\
3 & pass finished & the phase lines against the number of phases the grid
  size implies, and the final line's presence \\
4 & no fault injected & the manifest's declaration that the pass injected no
  fault \\
5 & read-back digests on & the manifest's declaration that every phase re-derived the
  digest of the array it read \\
6 & sample non-empty & the number of units re-executed, which must be positive
  when the sampling rate is \\
7 & sample redrawn & each phase line's count of re-executed units against the
  count the recorded seed draws for that phase \\
8 & array geometry & the number of entries in each of the two array files
  against the number recomputed from the grid size and the split column \\
9 & bytes in total & the byte counter against the write formula in its
  general form $\nverts(S_0+S_1)s$, with $S_0$ and $S_1$ the entries of the
  two array files of check~8 and $s$ the bytes per entry \\
10 & bytes per phase & each phase's bytes written against the size of the
  set of states it writes \\
11 & retained array & the array file kept at the end against the last phase's
  digest (skipped: campaign passes keep no array) \\
12 & redundant moduli & the residues of every pass of the term, read as one
  redundant set (skipped on a single pass) \\
13 & residue binding & the residue file against the residues the final line
  commits to \\
\bottomrule
\end{tabular}
\end{table}

Checks 4, 5, 7 and 13 exist because a manifest can overstate what its pass
did.  Checks 4 and 5 read the manifest's declarations instead of assuming them,
check 7 redraws the re-execution counts from the seed, and check 13 ties the
residue file, which no chain covers, to the manifest.

\subsection{What the integrity layer costs}
\label{sec:integrity-cost}

Table~\ref{tab:cost} compares six passes of $\sawcount{20}$ on the desktop
that differ in which mechanisms were on and in the memory budget.  Each
configuration ran once, and the array files fit in the page cache.  Read-back
digests added no measurable wall clock: with them on, the pass was 1.8 seconds
faster than without, which we read as noise.  Hashing is work for the
processor, so reads from the page cache, which are fast, expose its cost more
than reads from a drive would.  Sampling costs the sampled fraction of the time
the pass spends computing rather than moving bytes, 2.0\% of wall clock at the
default rate.  Every configuration produced the same final hash and the same
residue.  These are controlled measurements on one machine at one grid size.
In the campaigns, at the same rate, each pass spent less, 1.2 to 1.5\% of its
wall clock, re-executing sampled units (Table~\ref{tab:exposure}).

\begin{table}[t]
\caption{Cost of the integrity layer: six passes of $\sawcount{20}$ on the
desktop.  The first four differ only in which mechanisms were on, at a memory
budget that divides the pass into 320 units.  The bottom two use a budget at
which a phase is a single unit, so at the default rate the sample is empty and
the verifier fails the pass.  A pass at rate $0$ gets the not-fully-covered verdict
instead (Table~\ref{tab:checks}).  ``Read-back'' is read-back digests,
``sampling'' is spot-check re-execution, and ``Budget'' is the memory
budget.  ``Cost of sampling'' is the time the engine's own timer measured
re-executing the sampled units, and its share of the pass's wall clock.}
\label{tab:cost}
\small
\begin{tabular}{@{}llrrr@{}}
\toprule
Mechanisms on & Budget & Wall clock & Units re-executed & Cost of sampling \\
\midrule
none & 256\,MiB & 75.1\,s & 0 of 320 & --- \\
read-back & 256\,MiB & 73.3\,s & 0 of 320 & --- \\
read-back, sampling $1/64$ & 256\,MiB & 75.2\,s & 6 of 320 & 1.5\,s (2.0\%) \\
read-back, sampling $1/8$ & 256\,MiB & 84.0\,s & 51 of 320 & 10.0\,s (12\%) \\
read-back, sampling $1/64$ & 4\,GiB & 67.9\,s & 0 of 40 & --- \\
read-back, sampling $1/8$ & 4\,GiB & 76.0\,s & 4 of 40 & 7.2\,s (9.4\%) \\
\bottomrule
\end{tabular}
\end{table}

\subsection{What fires when}

Table~\ref{tab:tamper} lists injected faults and the mechanism that caught
each, and every row is also a test in the suite.  Rows (a), (b) and (e) stop the
pass before the offending phase is committed, so the manifest ends early with
no wrong line, and the verifier fails four or five of its checks on what
survives.  Row (f), a pass resumed with a different sampling seed, keeps an
intact chain and finishes, yet is caught because the verifier redraws the
sample counts.  Row (h) is a
disclosure: a pass run with sampling off gets the
not-fully-covered verdict, and the verifier exits successfully.

\begin{table}[t]
\caption{What fires when.  Each row is one injected fault and the mechanism
that caught it.  Rows (f) and (h) corrupt nothing: they are a mistaken resume
and a pass run with one mechanism off.  Each fault is placed by hand at one
point, so the table shows that each check fires, not how often a random fault
is caught.}
\label{tab:tamper}
\small
\setlength{\tabcolsep}{4pt}
\begin{tabular}{@{}lL{168pt}L{172pt}@{}}
\toprule
& Injected & What caught it \\
\midrule
(a) & one bit in a checkpointed array file between phases & the resume, which
  re-derives that file's digest before continuing \\
(b) & one bit in an array file being written & the next phase's read-back
  digest \\
(c) & one residue of twelve, altered & the reconstruction, which named the
  modulus and the correct residue, and the corrected value matched the
  published value \\
(d) & one character of a manifest line, its chaining value left alone &
  the chain, which broke at that line \\
(e) & one entry of the second execution of a sampled unit & the comparison,
  which named the phase, row, unit and first differing entry \\
(f) & \emph{nothing}: a resume given a different sampling seed & the redrawn
  sample, which disagreed with eleven phase lines \\
(g) & one digit of the residue file, which no chain covers & the check binding
  the residue file to the manifest \\
(h) & \emph{nothing}: a pass run with sampling switched off & the
  not-fully-covered verdict \\
\bottomrule
\end{tabular}
\end{table}

\subsection{Faults observed during the campaigns}
\label{sec:faults-observed}
No verifier check failed in the ten passes that reconstruct $\sawcount{26}$,
the ten for $\sawcount{27}$ or the eight for \seq{A003763}(14), and
Table~\ref{tab:exposure} gives the exposure behind that zero.  One pass of
$\sawcount{26}$ drew a warning.  It was resumed on a new engine version, so its
manifest names two versions and it gets the not-fully-covered verdict
(Table~\ref{tab:checks}), although every mechanism ran in it.  Two passes of
$\sawcount{27}$ and one of \seq{A003763}(14) were also interrupted and
resumed, but on the same engine version, so the verifier had nothing to warn
about.

A zero is informative only together with its exposure, and even then it
admits two readings: no fault occurred in these passes, or one occurred below
what the integrity layer detects.  The second is plausible, since spot-check re-execution repeats one
unit in 64, read-back digests cover bytes on disk but not in memory, and no
mechanism here sees a fault that repeats.  The redundant moduli narrow it.
Provided the value is below $\rnsrange$, a fault that changed one final residue
would have been located, and one that changed two would have been detected.  An undetected
fault therefore left every final residue unchanged, or changed three or more
of them consistently.

The rented machines have error-correcting memory, by our own reading for one
server and by the providers' statements for the others (Table~\ref{tab:ecc}),
which makes them the easier case for this fault model.  On the $\sawcount{27}$ server, the kernel's memory-error driver
counted zero corrected and zero uncorrected errors from the boot before the
first pass to a reading after the last, with no reboot in between.  Its two
drives reported zero media errors at a reading during pass 8 and again after
pass 9.

\begin{table}[t]
\caption{Evidence that the campaign machines have error-correcting memory.
Only the first row is our own reading.  SECDED corrects one wrong bit per word
and detects two.  ``Multi-bit ECC'' is the type string the server's firmware
reports.  A virtual machine cannot read the host's correction counters, and
the server of the second row was returned before we read its counters.}
\label{tab:ecc}
\footnotesize
\setlength{\tabcolsep}{4pt}
\begin{tabular}{@{}L{78pt}L{196pt}L{64pt}@{}}
\toprule
Machine & Evidence & Source \\
\midrule
the $\sawcount{27}$ server & firmware: ``Multi-bit ECC''; the kernel's
  memory-error driver active, every memory rank in SECDED mode; zero corrected
  and zero uncorrected errors in 3\,004\,584\,s (34.8 days), from the boot
  before the first pass to after the last, with no reboot between
  & our readings, 17 and 23 October 2026 \\
the \seq{A003763}(14) server & the order confirmation lists error-correcting
  memory, and so
  does the provider's page for the model this auction configuration comes
  from~\citep{hetzner:ax101} & the provider \\
the $\sawcount{26}$ cloud machines & a general statement, given as an example
  of hardware protection, that memory is protected by error-correcting
  codes~\citep{google:sdc}; it names no machine family & the provider \\
\bottomrule
\end{tabular}
\end{table}

Our exposure says least about memory faults, the class the desktop is most
open to.  Its memory has no error correction, and no campaign on it has yet
written or run for anything close to the totals of Table~\ref{tab:exposure}.

\begin{table}[t]
\caption{The exposure behind the zero, totalled over the passes of each
campaign: ten for $\sawcount{26}$ on nine cloud machines, ten for
$\sawcount{27}$ on the $\sawcount{27}$ server, and eight for
\seq{A003763}(14) on the \seq{A003763}(14) server.  One row is per pass and says so.  For the
interrupted passes of $\sawcount{27}$ and \seq{A003763}(14), only the run that
finished each reports that row.  The one warning is the $\sawcount{26}$ pass
resumed on a new engine version.  Table~\ref{tab:ecc} gives the evidence for
error-correcting memory.  Counts of checks, and of units re-executed, come
from the verifier's reports, which sum over a pass's phase lines.  The final
manifest line of a resumed pass counts only the units of the run that finished
it, so it shows fewer.}
\label{tab:exposure}
\footnotesize
\setlength{\tabcolsep}{4pt}
\begin{tabular}{@{}L{150pt}rrr@{}}
\toprule
Measure & $\sawcount{26}$ & $\sawcount{27}$ & \seq{A003763}(14) \\
\midrule
Passes & 10 & 10 & 8 \\
Machines & 9 & 1 & 1 \\
Physical cores per machine & 8 & 16 & 16 \\
Machine hours & ${\geq}\,$469.7 & 833.9 & 689.7 \\
Written & 231.5\,TB & 685.5\,TB & 876.4\,TB \\
Written to & SSD-backed volume & local NVMe drives & local NVMe drives \\
Units re-executed & 4\,060 of 266\,240 & 17\,230 of 1\,105\,920 & 56\,152 of 3\,670\,016 \\
Wall clock spent re-executing them, per pass & 1.2 to 1.4\% & 1.5\% & 1.2 to 1.3\% \\
Phases whose input was checked against its digest & 520 of 520 & 540 of 540 & 448 of 448 \\
Verifier checks that failed & 0 & 0 & 0 \\
Verifier checks that warned & 1 & 0 & 0 \\
\bottomrule
\end{tabular}
\end{table}

%% file: sections/variants.tex
\section{Two more sequences from the same sweep}
\label{sec:variants}

A Hamiltonian path visits every vertex exactly once, and a Hamiltonian cycle is
such a path closed into a loop.  Their counts on square grids are long-standing
sequences with their own records.  The Hamiltonian paths between opposite
corners are \seq{A001184}~\citep{oeis:A001184}, whose term $i$ counts them on
$2i+1$ vertices per side.  Paths with free ends have their own
sequence~\citep{oeis:A120443,jacobsen2007exact}, and so do cycles,
\seq{A003763}~\citep{oeis:A003763,pettersson2014hamiltonian}.

The sweep of Section~\ref{sec:background} counts both the Hamiltonian paths
between opposite corners and the Hamiltonian cycles, after small changes to its
transition rule.  Adapting
a program for self-avoiding walks to related counts is not new.  The 2013
report modified its program to count all cycles,
\seq{A140517}~\citep[Sec.~5]{iwashita2013grid}.
\citet[arXiv v2, Sec.~3]{bousquetmelou2005saw} counted the walks crossing a
square by length up to 18 vertices per side, and their Table~6 gives counts of
Hamiltonian paths, the longest of those walks, up to 17 vertices per side.

Hamiltonian cycles have also been counted on grids of fixed width and any
length.  \citet{stoyan1995hamiltonian} build one finite automaton per width.
\citet{blanco2026hamiltonian} recently implemented their method and give
generating functions for widths 2 to~10.  The only square grid whose count their
article states has $10 \times 10$ vertices.

Below are the rule changes, the parity facts that decide which grid sizes have
any solutions, and one mistake that produced a plausible wrong value.

\subsection{Hamiltonian paths between opposite corners}

Before an edge decision, a slot counts as degree zero if it is free and not
the blocked position, one if it holds a loose end, and two at the blocked
position.  A path visits every vertex exactly when no vertex is left at degree zero and only the two corners are left at degree one.
Two changes to the transition rule of Appendix~\ref{app:rule} enforce this.  At
a horizontal edge whose left vertex has degree zero, the edge may not be
skipped, because otherwise that vertex could get at most the edge below it,
which is present only below a loose end.  At the vertical edge below the last
vertex of a row, a state whose slot for that vertex is free and not the
blocked position has no successor, because that vertex has degree zero and no
edge left.

The other vertical decisions need no test.  Under the first change, a vertex
at degree zero takes the edge to its right, which leaves a loose end in its slot,
so the slot is no longer free.  A test in the suite checks this step on every
state of small grids.  A free slot at any other vertical decision is therefore
a vertex with two edges.

\subsection{Hamiltonian cycles}

A cycle has no ends, so no state has a corner-linked end, the start height
(Section~\ref{sec:engine}) is zero instead of one, and the number of cycles is
the count of the empty state, with no loose end, after the final edge
decision.  A third change to the rule allows closing a pair of adjacent loose
ends into a cycle only on the sweep's last layer.

This loses no cycle.  The last vertex the sweep visits is a corner.  Both of
its edges belong to every Hamiltonian cycle, and its horizontal edge is the
last one the sweep decides.  So every Hamiltonian cycle closes on the final
layer.

Our first version of the rule allowed the closure anywhere, on the reasoning
that the ban on vertices of degree zero would rule out any cycle closed early.
It does not.  After an early closure the empty state starts a fresh component,
so the sweep counts every spanning set of disjoint cycles rather than the
single spanning cycle.  The wrong rule gives 18 where the published value is 6
on a grid of $4 \times 4$ vertices, and 13\,903 where the published value is
1\,072 on $6 \times 6$.

Such an error is deterministic: every execution gives the same wrong value.
The integrity layer of Section~\ref{sec:integrity} detects faults that make two
computations of the same quantity disagree, so it cannot see the error.  Only
a value computed elsewhere catches it, here the published values at 4 and 6
vertices per side.  The path and cycle rules are therefore both checked
against published values (Table~\ref{tab:variant-checks}).

\subsection{Parity: which sizes have any solutions}

Colour the grid like a chessboard.  A path alternates colours, and opposite
corners have the same colour at every grid size, because their coordinates
differ by an even amount.  So a Hamiltonian path between them exists only when
the number of vertices, and hence of vertices per side, is odd.  At the other
sizes the sweep returns zero.  There \seq{A121788}, indexed by cells per side,
lists what its database entry calls ``crossing Hamiltonian
walks''~\citep{oeis:A121788}: at these sizes, the paths between opposite
corners that visit all but one vertex, as Section~9 of
\citet{bousquetmelou2005saw} defines them.  Our rule does not count them.  At
the odd sizes the two sequences agree: for $i \ge 1$,
$\seq{A001184}(i) = \seq{A121788}(2i)$.  A closed path
needs as many vertices of one colour as of the other, so Hamiltonian cycles exist only when the number of vertices per
side is even.

\subsection{What this costs}

The count array is smaller for cycles.  With no corner-linked end, the state
set has $\Motz{\nverts} + \Motz{\nverts-1}$ members, against
$\Motz{\nverts+1} - \Motz{\nverts-1}$ for paths, as in the 2013
report~\citep[Sec.~5]{iwashita2013grid}.  At 28 vertices per side the cycle
array is 0.54 times the size of the path array.  Of the two array files of a
pass (Section~\ref{sec:engine}), the one for row boundaries then holds
$\Motz{\nverts}$ entries and the one for phase boundaries
$\Motz{\nverts} + \Motz{\nverts-1}$, so by the write formula a pass at 28
vertices per side with 8-byte entries writes 109.55\,TB.

Under the Hamiltonian rules many entries stay zero at every layer.
Table~\ref{tab:variant-states} gives the peak number of live states against
the array size for each Hamiltonian term we computed in memory.  About a third
of the entries are live, for paths and cycles alike, and the fraction falls
slightly with size.  Under the \seq{A007764} rule every entry
is live, at every size we measured (Figure~\ref{fig:growth}).  The array layout
of Section~\ref{sec:engine} still gives every frontier state an entry.  A
layout over the reachable states alone would save that space, but it would
need a way to number them without gaps, which we do not have.

\begin{table}[t]
\caption{Live fraction of the count array under the Hamiltonian rules, for the
five Hamiltonian terms of Table~\ref{tab:results-ham} computed in memory.  ``Peak live
states'' is the largest number of states with a non-zero count at any layer,
as the engine reports it.  A state whose count is divisible by every modulus
of the pass is not counted, so the figure can depend on the moduli.  At 24
vertices per side the passes report 1\,409\,045\,819 or 1\,409\,045\,820, and
we give the larger.  Every other table row is the same for all its moduli.
``Array entries'' is $\Motz{\nverts+1} - \Motz{\nverts-1}$ for paths
(equation~\eqref{eq:statespace}) and $\Motz{\nverts} + \Motz{\nverts-1}$ for
cycles.  ``Live'' is the first count over the second.}
\label{tab:variant-states}
\small
\begin{tabular}{@{}lrrrr@{}}
\toprule
Problem & \begin{tabular}[b]{@{}r@{}}Vertices\\per side $\nverts$\end{tabular} & Peak live states & Array entries & Live \\
\midrule
Paths between opposite corners & 19 & 16\,223\,187 & 44\,315\,637 & 36.6\% \\
 & 21 & 122\,496\,390 & 349\,911\,204 & 35.0\% \\
 & 23 & 938\,109\,450 & 2\,791\,964\,574 & 33.6\% \\
Cycles & 22 & 184\,037\,880 & 543\,310\,782 & 33.9\% \\
 & 24 & 1\,409\,045\,820 & 4\,322\,488\,212 & 32.6\% \\
\bottomrule
\end{tabular}
\end{table}

Paths between opposite corners need the count array of \seq{A007764}, which
fits in the desktop's memory up to 24 vertices per side
(Table~\ref{tab:engine-perf}).  So the three new path counts, at 19, 21 and 23
vertices per side, were computed in memory.

The cycle term \seq{A003763}(14), at 28 vertices per side, ran on one
dedicated server (Section~\ref{sec:results}) and applied
$7.64 \times 10^{13}$ transitions per pass.  That is about one seventh to one
eighth of our estimate for $\sawcount{28}$, $5.7 \times 10^{14}$ per pass: the
$1.85 \times 10^{14}$ measured for each pass of $\sawcount{27}$, times the
growth of 3.08 measured from $\sawcount{26}$ to $\sawcount{27}$.

Counting all simple cycles, \seq{A140517}~\citep{oeis:A140517}, needs the same
count array as the Hamiltonian cycles.  The 2013 report counted them in about
half the memory and half the time of its path computation at the same
size~\citep[Sec.~5]{iwashita2013grid}.  The next term of \seq{A140517}, on
$28 \times 28$ vertices, would need the array of our cycle campaign and, we
expect, about half the work per pass of $\sawcount{28}$, though we have not
measured its transitions.  It is within reach of the same kind of server, and
we did not attempt it.  The computation for the gerrymander
sequence~\citep{oeis:A348456} carries a polynomial in the area with each
state~\citep{guttmann2023gerrymander}, so its array is larger than the cycle
array.  Self-avoiding walks
contained in a square rather than crossing it are a further
variant~\citep{guttmann2022within}.

%% file: sections/results.tex
\section{Results}
\label{sec:results}

\subsection{What is measured where}

We report campaign figures and performance figures separately.  The
campaigns ran on several machines, with different engine versions between
passes and with resumes after interruptions, all recorded in the manifests.
Performance figures come from
controlled measurements on the desktop of Table~\ref{tab:hardware}, except
three kinds that come from rented machines: the transition rates of the
campaign passes, the waiting times of one pass of $\sawcount{27}$ in
Section~\ref{sec:overlap}, and the rates for the two classes of rented volume
in Table~\ref{tab:ioclass}.  Those rates are phase timings from the abandoned
cloud attempt at $\sawcount{27}$, because these volumes exist only on the
cloud machines.

The controlled measurements did not all use one engine version.  Each figure
entered the repository in the revision that added the code it measured.
Table~\ref{tab:engine-perf} and the cost of the two-residue mode come from
revision \texttt{ab94a20}, except the last row of that table, which comes from
revision \texttt{c8d4fa3}.  Table~\ref{tab:cost} and the verifier timing of
Section~\ref{sec:verifier} come from revision \texttt{19f9b1d}, the desktop
waiting times of Section~\ref{sec:overlap} from \texttt{6758307}, and the desktop
reading times of Section~\ref{sec:ioclass} from \texttt{1f733ba}.

A later revision, \texttt{1d466dd}, changed the inner loop and made the engine
in memory 10 to 16\% faster on the desktop at 20 threads.  That gain was
measured with one prime per pass at 19 and 21 vertices per side, which are not
the modes and sizes of Table~\ref{tab:engine-perf}.  So the table probably
understates the engine as released, by an amount we did not measure.

\begin{table}[t]
\caption{Machines.  ``Cores'' counts physical cores.  The cloud machines are
Google Cloud virtual machines of the C3D and C2D families, with two hardware
threads per core.  Some were interruptible, so campaign wall clock is a
range.  Every pass of $\sawcount{26}$ wrote to a 1.2\,TB network volume
backed by solid-state drives (SSD).  The abandoned first attempt at
$\sawcount{27}$ used 2.6\,TB volumes, backed by hard disk drives (HDD) on its
four C2D machines and by SSD on its two C3D machines.  It stopped when our cloud
credits ran out, and the input and output rates of Table~\ref{tab:ioclass}
come from it.  The dedicated servers, from the Hetzner server auction, each
have an AMD Ryzen 9 5950X and two 3.84\,TB datacenter NVMe drives (fast local
solid-state drives), and a scratch space that spreads writes evenly over the second
drive and the unused part of the first.  On the $\sawcount{27}$ server that
space measured 7.6\,TB (6.9\,TiB), and the \seq{A003763}(14) server used the same
layout.  ``Cost per hour'' is the hourly rate of the server plus that of its
IPv4 address, in euros, from the provider's invoice for September 2026.  The
cloud bill does not separate machines, and the desktop is ours, so those rows
give no cost.}
\label{tab:hardware}
\small
\setlength{\tabcolsep}{3pt}
\begin{tabular}{@{}lrlL{60pt}L{60pt}r@{}}
\toprule
Machine & Cores & Memory & Storage & Used for
  & \begin{tabular}[b]{@{}r@{}}Cost\\per hour\end{tabular} \\
\midrule
Desktop & 20 & 64\,GB & 2\,TB local NVMe
  & performance figures, and terms that fit in memory & --- \\
Cloud, C3D & 8 & 64\,GB & 1.2\,TB SSD-backed volume; 2.6\,TB SSD-backed volume
  & nine passes of $\sawcount{26}$ on eight machines; two abandoned
    $\sawcount{27}$ machines & --- \\
Cloud, C2D & 8 & 64\,GB & 1.2\,TB SSD-backed volume; 2.6\,TB HDD-backed volume
  & one pass of $\sawcount{26}$; four abandoned $\sawcount{27}$ machines
  & --- \\
Dedicated, $\sawcount{27}$ server & 16 & 128\,GB & 7.6\,TB local NVMe
  & the $\sawcount{27}$ campaign & \texteuro0.426 \\
Dedicated, \seq{A003763}(14) server & 16 & 128\,GB & about 7.6\,TB local NVMe
  & the eight passes of \seq{A003763}(14) & \texteuro0.429 \\
\bottomrule
\end{tabular}
\end{table}

\subsection{Terms of \seq{A007764}}

\begin{table}[t]
\caption{Terms of \seq{A007764} computed.  ``Moduli'' counts the prime moduli
used, including two redundant ones for $\sawcount{26}$ and $\sawcount{27}$.
The $\sawcount{25}$ row is one desktop pass with two residues and no
redundancy.  Each residue matches the published value modulo its prime, and the
term was not reconstructed from them.  That pass predates the manifest, and
its log records the per-phase hash chain.  ``Written'' is the total over the passes
of the campaign (Table~\ref{tab:budget} gives one pass).}
\label{tab:results-saw}
\small
\begin{tabular}{@{}llrrrrl@{}}
\toprule
Term & \begin{tabular}[b]{@{}l@{}}Vertices\\per side\end{tabular}
  & Digits & Moduli & Passes & Written & Agreement \\
\midrule
$\sawcount{25}$ & 25 & 140 & 2 & 1 & 7.82\,TB & residues of the published value \\
$\sawcount{26}$ & 26 & 151 & 20 & 10 & 231.5\,TB & published value \\
$\sawcount{27}$ & 27 & 164 & 20 & 10 & 685.5\,TB & published value \\
\bottomrule
\end{tabular}
\end{table}

For $\sawcount{26}$, ten passes over a grid of $26 \times 26$ vertices carried
twenty prime moduli, two to a pass, on nine cloud machines, with passes 0 and 1 run one after
the other on one of them (Table~\ref{tab:a26-passes}).  Reconstructing from all twenty residues gives
a value below the provisioned range, the product of the eighteen smallest
moduli, so the reconstruction tool reports it as consistent and the two
redundant moduli have nothing to correct.  The value has 502 bits against the
558 bits of the provisioned range, a margin of 56 bits, nearly two moduli.  It
matches the published $\sawcount{26}$ digit for digit.  The campaign finished
on 7 September 2026, and to our knowledge this is the first independent
reproduction of that term.

Three columns of Table~\ref{tab:a26-passes} are also cross-checks.  Every
pass wrote the same number of bytes, the number that the write formula,
equation~\eqref{eq:iobudget}, predicts.  Every pass applied the same number of
transitions, on three configurations of cloud machine and seven repository
revisions, which hold three versions of the engine's source.  And every pass re-executed the same number of sampled units, because
the seed of the sample is fixed across passes.

In nine of the ten passes, none of the thirteen verifier checks fails or warns,
and two are skipped by design (Section~\ref{sec:verifier}).  Pass 0 was resumed on a different engine
version, so the verifier reports it as consistent with its manifest but not
fully covered (Table~\ref{tab:checks}).

Wall clock depends on the machine family and on whether the provider
reclaimed the machine.  The three
longest passes are the one on the C2D family, which was never interrupted,
and two interruptible passes that were.  Pass 0 was stopped during phase 2
(counting from phase 0) and resumed from the checkpoint of phase 1.  Its log omits the time its first run spent in the unfinished phase, so
the wall clock of pass 0 and the total are lower bounds.  Pass 1 was stopped
inside phase 0 and restarted from the beginning.  The spread from shortest to
longest is at least 13\%.

For $\sawcount{27}$, ten passes over a grid of $27 \times 27$ vertices carried
the same twenty moduli as $\sawcount{26}$, two to a pass, one pass after another on the
$\sawcount{27}$ server (Table~\ref{tab:a27-passes}).  Every residue matches the
published $\sawcount{27}$ modulo its prime.  The reconstruction from all twenty
residues lies below the provisioned range, so the reconstruction tool reports it
as consistent with nothing to correct, and the value matches the published
$\sawcount{27}$ digit for digit.  The reconstruction re-check
(Section~\ref{sec:impl}) repeated the arithmetic, and all 190 reconstructions
that leave out two of the twenty residues give the same value.  To our
knowledge this is the first independent reproduction of that term.

The value has 543 bits against the 558 bits of the provisioned range, a
margin of 15 bits, less than one modulus, which is why the reconstruction
tool printed a warning.  Theorem~\ref{thm:rns} locates a wrong residue only if
the value lies below the provisioned range and at most one residue is wrong,
and the residues alone can show neither.  As for every
reproduced term, the provisioning rule of Section~\ref{sec:integrity} takes
the first, the bound on the value, from the published value, which does lie
below the range.  The match with the published value does not depend on the
margin, because the twenty moduli together cover more than 600 bits.  The three
cross-checks of the $\sawcount{26}$ passes hold here too, and in all ten passes
no verifier check fails or warns, with the same two skipped by design.

Passes 3 and 7 were each interrupted once, on 30 September and on 15 October,
when the operating system's daily automatic update restarted the service that
runs the engine.  Each interrupted pass resumed from its last
checkpoint on the same engine version, redid the interrupted phase, and counted
the resume in its manifest.  The bytes the interrupted phase wrote are not in
the byte counter, and the manifest bounds them by one phase's worth.  Each
interruption cost about an hour and a half (Table~\ref{tab:a27-passes}).  The
ten passes ran from 18 September to 23 October 2026.  After the restart of 15 October we
excluded the service from these restarts on both dedicated servers.

\begin{table}[t]
\caption{The ten passes that reconstruct $\sawcount{26}$, a grid of
$26 \times 26$ vertices.  Each pass carried two 31-bit moduli $2^{31}-d$, with
$d$ in the second column.  C3D and C2D are the machine families of
Table~\ref{tab:hardware}.  The provider may reclaim an interruptible machine
but not a standard one, and a pass on a reclaimed machine resumes.  A wall clock marked
${\geq}$ is a lower bound: pass 0's cell is its resumed run (50.05\,h) plus the
two phases its first run finished (1.04\,h).  Pass 1's cell is its restarted run
alone.  ``Failed'' counts failed verifier checks.}
\label{tab:a26-passes}
\footnotesize
\setlength{\tabcolsep}{4pt}
\begin{tabular}{@{}rrlrrrrr@{}}
\toprule
Pass & Moduli, $d$ & Machine & Wall clock & Written & Transitions & Units re-executed & Failed \\
\midrule
0 & 1, 19    & C3D, interruptible & ${\geq}\,$51.09\,h & 23.15\,TB & $6.001\times10^{13}$ & 406 of 26\,624 & 0 \\
1 & 61, 69   & C3D, interruptible & 49.96\,h & 23.15\,TB & $6.001\times10^{13}$ & 406 of 26\,624 & 0 \\
2 & 85, 99   & C3D, standard      & 45.23\,h & 23.15\,TB & $6.001\times10^{13}$ & 406 of 26\,624 & 0 \\
3 & 105, 151 & C2D, standard      & 50.27\,h & 23.15\,TB & $6.001\times10^{13}$ & 406 of 26\,624 & 0 \\
4 & 159, 171 & C3D, interruptible & 45.64\,h & 23.15\,TB & $6.001\times10^{13}$ & 406 of 26\,624 & 0 \\
5 & 225, 249 & C3D, interruptible & 45.44\,h & 23.15\,TB & $6.001\times10^{13}$ & 406 of 26\,624 & 0 \\
6 & 295, 325 & C3D, interruptible & 45.73\,h & 23.15\,TB & $6.001\times10^{13}$ & 406 of 26\,624 & 0 \\
7 & 379, 399 & C3D, standard      & 45.47\,h & 23.15\,TB & $6.001\times10^{13}$ & 406 of 26\,624 & 0 \\
8 & 411, 469 & C3D, standard      & 45.33\,h & 23.15\,TB & $6.001\times10^{13}$ & 406 of 26\,624 & 0 \\
9 & 477, 511 & C3D, standard      & 45.53\,h & 23.15\,TB & $6.001\times10^{13}$ & 406 of 26\,624 & 0 \\
\midrule
All & 20 moduli & 9 machines & ${\geq}\,$469.7\,h & 231.5\,TB & $6.001\times10^{14}$ & 4\,060 of 266\,240 & 0 \\
\bottomrule
\end{tabular}
\end{table}

\begin{table}[t]
\caption{The ten passes that reconstruct $\sawcount{27}$, a grid of
$27 \times 27$ vertices, with the moduli and columns of
Table~\ref{tab:a26-passes}.  All ten ran one after another on the
$\sawcount{27}$ server of Table~\ref{tab:hardware}, on one engine version, with
split column 13 and 64 reader threads.  The eight uninterrupted passes each
peaked at 64.4\,GB (60.0\,GiB) of resident memory.  Passes 3 and 7 were each
interrupted once and resumed.  Their wall clock includes the interruption, their
logs give the peak of the resumed run alone, 55.7\,GB (51.9\,GiB), and their
manifests bound the bytes of the interrupted phase, which the byte counter
omits, at 1.08\,TB each.  Wall clock spreads by 2.1\%.  No pass drew a
warning.}
\label{tab:a27-passes}
\footnotesize
\setlength{\tabcolsep}{2.5pt}
\begin{tabular}{@{}rrlrrrrr@{}}
\toprule
Pass & Moduli, $d$ & Machine & Wall clock & Written & Transitions & Units re-executed & Failed \\
\midrule
0 & 1, 19    & dedicated               & 82.90\,h & 68.55\,TB & $1.851\times10^{14}$ & 1\,723 of 110\,592 & 0 \\
1 & 61, 69   & dedicated               & 83.17\,h & 68.55\,TB & $1.851\times10^{14}$ & 1\,723 of 110\,592 & 0 \\
2 & 85, 99   & dedicated               & 83.01\,h & 68.55\,TB & $1.851\times10^{14}$ & 1\,723 of 110\,592 & 0 \\
3 & 105, 151 & dedicated, resumed once & 84.61\,h & 68.55\,TB & $1.851\times10^{14}$ & 1\,723 of 110\,592 & 0 \\
4 & 159, 171 & dedicated               & 83.19\,h & 68.55\,TB & $1.851\times10^{14}$ & 1\,723 of 110\,592 & 0 \\
5 & 225, 249 & dedicated               & 83.14\,h & 68.55\,TB & $1.851\times10^{14}$ & 1\,723 of 110\,592 & 0 \\
6 & 295, 325 & dedicated               & 83.13\,h & 68.55\,TB & $1.851\times10^{14}$ & 1\,723 of 110\,592 & 0 \\
7 & 379, 399 & dedicated, resumed once & 84.54\,h & 68.55\,TB & $1.851\times10^{14}$ & 1\,723 of 110\,592 & 0 \\
8 & 411, 469 & dedicated               & 82.96\,h & 68.55\,TB & $1.851\times10^{14}$ & 1\,723 of 110\,592 & 0 \\
9 & 477, 511 & dedicated               & 83.22\,h & 68.55\,TB & $1.851\times10^{14}$ & 1\,723 of 110\,592 & 0 \\
\midrule
All & 20 moduli & 1 machine & 833.9\,h & 685.5\,TB & $1.851\times10^{15}$ & 17\,230 of 1\,105\,920 & 0 \\
\bottomrule
\end{tabular}
\end{table}

\subsection{Hamiltonian paths and cycles}

Table~\ref{tab:results-ham} reports six Hamiltonian counts from the engine
under the rule changes of Section~\ref{sec:variants}.  Five fit in the
memory of the desktop and were computed there without the disk schedule, so of
the integrity layer only the redundant moduli apply to them: they have no
manifest, read-back digests or spot-check re-execution.  The sixth, the new term \seq{A003763}(14), kept its count array
on disk and carries the whole integrity layer.

Three of the five are new terms of \seq{A001184}, which counts Hamiltonian
paths between opposite corners.  To our knowledge no such count on a grid of
$19 \times 19$ or more vertices has been published.  The largest published
value is for $17 \times 17$ vertices~\citep[Table~6]{bousquetmelou2005saw},
where the database entry also stops~\citep{oeis:A001184}.  The separately written
Hamiltonian program confirmed the 19-vertex and 21-vertex counts modulo the
first two of our moduli, $2^{31}-1$ and $2^{31}-19$.  It uses a different data
structure and shares only the modular-arithmetic types with the engine
(Table~\ref{tab:programs}), but it came from a separate session of the same AI
tool (Section~\ref{sec:ai-use}).  %
The same check at 23 vertices per side was stopped twice before it finished.
The first, on a high-memory cloud machine, ended when we stopped using the
cloud machines.  The second ran modulo $2^{31}-1$ alone on the
$\sawcount{27}$ server after the $\sawcount{27}$ campaign ended, and we stopped
it after 11.7 days to limit its cost.
The 23-vertex count therefore rests on the engine alone.  The three new
values, \seq{A001184}($i$) for $i = 9$, 10 and 11, are
\begin{center}
\small
\begin{tabular}{@{}l@{\quad}l@{}}
$i = 9$ & \texttt{3624535898 3731023881 3608243449 9102953622 0887894903} \\
 & \texttt{58} \\
$i = 10$ & \texttt{1061560749 4189598975 8149020889 9122032990 1669217260} \\
 & \texttt{6529748551 93818} \\
$i = 11$ & \texttt{6900251970 3020323628 6433324333 0663001614 2751734004} \\
 & \texttt{6501809453 8353223823 37695594} \\
\end{tabular}
\end{center}

The reproduced terms \seq{A003763}(11) and \seq{A003763}(12) match the
published values.  Their margins are under one modulus.  As for every reproduced term, the upper
bound on the value that Theorem~\ref{thm:rns} assumes comes from the published
values.

\begin{table}[t]
\caption{Hamiltonian counts from the engine under the rule changes of
Section~\ref{sec:variants}.  \seq{A001184}($i$) counts Hamiltonian paths
between opposite corners on $2i+1$ vertices per side, and \seq{A003763}($i$)
Hamiltonian cycles on $2i$ vertices per side.  ``Method'' says where the count array lived:
in the desktop's memory, updated in place, or on disk under the disk schedule
of Section~\ref{sec:engine}, on the \seq{A003763}(14) server of
Table~\ref{tab:hardware} with the whole integrity layer on.  The provisioned
range is the product of the moduli other than the two redundant ones, and
``Margin'' is its bit length less that of the reconstructed value, so a margin
under 31 bits is under one modulus.  ``Reproduction'' marks a published term that our value matches,
which checks the rule changes.  ``Confirmed''
means the separately written Hamiltonian program (Table~\ref{tab:programs}),
from a separate session of the same AI tool (Section~\ref{sec:ai-use}),
computed the same residues modulo two primes.  ``Engine alone'' means only the
engine has computed the term: both checks of \seq{A001184}(11) by that program
were stopped before they finished, and \seq{A003763}(14) is far beyond what it
can hold in memory.}
\label{tab:results-ham}
\footnotesize
\setlength{\tabcolsep}{4pt}
\begin{tabular}{@{}lL{56pt}rrrrlL{76pt}@{}}
\toprule
Sequence & Object & \begin{tabular}[b]{@{}r@{}}Vertices\\per side\end{tabular}
  & Digits & Moduli & Margin & Method & Status \\
\midrule
\seq{A003763}(11) & cycles & 22 & 71 & 10 & 15 bits
  & in memory & reproduction \\
\seq{A003763}(12) & cycles & 24 & 85 & 12 & 28 bits
  & in memory & reproduction \\
\seq{A003763}(14) & cycles & 28 & 118 & 16 & 43 bits
  & on disk & new, engine alone \\
\seq{A001184}(9) & paths & 19 & 52 & 10 & 76 bits
  & in memory & new, confirmed \\
\seq{A001184}(10) & paths & 21 & 65 & 12 & 97 bits
  & in memory & new, confirmed \\
\seq{A001184}(11) & paths & 23 & 78 & 12 & 51 bits
  & in memory & new, engine alone \\
\bottomrule
\end{tabular}
\end{table}

\paragraph{The new cycle count.}
\seq{A003763}(14) counts the Hamiltonian cycles on a grid of $28 \times 28$
vertices.  %
It is not in the sequence database as of 26 November 2026, and to
our knowledge no such count has been published elsewhere.  The largest published value is for $26 \times 26$
vertices~\citep{pettersson2014hamiltonian,oeis:A003763}.  Searching the
sequence database and the web for its digits found nothing.
Eight passes carried sixteen 31-bit prime moduli, two to a pass, on the
\seq{A003763}(14) server (Table~\ref{tab:ham28-passes}).  The reconstruction
from all sixteen residues lies below the provisioned range, the product of the
fourteen smallest moduli, so the reconstruction tool reports it as consistent
with nothing to correct.  The value, also in the artifact
(Section~\ref{sec:repro}), is
\begin{center}
\begin{minipage}{0.9\linewidth}
\raggedright\small\ttfamily
3708766520
1460732074
3711906345
9963546188
0769214694
6362916397
5100017459
7461360897
0313715831
3597878516
7781530187
57298302
\end{minipage}
\end{center}
\noindent It has 391 bits against the 434 bits of the provisioned range, a
margin of 43 bits, more than one modulus.  The reconstruction re-check
(Section~\ref{sec:impl}) found that the value reduces to the recorded residue
modulo each of the sixteen moduli, and that all 120 reconstructions that leave
out two of the sixteen residues give the same value.

As for $\sawcount{26}$, every pass has the same counts of bytes written,
transitions applied and sampled units re-executed.
In all eight passes no verifier check fails or
warns, with the same two skipped by design.  Pass 2 was interrupted once, on
29 September, by the same kind of automatic restart as passes 3 and 7 of
$\sawcount{27}$, and resumed in the same way.

With no published value to compare the new term against, we can only check
that it is plausible.  The second differences of $\log_{10}$ of the
sequence (Table~\ref{tab:ham28-trend}) fall smoothly from $i = 9$ to $i = 13$,
and the new term continues the trend.  This catches only gross errors.  A value
off by a factor of two would move the last second difference by 0.30, and a
value off by one part in a thousand only by about 0.0004, no more than the
trend moves from one term to the next.

No program other than the engine has checked this term, and none of ours can.
The separately written Hamiltonian program keeps its states in a hash table,
and for cycles it would already need an estimated 180\,GB of memory at
24 vertices per side.  The term is therefore not independently confirmed.  It
rests on the engine alone and on sixteen mutually consistent residues from one
server, whose consistency rules out a fault in one pass, but not a repeatable
fault of that machine or a logic error.  Two other checks bear on the cycle
rule.  The same rule changes reproduce \seq{A003763}(11) and
\seq{A003763}(12), computed in memory.  The engine on disk applies the rule
through the same transition function as the engine in memory, but for cycles
it was compared with the engine in memory only on small grids, at 10 and 12
vertices per side, where our tests require the same value and the same final
count array.

\paragraph{Terms that rest on the engine alone.}
Like \seq{A003763}(14), the new term \seq{A001184}(11) rests on the engine
alone.  It was computed in memory on the
desktop, whose memory has no error correction, by an engine version with
uncommitted changes (Section~\ref{sec:repro}).  The only check on it is that
its twelve residues are mutually consistent, which rules out a fault confined
to one pass but not a fault that the machine repeats.  For both terms, what we
checked does not cover a logic error in the rule changes of
Section~\ref{sec:variants} that shows only on grids wider than those we
compared: 24 vertices per side for cycles, where we reproduced
\seq{A003763}(12), and 21 for paths, where the separately written Hamiltonian
program confirmed \seq{A001184}(10).

The plausibility check of Table~\ref{tab:ham28-trend} also applies to the new
path terms.  The second differences of $\log_{10}\seq{A001184}(i)$ are 1.3476
and 1.3471 at $i = 7$ and 8, from published terms, and 1.3467, 1.3464 and
1.3462 at $i = 9$ to 11, from ours, so the trend stays smooth.  As for the
cycle term, this catches only gross errors.

In the work we surveyed, each new record term came from a single program,
validated, when at all, by reproducing smaller terms computed
earlier~\citep{jensen1999polygons,iwashita2012zdd,iwashita2013grid,pettersson2014hamiltonian}.
Pettersson also checked that the reconstructed value does not change when a few
more moduli are computed than the value needs~\citep[Sec.~4]{pettersson2014hamiltonian}.
Several papers state no validation~\citep{bousquetmelou2005saw,jensen2003parallel,clisby2012transfer}.
Before our campaigns, the one independent recomputation we found is Iwashita
et al.'s confirmation of Spaans's terms $\sawcount{23}$ to
$\sawcount{25}$~\citep[Sec.~5]{iwashita2013grid}.  In late 2026, its author
reports, the program behind $\sawcount{28}$ matched $\sawcount{24}$ to $\sawcount{26}$ modulo
several primes and $\sawcount{27}$ modulo one~\citep{fujiishi2026blog,oeis:A007764history}.

\begin{table}[t]
\caption{The eight passes that reconstruct \seq{A003763}(14), the Hamiltonian
cycles on a grid of $28 \times 28$ vertices, with the columns of
Table~\ref{tab:a26-passes} and the moduli of its passes 0 to 7.  All eight ran
one after another on the \seq{A003763}(14) server of Table~\ref{tab:hardware},
with split column 13, a memory budget of 20\,GiB and 64 reader threads.  Pass 2
was interrupted once and resumed.  Its wall clock includes the interruption,
and its manifest bounds the bytes of the interrupted phase, which the byte
counter omits, at 2.25\,TB.  Wall clock spreads by 1.8\%.  No pass drew a
warning.}
\label{tab:ham28-passes}
\footnotesize
\setlength{\tabcolsep}{2.5pt}
\begin{tabular}{@{}rrlrrrrr@{}}
\toprule
Pass & Moduli, $d$ & Machine & Wall clock & Written & Transitions & Units re-executed & Failed \\
\midrule
0 & 1, 19    & dedicated               & 85.28\,h & 109.55\,TB & $7.640\times10^{13}$ & 7\,019 of 458\,752 & 0 \\
1 & 61, 69   & dedicated               & 85.48\,h & 109.55\,TB & $7.640\times10^{13}$ & 7\,019 of 458\,752 & 0 \\
2 & 85, 99   & dedicated, resumed once & 86.84\,h & 109.55\,TB & $7.640\times10^{13}$ & 7\,019 of 458\,752 & 0 \\
3 & 105, 151 & dedicated               & 86.55\,h & 109.55\,TB & $7.640\times10^{13}$ & 7\,019 of 458\,752 & 0 \\
4 & 159, 171 & dedicated               & 86.34\,h & 109.55\,TB & $7.640\times10^{13}$ & 7\,019 of 458\,752 & 0 \\
5 & 225, 249 & dedicated               & 86.45\,h & 109.55\,TB & $7.640\times10^{13}$ & 7\,019 of 458\,752 & 0 \\
6 & 295, 325 & dedicated               & 86.34\,h & 109.55\,TB & $7.640\times10^{13}$ & 7\,019 of 458\,752 & 0 \\
7 & 379, 399 & dedicated               & 86.43\,h & 109.55\,TB & $7.640\times10^{13}$ & 7\,019 of 458\,752 & 0 \\
\midrule
All & 16 moduli & 1 machine & 689.7\,h & 876.4\,TB & $6.112\times10^{14}$ & 56\,152 of 3\,670\,016 & 0 \\
\bottomrule
\end{tabular}
\end{table}

\begin{table}[t]
\caption{The plausibility check on \seq{A003763}(14).  $L(i)$ is
$\log_{10}\seq{A003763}(i)$, and the second difference at $i$ is
$L(i) - 2L(i-1) + L(i-2)$.  Terms up to $i = 13$ are published, and the term at
$i = 14$ is ours.  A smooth trend says the new term is about as large as the
earlier terms predict, but it cannot see an error smaller than about one part
in a thousand.}
\label{tab:ham28-trend}
\small
\begin{tabular}{@{}rrrr@{}}
\toprule
$i$ & Vertices per side & $L(i)$ & Second difference \\
\midrule
9  & 18 & 45.239  & 1.3507 \\
10 & 20 & 57.009  & 1.3495 \\
11 & 22 & 70.127  & 1.3487 \\
12 & 24 & 84.594  & 1.3481 \\
13 & 26 & 100.408 & 1.3476 \\
14 & 28 & 117.569 & 1.3472 \\
\bottomrule
\end{tabular}
\end{table}

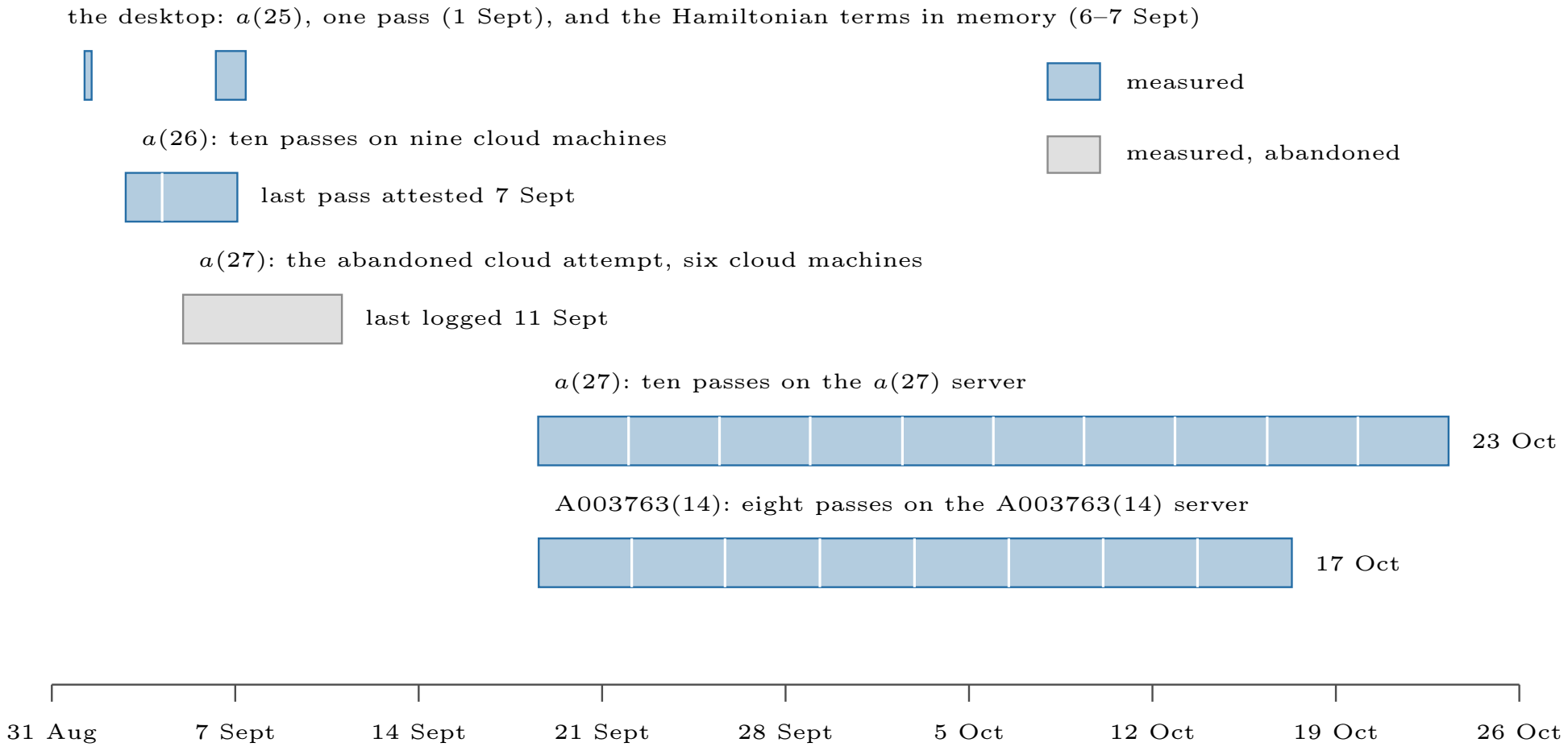
\begin{figure}[t]
\centering
\begin{tikzpicture}[
  x=2.15mm, y=1mm,
  meas/.style={draw=figblue!85, line width=0.45pt, fill=figblue!30},
  aband/.style={draw=black!45, line width=0.45pt, fill=black!12},
  tick/.style={white, line width=0.6pt},
  tny/.style={font=\tiny},
  ax/.style={black!70, line width=0.45pt}]

\filldraw[meas] (1.25,52) rectangle (1.52,56);
\filldraw[meas] (6.26,52) rectangle (7.40,56);
\node[tny, anchor=south west] at (0,56.6) {the desktop: $\sawcount{25}$, one pass (1 Sept), and the Hamiltonian terms in memory (6--7 Sept)};
\filldraw[meas] (2.82,42) rectangle (7.08,46);
\draw[tick] (4.21,42) -- (4.21,46);
\node[tny, anchor=south west] at (2.82,46.6) {$\sawcount{26}$: ten passes on nine cloud machines};
\node[tny, anchor=west] at (7.38,44) {last pass attested 7 Sept};
\filldraw[aband] (5.01,32) rectangle (11.07,36);
\node[tny, anchor=south west] at (5.01,36.6) {$\sawcount{27}$: the abandoned cloud attempt, six cloud machines};
\node[tny, anchor=west] at (11.37,34) {last logged 11 Sept};
\filldraw[meas] (18.56,22) rectangle (53.30,26);
\draw[tick] (22.01,22) -- (22.01,26);
\draw[tick] (25.48,22) -- (25.48,26);
\draw[tick] (28.94,22) -- (28.94,26);
\draw[tick] (32.46,22) -- (32.46,26);
\draw[tick] (35.93,22) -- (35.93,26);
\draw[tick] (39.39,22) -- (39.39,26);
\draw[tick] (42.86,22) -- (42.86,26);
\draw[tick] (46.38,22) -- (46.38,26);
\draw[tick] (49.84,22) -- (49.84,26);
\node[tny, anchor=south west] at (18.56,26.6) {$\sawcount{27}$: ten passes on the $\sawcount{27}$ server};
\node[tny, anchor=west] at (53.60,24) {23 Oct};
\filldraw[meas] (18.58,12) rectangle (47.32,16);
\draw[tick] (22.13,12) -- (22.13,16);
\draw[tick] (25.69,12) -- (25.69,16);
\draw[tick] (29.31,12) -- (29.31,16);
\draw[tick] (32.92,12) -- (32.92,16);
\draw[tick] (36.52,12) -- (36.52,16);
\draw[tick] (40.12,12) -- (40.12,16);
\draw[tick] (43.72,12) -- (43.72,16);
\node[tny, anchor=south west] at (18.58,16.6) {\seq{A003763}(14): eight passes on the \seq{A003763}(14) server};
\node[tny, anchor=west] at (47.62,14) {17 Oct};

\draw[ax] (0,4) -- (56,4);
\foreach \d/\lab in {0/{31 Aug}, 7/{7 Sept}, 14/{14 Sept}, 21/{21 Sept},
                     28/{28 Sept}, 35/{5 Oct}, 42/{12 Oct}, 49/{19 Oct},
                     56/{26 Oct}} {
  \draw[ax] (\d,4) -- (\d,2.6);
  \node[tny, anchor=north] at (\d,2.0) {\lab};}

\filldraw[meas] (38,52) rectangle (40,55);
\node[tny, anchor=west] at (40.4,53.5) {measured};
\filldraw[aband] (38,46) rectangle (40,49);
\node[tny, anchor=west] at (40.4,47.5) {measured, abandoned};
\end{tikzpicture}
\caption{The campaigns in calendar time (coordinated universal time), from the
dates in the campaign logs.  Each bar is one group of machines working on one
term.  Where a log gives only a bound, the bar starts at the earliest time it
allows.  The tick in the $\sawcount{26}$ bar is the earliest commit time of
the repository revisions its other eight machines ran, a lower bound for their
start.  Ticks in the two dedicated-server bars mark the passes the verifier
attested, and each of those bars ends when it attested the last pass.}
\label{fig:timeline}
\end{figure}

\subsection{Cost of a term}
\label{sec:cost-term}

Table~\ref{tab:campaign-cost} puts the three completed campaigns side by side,
and Figure~\ref{fig:timeline} places them in calendar time.  For
$\sawcount{26}$ the table gives no money figure, because one cloud
bill covers everything we ran in the cloud.  Besides the $\sawcount{26}$
campaign, it covers the abandoned attempt at $\sawcount{27}$, volumes kept
while their machines were stopped, machines for tests, and the high-memory machine
of the stopped Hamiltonian check.  In all it came to about 37\,000 New Taiwan
dollars at list price.

The byte counts omit what an interrupted phase wrote before it was redone, at
most one phase's worth.  The manifests bound it at
0.51\,TB for each of two $\sawcount{26}$ passes, at 1.08\,TB for each of two
$\sawcount{27}$ passes, and at 2.25\,TB for one \seq{A003763}(14) pass.

The basis for drive endurance differs by campaign.  The $\sawcount{26}$ passes
wrote to network volumes whose drives the provider manages, so endurance does
not apply to us.  The \seq{A003763}(14) passes wrote to two Samsung PM983 drives of
3.84\,TB that split the writes evenly, about half each.  We found no endurance
rating for that drive from its manufacturer, so the table gives bytes per drive
only.  The two KIOXIA CD7-R drives of the $\sawcount{27}$ server also split the
writes evenly, so each took about 343\,TB of the 685.5\,TB.  Their
manufacturer's rating, one drive write per day over a
five-year warranty~\citep{kioxia:cd7r}, gives 7\,008\,TB per drive, so each used 4.9\% of
it.

The drives' own counters agree with the even split.  Between readings during
pass 8 and after pass 9, each drive's count of bytes written rose by 54.3\,TB,
108.6\,TB in all, against 109.17\,TB on the engine's byte counter, a ratio of
0.995.  The earlier reading was taken while a phase of pass 8 was being
written.  The drives had counted part of that phase before the reading, and
the engine's counter counted all of it after, which explains a shortfall of up
to that phase's 1.46\,TB.  The earlier reading also has a resolution of
0.1\,TB per drive.  The drives' wear indicators, 2\% and 6\% at both readings, include use from
before we rented the server.

\begin{table}[t]
\caption{Cost of each campaign.  ``Machines'' names rows of
Table~\ref{tab:hardware}.  ``Machine hours'' sums the wall clock of the passes,
counting one machine for one hour whatever its core count: eight cores for
$\sawcount{26}$ and sixteen for the other two.  ``Written'' is the
engine's byte counter.  ``Money'' is machine hours times the hourly rate
of Table~\ref{tab:hardware}, without rented hours outside the passes, and the
cloud bill gives no separate figure for $\sawcount{26}$.  The text gives the
basis of ``Endurance used'' for each row.}
\label{tab:campaign-cost}
\footnotesize
\setlength{\tabcolsep}{4pt}
\begin{tabular}{@{}lrL{64pt}rrrrL{44pt}@{}}
\toprule
Term & Passes & Machines & \begin{tabular}[b]{@{}r@{}}Machine\\hours\end{tabular}
  & \begin{tabular}[b]{@{}r@{}}Written\\per pass\end{tabular} & \begin{tabular}[b]{@{}r@{}}Written\\in total\end{tabular}
  & Money & \begin{tabular}[b]{@{}r@{}}Endurance\\used\end{tabular} \\
\midrule
$\sawcount{26}$ & 10 & nine cloud machines, SSD-backed volumes & ${\geq}\,$469.7 & 23.15\,TB
  & 231.5\,TB & --- & does not apply \\
$\sawcount{27}$ & 10 & the $\sawcount{27}$ server, local NVMe & 833.9 & 68.55\,TB
  & 685.5\,TB & \texteuro355 & about 343\,TB per drive, 4.9\% of the rating \\
\seq{A003763}(14) & 8 & the \seq{A003763}(14) server, local NVMe & 689.7 & 109.55\,TB
  & 876.4\,TB & \texteuro296 & about 438\,TB per drive \\
\bottomrule
\end{tabular}
\end{table}

\subsection{Reproducibility}
\label{sec:repro}
The artifact is the repository this paper was built from,
\url{https://github.com/k1832/saw-grid-counts}, archived at
\url{https://doi.org/10.5281/zenodo.25129602}.  The revision ids in this paper and in its
logs and residue files are those of the working history from which the public
one was made, and the file \texttt{COMMIT-MAP.txt} gives for each the public
revision with the same program source.
It holds the source of every program of Table~\ref{tab:programs}, the tests,
the log of the separately written lemma check of Appendix~\ref{app:glue}, and
the scripts that set up and drove every campaign.  For every pass of every
finished campaign it holds the log, manifest, attestation and residues.  It holds
the reconstruction verdict and decimal value of every completed campaign, and
the decimal values of the three new terms of \seq{A001184}.  It also holds the
memory-error readings of the $\sawcount{27}$ server behind Table~\ref{tab:ecc}
and the drive readings behind the endurance figures above.  The logs and file names give grid sizes in cells per side,
one fewer than vertices per side.

\paragraph{Minutes, on any Linux machine with a Rust compiler.}  The test suite,
which the test machine runs on every push to the repository, checks $\sawcount{2}$ to $\sawcount{14}$ exactly against the
published values, the Hamiltonian rule changes against published cycle and
path counts, and the engine on disk against the engine in memory.  A small
demonstration runs six passes at 15 vertices per side with the whole integrity
layer on, attests one, reconstructs $\sawcount{15}$ from the twelve residues and
compares it with the published value, then injects the eight faults of
Table~\ref{tab:tamper}.  It took 9.33 seconds on the desktop with the engine
already built, and its log is in the artifact.

\paragraph{Hours, on the desktop.}  The same demonstration at 20 vertices per
side gives the verifier timing of Section~\ref{sec:verifier} and rows (a) to (e)
of Table~\ref{tab:tamper}, and rows (f) to (h) come from the small one.  A
companion script reruns the configurations of Table~\ref{tab:cost}.  The
regression test of Section~\ref{sec:impl} adds the published
residues of $\sawcount{15}$ to $\sawcount{21}$, an on-disk pass of
$\sawcount{21}$ whose final hash it compares with a recorded value, and, in its
long form, $\sawcount{22}$, $\sawcount{23}$ and \seq{A003763}(10).  One script
reproduces the desktop pass of $\sawcount{25}$ in Table~\ref{tab:results-saw},
and another the in-memory rows of Table~\ref{tab:results-ham}.
In the logs of that script, the passes for \seq{A001184}(9), (10) and (11) and
\seq{A003763}(11) and (12) peaked at no more than 0.81, 6.4, 25.8, 9.9 and
39.8\,GiB of resident memory, and the 40 passes that gave the residues took
12.3 hours in all.  The residue files name the engine version of each in-memory row of
Table~\ref{tab:results-ham}:
revision \texttt{c27f73b} for \seq{A001184}(9) and (10) and
\seq{A003763}(11), and revision \texttt{f32ea29} with uncommitted changes for
\seq{A001184}(11) and \seq{A003763}(12).  Those changes were not saved.  The
run script of that revision already holds the settings of the
\seq{A003763}(12) run, and those of the \seq{A001184}(11) run appear first in
the next revision, \texttt{3bde3cd}.  The files that hold the transition rule
are identical in these three revisions and in the engine version that computed
\seq{A003763}(14).
One pass of each, rerun from revision \texttt{3bde3cd} with no uncommitted changes, gave the same
residue modulo $2^{31}-1$ as the original pass.

\paragraph{Days to weeks, on rented machines.}  The campaigns are released as
the scripts that ran them, with their settings, and as the per-pass files
above.  We do not expect a reader to rerun them, but checking those
files takes seconds.  The verifier took 0.58 seconds on the desktop for the
released manifest of pass 2 of $\sawcount{26}$, and its log is in the artifact.
A reader can also reconstruct a term from its released residues and compare it
with the published value, and repeat the reconstruction re-check for
$\sawcount{27}$ and \seq{A003763}(14), including the reconstructions that
leave out two residues.  These checks cover
Tables~\ref{tab:a26-passes}, \ref{tab:a27-passes}, \ref{tab:ham28-passes}
and~\ref{tab:exposure}.  They establish what the integrity layer establishes
and no more: that the manifests, attestations and residues are consistent with
each other, not that the computation was correct.

%% file: sections/comparison.tex
\section{How this compares with neighbouring records}
\label{sec:comparison}

Table~\ref{tab:comparison} places this work beside eight efforts of
similar ambition.  Three are the closest grid
enumerations~\citep{iwashita2013grid,fujiishi2026,clisby2012transfer}, and two count
different objects on the same
lattice~\citep{pettersson2014hamiltonian,guttmann2023gerrymander}.  The others
are the ninth Dedekind number $D(9)$~\citep{vanhirtum2024d9,jaekel2023d9}, the
count $Q(27)$ of solutions of the 27-queens problem, and the integrity design
of PrimeGrid, a distributed search for large primes~\citep{li2022modexp}.
The count $Q(27)$ was computed on reconfigurable
hardware~\citep{preusser2017queens}, and its project page reports the count
and how long it took~\citep{preusser2016q27}.  It was later recounted on
graphics processors~\citep{nqueens2025gpu}.

The comparison rests on the last two columns.  Every project in the table
takes correctness seriously, but in different senses: recomputing values
someone else published, an independent second computation, a decomposition
into separately checkable pieces, or a check inside the computation itself.

\begin{table}[tp]
\caption{Neighbouring records and their evidence.  ``Verification'' is what the
authors did to gain confidence in a \emph{new} result, not in values someone
had already published.  ``Evidence'' is what a third party can inspect without
recomputing.  Wall clock shows only the scale of each undertaking.  Rows are not
comparable, because problems, years and hardware differ.  Cells mark processor
time where wall clock is absent.  For Iwashita et al., memory and wall clock are
for $\sawcount{27}$ (a trial run and a projection) and cores for $\sawcount{26}$.
A dash means unstated.  FPGA (reconfigurable hardware) and GPU (graphics
processors) replace a core count.  Memory is GPU memory for Fujiishi and host
memory per two-FPGA node for Van Hirtum et al.  PrimeGrid runs on what its
source calls hundreds of thousands of computers, written ``many''.  Our rows
give one machine's memory and physical cores (Table~\ref{tab:hardware}) and
wall clock per pass.  Passes of $\sawcount{26}$ ran one per cloud machine
except 0 and 1, which shared one.  The other two each ran sequentially on one
server.}
\label{tab:comparison}
\footnotesize
\setlength{\tabcolsep}{3pt}
\begin{tabular}{@{}L{54pt}L{40pt}L{30pt}L{24pt}L{40pt}L{80pt}L{68pt}@{}}
\toprule
Work & Result & Memory & Cores & Wall clock & Verification & Evidence \\
\midrule
Iwashita et al.\ 2013
  & $\sawcount{26}$, $\sawcount{27}$ & 1.4\,TB & 30 & 3 weeks (projected)
  & earlier terms matched.  Released driver adds one redundant modulus
  & the released program, no logs \\
Fujiishi 2026
  & $\sawcount{28}$ & 1.2\,TB & 8 GPU & 13.5\,h
  & any 37 of its 38 residues give the same value
  & program, binaries, residues, logs \\
Clisby and Jensen 2012
  & polygon series & 2.5\,TB & to 1000 & 25\,000 hours of processor time
  & none reported
  & none.  Its several moduli are for precision \\
Pettersson 2014
  & \seq{A003763}, $26 \times 26$ vertices & 160\,GB & --- & 3 core-years of processor time
  & small cases agree, and adding moduli does not change the value
  & none published \\
Guttmann and Jensen 2023
  & \seq{A348456}, $23 \times 23$ vertices & under 1\,TB & 48 & 4\,h each
  & none reported
  & none.  The values and part of the source code are public \\
Van Hirtum et al.\ 2024
  & $D(9)$ & 512\,GB & FPGA & 47\,000 FPGA hours, about 3 months (their estimate)
  & internal checks, and a concurrent computation by J\"akel
  & $4.9 \times 10^{8}$ sub-results, each checkable \\
Preu\ss er and Engelhardt 2017
  & $Q(27)$ & --- & FPGA & about a year
  & none at the time.  Reproduced independently in a preprint nine years later
  & $2.0 \times 10^{9}$ subproblem counts, now offline \\
PrimeGrid, with the scheme of Li and Gallot 2022
  & a search for record-size primes & --- & many & ---
  & a certificate, built on an in-computation check, checked far faster than
    a second computation
  & the certificate \\
\midrule
This work
  & $\sawcount{26}$, reproduction & 64\,GB & 8 & 45.2 to at least 51.1\,h per pass
  & twenty moduli, two of them redundant, a different pair per pass,
    read-back digests, and 1.5\% of the units re-executed
  & the manifest of each pass, its digests, its re-executions, its residues, and
    an attestation over them \\
This work
  & $\sawcount{27}$, reproduction & 128\,GB & 16 & 82.9 to 84.6\,h per pass
  & as for $\sawcount{26}$, with 1.6\% of the units re-executed
  & as in the row above \\
This work
  & \seq{A003763}, $28 \times 28$ vertices, new term & 128\,GB & 16
  & 85.3 to 86.8\,h per pass
  & sixteen moduli, two of them redundant, read-back digests,
    and 1.5\% of the units re-executed.  The value rests on the engine alone
  & as in the rows above \\
\bottomrule
\end{tabular}
\end{table}

The two older rows closest to our problem carry little inspectable evidence.
As far as we can determine, neither of the two terms Iwashita et al.\ computed
had been independently recomputed before this work, and our campaigns
reproduce both.

The newest row is the closest in problem and the furthest in design.
Fujiishi's program holds the whole count array of $\sawcount{28}$ in the
memory of eight graphics processors and finishes one prime in about 12
minutes, 7.3 hours of computing for all 38~\citep{fujiishi2026}.  It publishes its program, binaries, residues
and logs.  Its check on the result is one redundant modulus, applied to the
final value and to each of the 28 row-prefix rectangles.  That detects a wrong
residue but cannot locate it.  The program also logs a checksum of the array
after every row, which the record computation does not compare with anything,
and it has no read-back digests or re-execution.  Its
author reports that the program matched $\sawcount{24}$ to $\sawcount{26}$
modulo several primes and $\sawcount{27}$ modulo
one~\citep{fujiishi2026blog,oeis:A007764history}, in work dated from late
November 2026, after our campaigns had finished.  To our knowledge, no second program has
yet recomputed $\sawcount{28}$ or $\sawcount{29}$.

The integrity design we adopt is not new in computing at large.  Distributed
prime searches, PrimeGrid among them, have stronger mechanisms, deployed at far
greater scale.  GIMPS, another such search, began using the Gerbicz check, an
in-computation check, for first primality tests in 2018, and has begun
replacing double-checking, a second test of a result, with
proofs~\citep{gimps:math,gimps:news2020}.  Our claim of novelty
(Section~\ref{sec:intro}) is therefore about where such a design has been
applied.

%% file: sections/discussion.tex
\section{Discussion and limitations}
\label{sec:discussion}

\subsection{The half-grid alternative, and what it costs}
\label{sec:halfgrid}

One way to halve the sweep is to sweep the top part of the grid, sweep the
bottom part, and combine the two boundary vectors across the cut.
Lemma~\ref{lem:glue} gives the joining condition for the harder of the two
cases: a grid with an odd number of vertices per side, where no cut between two
rows divides the work evenly.  There the cut gives the horizontal edges of the
middle row to the top part, and one sweep produces both vectors.

\begin{lemma}[joining lemma]
\label{lem:glue}
Take a grid with an odd number $\nverts \geq 3$ of vertices per side.  Number
its rows $0$ to $\nverts-1$ from the row holding the start corner, and let
$m = (\nverts-1)/2$ be the middle row.  The \emph{top part} is every
horizontal edge of rows $0$ to $m$ and every vertical edge between rows $r$
and $r+1$ with $r < m$.  The \emph{bottom part} is every other edge.  A
\emph{partial drawing} of a set of edges from a corner is a subset of it with
no vertex of degree above two and no cycle, in which the corner has degree one
and every other vertex all of whose grid edges lie in the given set has
degree $0$ or $2$.
Its frontier state on row $m$ records which slots of row $m$ hold loose ends,
which loose end is joined to which, and which one runs back to the corner, as
in Section~\ref{sec:background} but without the blocked position.  For a frontier state $\sigma$ of row $m$, let $u[\sigma]$ be the number of
partial drawings of the top part from the start corner with state $\sigma$,
and let $y[\sigma]$ be the same number for the top part less the horizontal
edges of row $m$.  Then
\[
  \sawcount{\nverts} \;=\; \sum u[\sigma]\, y[\tau],
\]
summed over the legal pairs $(\sigma, \tau)$.  Here $\sigma$ is the \emph{top
state}, and $\tau$ is the \emph{bottom state} in turned coordinates: its half
turn $\bar\tau$, which moves the loose end at slot $c$ to slot $\nverts-1-c$
and keeps the joins, is the state of a
partial drawing of the bottom part from its own corner, the end corner.  The
\emph{corner-linked end} of a state is its loose end that runs back to its own
corner.  A pair is \emph{legal} when $\sigma$ and $\bar\tau$ satisfy three
conditions:
\begin{itemize}[(J1)]
\item[(J1)] they hold loose ends in the same slots;
\item[(J2)] each has exactly one loose end joined to its own corner; and
\item[(J3)] the \emph{alternating sequence}, which starts at the
  corner-linked end of $\sigma$ and follows joins alternately, first one in
  $\bar\tau$ and then one in $\sigma$, reaches the corner-linked end of
  $\bar\tau$ after passing through every slot that holds a loose end.
\end{itemize}
\end{lemma}

The lemma is about numbers of partial drawings, and it holds whatever computes
them.  A sweep of the top part from the start corner computes both $u$ and $y$.  Its count
array after the last vertical edge into row $m$ gives $y$, and its count array
after the horizontal edges of row $m$ gives $u$, once the counts of sweep
states, the possibly richer states a program stores, that share one frontier
state are added together.  That the sweep's counts, added this way, equal
these numbers of partial drawings is property~(S) of
Appendix~\ref{app:glue}, which we do not prove in general.  The drawing check confirms~(S) state
by state at 3 to 7 vertices per side against the Python prototype, which it
imports, so it is not independent of that prototype (Appendix~\ref{app:glue}).

The separately written lemma check (Table~\ref{tab:programs}) shares no code
with the prototypes and tests the lemma and Proposition~\ref{prop:rowcut} at
small sizes, but not~(S) (Appendix~\ref{app:glue} lists what it checks).  The
lemma itself is proved without conditions, and a half-grid count read off the
sweep is correct whenever~(S) holds.

\begin{figure}[t]
\centering
\begin{tikzpicture}[
  x=5.9mm, y=-5.9mm,
  topspare/.style={black!40, line width=0.45pt},
  rowm/.style={black, line width=1.3pt},
  botspare/.style={black!40, line width=0.45pt, densely dotted},
  topwalk/.style={figblue, line width=1.5pt, line cap=round, line join=round},
  botwalk/.style={figorange, line width=1.5pt, line cap=round,
                  line join=round, dashed},
  ring/.style={circle, draw=black, fill=white, inner sep=0pt,
               minimum size=2.7mm, line width=0.5pt},
  vdot/.style={circle, fill=black!45, inner sep=0pt, minimum size=0.9mm},
  tny/.style={font=\tiny},
  lbl/.style={font=\footnotesize}]

\newcommand{\gluegrid}[1]{%
  \fill[figpale] (-0.4,1.72) rectangle (4.4,2.28);
  \foreach \y in {0,1} \foreach \x in {0,1,2,3}
    \draw[topspare] (\x,\y) -- (\x+1,\y);
  \foreach \x in {0,1,2,3} \draw[#1] (\x,2) -- (\x+1,2);
  \foreach \y in {3,4} \foreach \x in {0,1,2,3}
    \draw[botspare] (\x,\y) -- (\x+1,\y);
  \foreach \x in {0,...,4} {
    \draw[topspare] (\x,0) -- (\x,2);
    \draw[botspare] (\x,2) -- (\x,4);}
  \foreach \x in {0,...,4} \foreach \y in {0,...,4}
    \node[vdot] at (\x,\y) {};
  \foreach \x in {0,...,4} \node[tny, black!60] at (\x,-0.5) {\x};
  \node[tny, anchor=east] at (-0.45,2) {row $m$};
  \node[tny, anchor=east] at (-0.2,0) {start};
  \node[tny, anchor=west] at (4.2,4) {end};}

\begin{scope}
  \gluegrid{rowm}
  \node[lbl, anchor=north, align=center] at (2,4.75)
    {(a) the two parts\\[1pt] $y$ before the thick edges, $u$ after};
\end{scope}

\begin{scope}[shift={(7.3,0)}]
  \gluegrid{topspare}
  \draw[topwalk] (0,0) -- (0,2);
  \draw[topwalk] (1,2) -- (1,1) -- (3,1) -- (3,2) -- (4,2);
  \draw[botwalk] (0,2) -- (0,3) -- (1,3) -- (1,2);
  \draw[botwalk] (4,2) -- (4,4);
  \foreach \x in {0,1,4} \node[ring] at (\x,2) {};
  \node[lbl, anchor=north] at (2,4.75) {(b) combined: a walk};
\end{scope}

\begin{scope}[shift={(14.6,0)}]
  \gluegrid{topspare}
  \draw[topwalk] (0,0) -- (0,2);
  \draw[topwalk] (1,2) -- (1,1) -- (3,1) -- (3,2) -- (4,2);
  \draw[botwalk] (0,2) -- (0,4) -- (4,4);
  \draw[botwalk] (1,2) -- (1,3) -- (4,3) -- (4,2);
  \foreach \x in {0,1,4} \node[ring] at (\x,2) {};
  \node[lbl, anchor=north] at (2,4.75) {(c) rejected: a cycle};
\end{scope}
\end{tikzpicture}
\caption{The joining condition of Lemma~\ref{lem:glue} on a grid of
$5 \times 5$ vertices.  Row~0, with the start corner, is at the top, the
middle row $m = 2$ is shaded, and column numbers are the slots.  (a)~Solid
edges form the top part and dotted edges the bottom part.  The sweep of the
top part gives the count array $y$ after the thin solid edges and $u$ after
also the thick edges of row~$m$.  A half turn carries the dotted edges onto
the thin solid ones.  (b) and~(c)~Two pairs that share the top drawing (solid,
blue), whose state joins slot~0 to the start corner and slot~1 to slot~4.  The
ringed loose ends are slots 0, 1 and~4 in every drawing, so~(J1) holds.
In~(b) the bottom drawing (dashed, orange) joins slot~0 to slot~1 and slot~4
to the end corner.  The alternating sequence goes from 0 to 1 by the bottom
join and to 4 by the top join, visiting every loose end, and the union is a
walk.  In~(c) the bottom drawing joins slot~0 to the end corner and slot~1 to
slot~4.  The sequence stops at slot~0, the union holds a cycle through slots 1
and~4, and the pair is rejected.  The half-grid prototype's test of the
joining condition gives both verdicts.}
\label{fig:glue}
\end{figure}
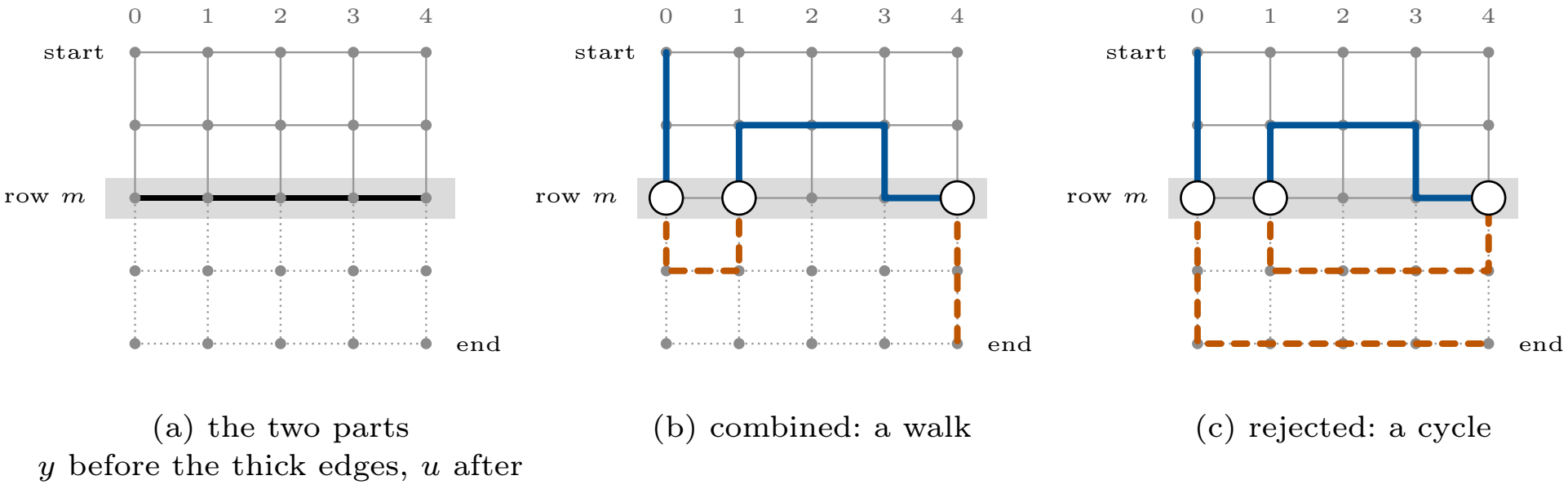

The proof is in Appendix~\ref{app:glue}, built on Lemma~\ref{lem:app-join}.
In outline, for a top drawing and a bottom drawing, the top drawing alone
fixes the degree of every vertex in a row before $m$, and the bottom drawing
that of every vertex in a row after $m$.  On row $m$ the union has degree $0$
or $2$ everywhere exactly when~(J1) holds.  The alternating sequence links
partial paths of the two drawings into one walk from the start corner to the
end corner, and any partial path it misses lies on a cycle, which~(J3)
rejects.  Condition~(J2) holds for the state of every partial drawing.  Since
the two parts partition the edges, every walk splits into exactly one legal
pair, and the union of every legal pair is a walk.  So the sum counts each
walk once.

The half turn lets one sweep serve both parts.  It carries the bottom
part onto the top part less the horizontal edges of row $m$, and the end
corner onto the start corner.  So the bottom drawings with state $\bar\tau$
are exactly as many as the drawings that $y[\tau]$ counts.

When the grid has an even number of vertices per side, the cut can run between
two rows, and then the vertical edges across the cut
are forced: a walk uses exactly those at the slots holding a loose end.  The
joining condition is then the same, with both vectors equal to $u$ and the two
frontier states one row apart.  Proposition~\ref{prop:rowcut} states it, with its
proof in Appendix~\ref{app:glue}.  We have checked both forms
against the published terms at the sizes the half-grid prototype reaches: 3 to
11 vertices per side for the form of Lemma~\ref{lem:glue}, and 4 to 10 for the
cut between rows.

We do not use the half-grid alternative, because its joining step costs more
than halving the sweep saves.  Done pair by pair, the joining step combines
every top state with every bottom state of the same occupancy pattern, so its
cost is quadratic in the number of states with that pattern, which is large on
large grids (Table~\ref{tab:glue}).  At $\sawcount{28}$ that
would be $2.8 \times 10^{17}$ operations, about nine core-years at $10^9$
operations a second.  Halving the sweep would save roughly $3 \times 10^{14}$
transitions a pass, so pair by pair the half-grid alternative loses by about
three orders of magnitude.  The faster evaluation described below still loses,
by a factor of about 28.  These counts put a number on a sentence in the 2013
report~\citep{iwashita2013grid} (Section~\ref{sec:halfgrid-origin}), which
judged from preliminary experiments that the half-grid alternative ``might be
at a disadvantage'' in running time, because the joining step grew faster than the
sweep, without saying by how much.

\begin{table}[t]
\caption{Cost of combining the two parts.  An occupancy pattern here is a set
of $h$ slots holding loose ends, $h$ odd.  On each side it has a Catalan number
of frontier states, the one of index $(h+1)/2$: the ways to pair all loose ends
but the corner-linked one so that no two pairs cross and no pair encloses the
corner-linked end.  Pairs are counted exactly,
pattern by pattern, and each pair costs one operation per loose end of its
pattern, the length of the alternating sequence the test of the joining
condition follows.  ``Transitions saved'' is what a full pass spends on the
rows after the cut, which the half-grid alternative never sweeps.  At 26 vertices per side it is measured, 58\% of the
$6.0 \times 10^{13}$ transitions of an $\sawcount{26}$ pass.  At 28 it is
estimated as the same share of $5.7 \times 10^{14}$, the measured
$1.85 \times 10^{14}$ of an $\sawcount{27}$ pass times the measured growth
of 3.08 from $\sawcount{26}$ to $\sawcount{27}$.  No pass of the on-disk
engine ran at 24 vertices per side.}
\label{tab:glue}
\small
\begin{tabular}{@{}lrrr@{}}
\toprule
Grid & Pairs to combine & Operations & Transitions saved \\
\midrule
$\nverts = 24$ & $3.1 \times 10^{13}$ & $5.8 \times 10^{14}$ & --- \\
$\nverts = 26$ & $6.3 \times 10^{14}$ & $1.3 \times 10^{16}$ & $3.5 \times 10^{13}$ \\
$\nverts = 28$ & $1.3 \times 10^{16}$ & $2.8 \times 10^{17}$ & $\approx 3.3 \times 10^{14}$ \\
\bottomrule
\end{tabular}
\end{table}

The joining step need not go pair by pair.  Fix an occupancy pattern of $h$
loose ends, and let $C$ be its number of frontier states on each side.  A pair
of states is legal when the two pairings together contain no cycle, where two
loose ends joined to each other in both states form a cycle of length two.
Give every cycle a weight $x$, the loop weight.  The sum, over the pairs with
that pattern, of $u[\sigma]\, y[\tau]$ times $x$ raised to the number of
cycles is then a polynomial in $x$ of degree below $(h+1)/2$.  Its coefficient
of $x^0$ is the quantity wanted, and interpolation recovers it from the values
at $(h+1)/2$ distinct non-zero choices of $x$.  The polynomial is a sum of
products of one entry from each count array, and its matrix, with one row per
state $\sigma$ and one column per state $\bar\tau$, has been studied in work on
meanders.  Up to one factor of $x$, for the path through the two corner-linked
ends, it is the Gram matrix, the matrix of a bilinear form, that
\citet[Sec.~7]{difrancesco1997meanders} define for non-crossing pairings with
one open end.

That form can be evaluated faster than pair by pair, by writing the loop
weight as a sum over the two orientations of each loop.  Add a slot left of
the row and join the corner-linked end to it.  Each state then pairs $h+1$
points, and the two states of a pair close into loops, one more than the
cycles above.  Label each point up or down, and give each pair of a state the
factor $t$ if its left point is up and $t^{-1}$ if it is down.  For
$x = t^2 + t^{-2}$, $x$ raised to the number of loops is the sum, over the
labellings in which every pair of both states joins an up point to a down
point, of the product of the factors of both states.  So the form at one value
of $x$ is a dot product of two vectors indexed by labellings, each built from
one count array at $2^{(h+1)/2}$ labellings per state.  That costs about
$2C \cdot 2^{(h+1)/2} + \binom{h+1}{(h+1)/2}$ operations per value of $x$,
and $(h+1)/2$ times that per pattern, against $hC^2$ per pattern pair by pair.
By our count, over all patterns and their $(h+1)/2$ values of $x$, at
$\nverts = 28$ it totals $9.3 \times 10^{15}$ operations, if one multiply-add
modulo the prime counts as one operation, against $2.8 \times 10^{17}$ pair by
pair.  That is still about 28 times the $3.3 \times 10^{14}$ transitions the
half-grid alternative saves (Table~\ref{tab:glue}), so it does not change our
choice.  We do not claim this way of evaluating the form as new: it rests on
eq.~(6.94) of \citet{difrancesco1997meanders}.

The open question is therefore whether the joining step can be made
near-linear in the number of states that share one occupancy pattern, at
about one operation per loose end per state of each count array.  At
$\nverts = 28$ that would total $1.4 \times 10^{13}$ operations for the two
arrays, well below the transitions saved.

\subsection{What the integrity layer does not establish}

The integrity layer does not establish that the values we report are correct.
It is built to detect, with high probability, a random fault of the class
named in Section~\ref{sec:integrity} that changes the value, mainly through the
redundant moduli.  We measure its cost and show that each mechanism fires on
a fault placed by hand (Table~\ref{tab:tamper}), but we do not measure its
detection probability.  No random fault was injected into the count array of a
running pass.  Faults outside that class go through it undetected.

The manifest records what was written, not whether the arithmetic was right,
which is why spot-check re-execution and the redundant moduli exist.

Spot-check re-execution does not catch a repeatable fault.  Both executions
run the same code on the same machine, so a mistake in the program and a
processor that is reliably wrong in the same way both survive it.

Locating a wrong residue assumes that the value is below the provisioned
range $\rnsrange$ and that only one residue is wrong.  No arithmetic on the
residues can check either.  We control the first with the provisioning rule of
Section~\ref{sec:integrity}.  The second fails when a fault inside a pass
changes both of its residues, which is why a located verdict only tells us to
rerun the named pass and never supplies the value.

Finally, nothing here proves that the sweep counts what we say it counts.
Appendix~\ref{app:rule} writes out the transition rule, but we do not prove
that the sweep it defines counts partial drawings correctly.  We check the
sweep's final counts against published values at small sizes and against the
Python prototype (Table~\ref{tab:programs}).  A machine-checked proof of the transition rule is the natural next step and is
not in this paper.

\subsection{A stronger guarantee, and why it is not in this paper}
The integrity layer of Section~\ref{sec:integrity} detects faults, but it
produces no object that convinces a reader who does not trust the machine.

Large searches have shipped machine-checkable proofs: the unsatisfiability proofs
for Pythagorean triples and for Schur number five split into independently
checkable pieces~\citep{heule2016pythagorean,heule2018schur}, and verified
model counting checks a compiled form of the formula with a verified
checker~\citep{bryant2023cpog}.  Proof logging now reaches enumeration: the
VeriPB proof system can prove, with a formally verified checker, that a list of
solutions is complete~\citep{mccreesh2026enumeration}.  Its count, however,
is the number of solutions logged.  It can also check that two formulas have
equally many solutions without listing them, but a complete route to counting
without enumerating is left as future work.  VeriPB proofs for dynamic programs
for optimisation problems cost a few lines of proof per state and transition
and, once rewritten into a simpler format, were checked at a little under a
thousand states and transitions per second~\citep{demirovic2024dp}.
Our sweep performs on the order of $10^{15}$ transitions per term at the
largest size we compute.

One protocol that would apply is sum-check, an interactive proof in which a
checker verifies a long computation by testing random combinations of
it~\citep{lund1992algebraic,goldwasser2015muggles}.  Known techniques cover its
parts: one for a computation that applies the same rule to every frontier state of
a layer~\citep{thaler2013timeoptimal}, one for a sparse
transition~\citep{setty2020spartan}, lookup arguments, which prove that each
step's values appear in a fixed table~\citep{setty2023lasso,arun2024jolt}, and
folding, which combines the claims about many layers into
one~\citep{kothapalli2022nova}, as already demonstrated for iterated
automata~\citep{angel2024reef}.  For this
machinery the open question is cost, not feasibility: whether the transition
table decomposes in the way lookup arguments need, and what one layer costs to
prove at a frontier width of 28, as in \seq{A003763}(14).

Our own demonstration is at sizes far below $\sawcount{27}$.  The Python
prototype's transition chain, run through a layer-by-layer sum-check modulo
$2^{61}-1$, is accepted for honest executions at 2 to 9 vertices per side.  An
execution at 4 vertices per side with one count of one layer corrupted is
rejected at that layer.  The checker of this demonstration still
reads each layer's sparse matrix to evaluate it, which is the cost a usable
proof must avoid.

\subsection{Threats to validity}
\label{sec:threats}

\paragraph{Internal.}
The Python prototype, the engine and the separately written Hamiltonian program
(Section~\ref{sec:impl}) all come from the same understanding of the
transition rule.  The last two were written with the same AI tool
(Section~\ref{sec:ai-use}).  An error in that understanding would therefore
appear in all three.  The mitigation is external: every published size we
computed is checked against its published value, which others computed
independently of us.  For the path rule and the cycle rule,
Table~\ref{tab:variant-checks} shows that this covers every published count of
Hamiltonian paths between opposite corners, and every published cycle count but
those at 16 and 26 vertices per side, sizes we never ran.  The new cycle term
came from the engine on disk, which for cycles we compared with the engine in
memory only at 10 and 12 vertices per side.  Both share the code that applies
the transition rule, so the published values check
that rule, but the parts of the disk schedule specific to cycles were checked
only at those two small sizes.

The cycle-rule mistake of Section~\ref{sec:variants} was caught the same way,
by published values and not by inspection.  For \seq{A007764} alone there is a second check.  The
state-count formula, equation~\eqref{eq:statespace}, predicts the number of
live states before the computation, and the measured number is compared with
it afterwards.  A rule error that changes which states are reachable would
break that agreement.

\begin{table}[t]
\caption{How far the Hamiltonian rule changes of Section~\ref{sec:variants} are
checked against published values.  Sizes are vertices per side and step by two,
because Hamiltonian cycles exist only at an even number of vertices per side
and Hamiltonian paths between opposite corners only at an odd one.  ``Exact value''
compares the whole integer, ``one residue'' compares the count modulo a single
61-bit prime against the published value reduced the same way, and ``all
residues'' compares a value reconstructed from ten residues at 22 vertices per
side and from twelve at 24.  The last column lists the new terms of
Section~\ref{sec:results}, which, to our knowledge, lie beyond every published
size and so cannot be checked against one.}
\label{tab:variant-checks}
\small
\setlength{\tabcolsep}{4pt}
\begin{tabular}{@{}L{72pt}L{44pt}L{40pt}L{40pt}L{52pt}L{52pt}@{}}
\toprule
Sequence & Exact value & One residue & All residues & Published, not checked
  & New \\
\midrule
\seq{A003763}, Hamiltonian cycles & 2 to 14 & 18, 20 & 22, 24 & 16, 26
  & 28 \\
\seq{A001184}, Hamiltonian paths between opposite corners & 3 to 13 & 15, 17 & --- & none
  & 19, 21, 23 \\
\bottomrule
\end{tabular}
\end{table}

\paragraph{External.}
Most performance numbers in this paper come from the desktop.  The exceptions
come from rented machines: the wall clocks and transition rates of the
campaign passes (Sections~\ref{sec:engine} and~\ref{sec:results}), the waiting times of pass 0 of $\sawcount{27}$
(Section~\ref{sec:overlap}), and the phase timings of
Table~\ref{tab:ioclass}, which come from the abandoned cloud attempt at
$\sawcount{27}$ on two classes of rented volume (Section~\ref{sec:ioclass}).  We compared the disk schedule with no other
on-disk method, and we do not claim that its measured rates hold on other
storage.  The one result we expect to
transfer is the write formula, equation~\eqref{eq:iobudget}, because it counts
bytes, not time.  Wall-clock figures from interruptible rented machines are
ranges and not comparable with the desktop figures.

Section~\ref{sec:ioclass} shows this threat in practice.  On one class of
rented volume, a second phase ran about five times slower before the first two
fixes than after them, and a first phase was on course to run more than ten
times slower before the third fix than later first phases after all four.  The causes lay in how the engine's reads and writes met a network
volume, none of them in the disk schedule.  We found and fixed all four without
changing any result, but we cannot claim to have found every such cause.  A
third class of volume may hold a fifth, and a reader porting this engine should measure read and write
throughput per phase before extrapolating wall clock from a desktop machine.

\paragraph{Construct.}
The detection cost we report is the cost of the mechanisms we implemented, at
the sampling rate we chose, on a term small enough to recompute under six
configurations.  It is not the cost of detecting an arbitrary fault.  Nor does
it extrapolate to a different sampling rate by simple scaling.  Spot-check
re-execution samples whole units, and the memory budget decides how many there
are (Section~\ref{sec:integrity}), so we report the unit count beside every
sampling rate.  The fault counts of Section~\ref{sec:faults-observed} are
observations from our own campaigns, reported with their exposure, and not a
fault-rate estimate for this hardware class.

\paragraph{Resources.}
The ten passes of the $\sawcount{26}$ campaign ran in desktop-class memory, on
64\,GB cloud machines with both reading overlap and spot-check re-execution
on, and each peaked at 44.4\,GB (41.4\,GiB) resident.  The $\sawcount{27}$ and \seq{A003763}(14) campaigns
ran on dedicated servers with 128\,GB.  The new Hamiltonian-cycle term of
Section~\ref{sec:variants} was planned and measured to fit 64\,GB, but we did
not run it on a 64\,GB machine (Section~\ref{sec:rambound}).

Any claim in this paper that the method runs on desktop-class memory should
be read with two exceptions.  The first is $\sawcount{27}$, for
which no finished pass shows that 64\,GB is enough.  Each of the eight passes
of $\sawcount{27}$ that ran without interruption peaked at 64.4\,GB
(60.0\,GiB) resident (Table~\ref{tab:a27-passes}), and none of the passes
that reconstruct it ran on a 64\,GB machine.  The abandoned cloud attempt at
$\sawcount{27}$ did run on 64\,GB machines, with smaller units, but none of
its passes finished (Table~\ref{tab:hardware}).  The second is
$\sawcount{28}$, whose plan fits 64\,GB only with spot-check re-execution off
(Section~\ref{sec:rambound}).

When we planned it, $\sawcount{28}$ was a new term.  Under the provisioning
rule of Section~\ref{sec:integrity}, a campaign for it needed 22 moduli, 20 for
the value and 2 redundant (Table~\ref{tab:notation}).  With 21, the margin
computed from the estimate would have been only 4 bits, under the one modulus
the rule asks of a new term.  Now that the value is published, 21 would do.
Either way, at two moduli a pass, the campaign is eleven passes of 203\,TB
each (Table~\ref{tab:budget}), about 2.2\,PB written in all.

$\sawcount{28}$ has since been computed another way~\citep{fujiishi2026}.
Eight graphics processors with about 150\,GB of memory each held its whole
count array, as 16-bit residues, and each of 38 primes took about 12 minutes.
With no disk in the loop, a pass there takes minutes, against days here.  The
disk schedule is for the opposite case, a machine whose memory is far smaller
than the array, such as our desktop.

\paragraph{Generalisation not established.}
We do not claim that the disk schedule applies to frontier computations in
general.  It rests on a property of this transition rule
(Section~\ref{sec:inmemory}), which the related programs of
Section~\ref{sec:report2013} share, and whether other frontier problems have an
analogue is future work.

%% file: sections/conclusion.tex
\section{Conclusion}
\label{sec:conclusion}

We set out to recompute $\sawcount{26}$ and $\sawcount{27}$, then the last
terms of a sequence that had gained none since 2013, on hardware that anyone
can rent, and to make the result
inspectable without recomputing it.  To our knowledge, we report the first
reproductions of $\sawcount{26}$ and $\sawcount{27}$ that are independent in
code, hardware and arithmetic, and four new
terms of two Hamiltonian sequences.  The separately written Hamiltonian program
confirms two of the four modulo two primes, and two rest on the engine alone
(Section~\ref{sec:results}).  We did not attempt $\sawcount{28}$
with this engine, because of its cost: eleven passes of two moduli each, at
about 203\,TB a pass, about 2.2\,PB of writes in all
(Section~\ref{sec:threats}).  Fujiishi has since computed it in 13.5
hours, on eight graphics processors whose memory holds the whole count array,
and with Hamada $\sawcount{29}$~\citep{fujiishi2026,oeis:A007764}.

The computation rests on two techniques.  The first, the disk schedule,
keeps the count array on disk.  It rests on an invariant that earlier
programs used, that a layer can change whether a slot holds a loose end only
at the slots its edge touches, and extends a disk scheme of
\citet{conway1993algebraic} from one vertex at a time to a whole phase.  That gives two
phases per grid row in which every read and every write is one contiguous span,
and a formula for the bytes written.  The schedule is for machines whose memory
is far smaller than the array.  Where the array fits in fast memory, as on the
graphics processors that computed $\sawcount{28}$, keeping it there is
faster.  The second technique is the integrity layer.  Its spot-check
re-execution costs 1 to 2\% of wall clock, and every pass of the campaigns
for $\sawcount{26}$, $\sawcount{27}$ and \seq{A003763}(14) comes with a
manifest whose internal consistency a third party can check in seconds.

We hope others reuse the integrity layer.  Its cost is small and measured, so
an enumeration result need not be published as a number alone.

%% file: sections/appendix-glue.tex
\section{Proof of the joining lemma}
\label{app:glue}

This appendix proves the joining lemma, Lemma~\ref{lem:glue}, and
Proposition~\ref{prop:rowcut}, the matching statement for a cut between two
rows.  Both are statements about numbers of partial drawings, proved in full
here.  Whether a sweep of the top part computes those numbers is a separate
question, property~(S) below.  Property~(S) is a special case of a statement,
sketched below, that the sweep is built to keep after every layer and that
every count in this paper rests on.  We do not prove (S), but the drawing check confirms it state
by state at small sizes.  The symbols defined here are local to this
appendix.

\subsection{The grid, the walks and the two parts}

Write a vertex as $(r,c)$, in row $r$ and column $c$, with
$0 \leq r, c \leq \nverts-1$.  Two vertices at distance one are adjacent, and
each adjacent pair is an edge.  Row $0$ holds the start corner $p = (0,0)$, and the end
corner is $q = (\nverts-1, \nverts-1)$, which differs from $p$ because we take
$\nverts \geq 2$.  A \emph{walk} is a corner-to-corner
self-avoiding walk, as in Section~\ref{sec:intro}, while \emph{path} and
\emph{cycle} keep their meaning from graph theory.  We identify a walk with its
set of edges, from which it can be read back by starting at $p$.  For a set $X$ of edges and a vertex $v$, write
$\deg_X(v)$ for the number of edges of $X$ at $v$.

\begin{lemma}[walks]
\label{lem:app-walks}
A set $W$ of edges is a walk if and only if
\begin{itemize}[(W1)]
\item[(W1)] $\deg_W(p) = \deg_W(q) = 1$, and every other vertex has degree $0$
  or $2$ in $W$; and
\item[(W2)] $W$ contains no cycle.
\end{itemize}
More generally, if $X$ is a set of edges in which every vertex has degree at
most two, then every connected component of $X$ with at least one edge is
either a cycle or a path whose two ends are its vertices of degree one.
\end{lemma}

\begin{proof}
The second statement is the standard description of graphs of maximum degree
two.  A walk satisfies (W1) and (W2).  Conversely, suppose $W$ satisfies both.
Every component of $W$ with an edge is a path or a cycle.  A path component
has two ends of degree one, and under (W1) only $p$ and $q$ have degree one, so
there is at most one path component.  There is at least one, because $p$ has
an edge.  Its ends are therefore $p$ and $q$, and by (W2) there is no other
component with an edge.
\end{proof}

From here on $\nverts \geq 3$ is odd and $m = (\nverts-1)/2$ is the middle
row, so $1 \leq m \leq \nverts-2$: row $m$ has a row above it and a row
below it, and neither corner lies on it.

Let $H$ be the set of horizontal edges of row $m$.  As in the joining lemma,
the \emph{top part} $E_{\mathrm{top}}$ consists of the horizontal edges of rows $0$ to $m$
and the vertical edges between rows $r$ and $r+1$ with $r < m$.  The
\emph{bottom part} $E_{\mathrm{bot}}$ consists of every other edge: the
horizontal edges of rows $m+1$ to $\nverts-1$ and the vertical edges between
rows $r$ and $r+1$ with $r \geq m$.  The \emph{half turn} is the map
$\theta(r,c) = (\nverts-1-r, \nverts-1-c)$.

\begin{lemma}[where the edges lie]
\label{lem:app-edges}
\leavevmode
\begin{itemize}[(a)]
\item[(a)] Every edge at a vertex of a row $r < m$ lies in
  $E_{\mathrm{top}} \setminus H$.
\item[(b)] Every edge at a vertex of a row $r > m$ lies in $E_{\mathrm{bot}}$.
\item[(c)] A vertex $(m,c)$ of row $m$ has exactly one edge in
  $E_{\mathrm{bot}}$, the vertical edge to $(m+1,c)$.  Its other edges lie in
  $E_{\mathrm{top}}$, and the only one of them outside $H$ is the vertical edge
  to $(m-1,c)$.
\item[(d)] The half turn maps edges to edges and is its own inverse.  It maps
  $q$ to $p$, maps row $m$ onto itself with column $c$ going to column
  $\nverts-1-c$, and maps $E_{\mathrm{bot}}$ onto
  $E_{\mathrm{top}} \setminus H$.
\end{itemize}
\end{lemma}

\begin{proof}
A vertex $(r,c)$ has its horizontal edges in row $r$, a vertical edge between
rows $r-1$ and $r$, and a vertical edge between rows $r$ and $r+1$, when those
rows exist.  For (a), row $r$ is not row $m$, and both vertical edges have
lower row less than $m$.  For (b), $r \geq m+1$, and both vertical edges have
lower row at least $m$.  Part~(c) reads off the definitions in the same way.
For (d), $\theta$ preserves distance and $\theta(\theta(v)) = v$, and
$\nverts - 1 - m = m$.  A horizontal edge of row $r$ goes to a horizontal edge
of row $\nverts-1-r$, and $r$ runs over $m+1, \ldots, \nverts-1$ exactly when
$\nverts-1-r$ runs over $0, \ldots, m-1$.  A vertical edge between rows $r$ and
$r+1$ goes to a vertical edge between rows $\nverts-2-r$ and $\nverts-1-r$,
and $r$ runs over $m, \ldots, \nverts-2$ exactly when $\nverts-2-r$ runs over
$0, \ldots, m-1$.  These images are exactly the edges of
$E_{\mathrm{top}} \setminus H$.
\end{proof}

\subsection{Partial drawings and their frontier states}

\begin{definition}[partial drawing]
\label{def:app-drawing}
Let $D$ be a set of edges and $z$ a corner.  A \emph{partial drawing of $D$
from $z$} is a set $X \subseteq D$ such that
\begin{itemize}[(D1)]
\item[(D1)] $\deg_X(v) \leq 2$ for every vertex $v$;
\item[(D2)] $X$ contains no cycle; and
\item[(D3)] $\deg_X(z) = 1$, and every other vertex all of whose grid edges
  lie in $D$ has degree $0$ or $2$ in $X$.
\end{itemize}
\end{definition}

Three cases occur: $D = E_{\mathrm{top}}$ from $p$,
$D = E_{\mathrm{top}} \setminus H$ from $p$, and $D = E_{\mathrm{bot}}$ from
$q$.  By Lemma~\ref{lem:app-edges}, the vertices all of whose edges lie in $D$
are those of the rows before $m$ in the first two cases and those of the rows
after $m$ in the third.  The corner $z$ is among them in each case.  For a
partial drawing $X$, let $L(X)$ be the set of columns $c$ with
$\deg_X(m,c) = 1$.  We identify column $c$ with slot $c$ of a frontier state
of row $m$, and with the vertex $(m,c)$.

\begin{lemma}[shape of a partial drawing]
\label{lem:app-shape}
Let $X$ be a partial drawing in one of the three cases, from its corner $z$.
\begin{itemize}[(iii)]
\item[(i)] Every vertex of row $m$ has degree at most $2$ in $X$, and at
  most $1$ when $D$ is $E_{\mathrm{top}} \setminus H$ or $E_{\mathrm{bot}}$.
\item[(ii)] Every component of $X$ with an edge is a path whose two ends
  lie in $\{z\} \cup L(X)$.  We call these components the \emph{partial paths}
  of $X$.
\item[(iii)] The corner $z$ is an end of exactly one partial path, and the
  other end of that path is on row $m$.  Each vertex $(m,c)$ with
  $c \in L(X)$ is an end of exactly one partial path.  In particular $L(X)$ is
  not empty.
\end{itemize}
\end{lemma}

\begin{proof}
Part~(i) is (D1) together with Lemma~\ref{lem:app-edges}(c).  For (ii), (D1)
and (D2) and Lemma~\ref{lem:app-walks} make every component with an edge a
path whose ends are its vertices of degree one.  A vertex off row $m$ that has
an edge of $X$ lies on the same side of row $m$ as $z$, so all of its edges lie
in $D$ by Lemma~\ref{lem:app-edges}, and by (D3) its degree is $0$ or $2$
unless it is $z$.  So the vertices of degree one are $z$ and the vertices
$(m,c)$ with $c \in L(X)$.  For (iii), a vertex of degree one is an end of
exactly one component.  The two ends of the path
at $z$ are distinct, so the other end is a vertex $(m,c)$ with $c \in L(X)$.
\end{proof}

\begin{definition}[frontier state, and its half turn]
\label{def:app-state}
By Lemma~\ref{lem:app-shape}, the partial paths of $X$ pair up the elements of
$L(X) \cup \{z\}$, each element with exactly one other: two are \emph{joined}
when they are the two ends of one partial path.  Write $\mu_X$ for this
pairing, so that $\mu_X(x)$ is the element joined to $x$.  The \emph{frontier
state} of $X$ on row $m$ is $L(X)$ together with $\mu_X$, where the corner $z$
is recorded only as ``the corner''.  In the words of
Section~\ref{sec:background}: slot $c$ holds a loose end when $c \in L(X)$,
it is joined to slot $c'$ when $\mu_X(c) = c'$, and the loose end
$\mu_X(z)$, the one that runs back to the corner, is the \emph{corner-linked
end}.

The \emph{half turn}
$\bar\beta$ of a state $\beta$ has a loose end at slot $\nverts-1-c$ exactly
when $\beta$ has one at slot $c$.  It joins $\nverts-1-c$ to $\nverts-1-c'$
when $\beta$ joins $c$ to $c'$, and it joins $\nverts-1-c$ to the corner when
$\beta$ joins $c$ to the corner.  Turning twice gives back $\beta$.
\end{definition}

A frontier state records nothing about a slot without a loose end, and in
particular not whether its vertex has degree $0$ or $2$.

\paragraph{The two counts.}
As in the joining lemma, $u[\sigma]$ is the number of partial drawings of
$E_{\mathrm{top}}$ from $p$ with frontier state $\sigma$, and $y[\sigma]$ is
the number of partial drawings of $E_{\mathrm{top}} \setminus H$ from $p$ with
frontier state $\sigma$.

\paragraph{What the sweep computes: property~(S).}
Sweep the top part with $p$ as the only corner.  The sweep decides only the
edges of the top part, and it requires degree $0$ or $2$ at a vertex, or
degree one at $p$, only once every grid edge at that vertex is decided.  The
vertical edges below row $m$ are never decided, so the sweep never applies
that requirement to row $m$.  The sweep decides
every vertical edge into row $m$ before any horizontal edge of row $m$, so there is a
moment when it has decided exactly $E_{\mathrm{top}} \setminus H$, and a later
one when it has decided exactly $E_{\mathrm{top}}$.

A sweep may store states that record more than
Definition~\ref{def:app-state} does.  We call them \emph{sweep states}.  Those
of the Python prototype, for example, also separate degree zero from degree
two at a slot without a loose end.  For a frontier state $\sigma$ of row $m$,
let $\hat y[\sigma]$ be the sum of the counts, at the first moment, of the sweep
states whose loose ends and joins are those of $\sigma$, and let
$\hat u[\sigma]$ be the same sum at the second moment.  Property~(S) is the
statement
\begin{itemize}[(S)]
\item[(S)] $\hat u[\sigma] = u[\sigma]$ and $\hat y[\sigma] = y[\sigma]$
  for every frontier state $\sigma$ of row $m$.
\end{itemize}
The joining condition reads only the frontier state in our sense, so a sum
computed from $\hat u$ and $\hat y$ is the sum of the joining lemma whenever
(S) holds.

\paragraph{Why (S) should hold: a sketch, not a proof.}
After every layer, the count of a sweep state should be the number of ways to
choose among the edges decided so far that keep every degree at most two, close
no cycle, and leave every vertex all of whose grid edges are decided at degree $0$ or
$2$, or at degree one if it is the start corner, and that have that state.  A
layer extends each choice by skipping or taking its edge, and it discards only the
extensions that break one of these rules.  If that statement holds after every
layer, then at the two moments above the choices counted are exactly the
partial drawings of Definition~\ref{def:app-drawing}, because every edge at $p$
has been decided by then, and (S) follows.  Appendix~\ref{app:rule} writes
out the transition rule case by case.  Turning this sketch into a proof means
checking every case of that rule against the statement above, and this paper
does not do that.

\paragraph{Where (S) is checked.}
The drawing check enumerates the partial drawings of the top part, and of the
bottom part, directly from Definition~\ref{def:app-drawing}, computes their
frontier states from Definition~\ref{def:app-state}, and compares the counts
with the arrays $\hat u$ and $\hat y$ of the Python prototype.  At 3 to 7
vertices per side every state agrees, for the top part and for the bottom part
after the half turn.  At even sizes the check uses the parts of
Proposition~\ref{prop:rowcut}.  At 3 to 6 vertices per side the same program
also confirms that the legal pairs are exactly the pairs into which the walks
split.  It imports the half-grid prototype's test of the joining condition and, at
those sizes, confirms that this test agrees with its own on every pair.  The artifact
(Section~\ref{sec:repro}) holds the logs of the check.

\begin{lemma}[the bottom part, turned]
\label{lem:app-turn}
The map $X \mapsto \theta(X)$ is a one-to-one correspondence between the
partial drawings of $E_{\mathrm{bot}}$ from $q$ and the partial drawings of
$E_{\mathrm{top}} \setminus H$ from $p$, and the frontier state of
$\theta(X)$ is the half turn of the frontier state of $X$.  Consequently, for
every state $\beta$, the number of partial drawings of $E_{\mathrm{bot}}$ from
$q$ with frontier state $\beta$ is $y[\bar\beta]$.
\end{lemma}

\begin{proof}
By Lemma~\ref{lem:app-edges}(d), $\theta$ maps $E_{\mathrm{bot}}$ onto
$E_{\mathrm{top}} \setminus H$ and $q$ to $p$, and it preserves degrees and
cycles.  It maps the vertices all of whose edges lie in $E_{\mathrm{bot}}$ onto
those all of whose edges lie in $E_{\mathrm{top}} \setminus H$, so it carries
(D1) to (D3) across.  It is its own inverse, so the correspondence is one to
one.  It maps each partial path to a partial path, and $(m,c)$ to
$(m, \nverts-1-c)$, so loose ends and joins move as the half turn says.  The
count follows from the definition of $y$, applied to the state $\bar\beta$.
\end{proof}

\subsection{When two partial drawings combine into a walk}

Fix a partial drawing $A$ of $E_{\mathrm{top}}$ from $p$ and a partial
drawing $B$ of $E_{\mathrm{bot}}$ from $q$.  Call their frontier states the
top state and the bottom state.  The three conditions of the joining lemma,
made precise, are these.
\begin{itemize}[(J1)]
\item[(J1)] $L(A) = L(B)$.
\item[(J2)] Each state has exactly one loose end joined to the corner.
\item[(J3)] Given (J1), the \emph{alternating sequence} visits every slot
  of $L(A)$.  It starts at $x_0 = \mu_A(p)$, the top state's corner-linked end, and follows
  the joins alternately, first one in the bottom state and then one in the
  top.  That is, from $x_i$ with $i$ even it stops if $\mu_B(x_i) = q$ and
  otherwise moves to $x_{i+1} = \mu_B(x_i)$, and from $x_i$ with $i$ odd it
  moves to $x_{i+1} = \mu_A(x_i)$.  Lemma~\ref{lem:app-sequence} below shows
  that this is well defined: the sequence never reaches $p$, never repeats a
  slot, and stops.
\end{itemize}
Condition~(J2) holds for the state of every partial drawing, by
Lemma~\ref{lem:app-shape}(iii), so it rejects no pair of partial drawings.  We
keep it because the half-grid prototype's test of the joining condition checks
it.  Figure~\ref{fig:glue}(b) shows a pair that satisfies all three conditions, and
Figure~\ref{fig:glue}(c) a pair that fails only (J3).

Under (J1), let $L = L(A) = L(B)$, and let the \emph{graph of joins} $J$ be
the graph on the vertices $L \cup \{p, q\}$ with one top edge from $x$ to
$\mu_A(x)$ for each pair joined in the top state, and one bottom edge from $x$
to $\mu_B(x)$ for each pair joined in the bottom state.  A pair joined in both
states gives two parallel edges.  Each slot of $L$ meets one top edge and one
bottom edge, $p$ meets one top edge, and $q$ meets one bottom edge.

\begin{lemma}[the alternating sequence]
\label{lem:app-sequence}
Assume (J1).  Then $J$ consists of one path from $p$ to $q$ together with
cycles that avoid $p$ and $q$.  The alternating sequence is the list of the
inner vertices of that path, in order from $p$.  So it stops, it never
repeats a slot, and its last slot is the bottom state's corner-linked end
$\mu_B(q)$.  Condition~(J3) holds if and only if $J$ has no cycle.
\end{lemma}

\begin{proof}
Every vertex of $J$ has degree at most two, and only $p$ and $q$ have degree
one.  The argument of Lemma~\ref{lem:app-walks} holds for graphs with
parallel edges and no loops, and $J$ has no loops, so it shows that $J$ is one path from $p$ to $q$ together with cycles,
and $p$ and $q$ lie on no cycle because their degree is one.

Follow the path from $p$, and call its inner vertices $v_0, v_1, \ldots$ in
order.  Its first edge is the top edge to $\mu_A(p)$, so $v_0 = x_0$.  At an
inner vertex the path leaves by the edge it did not arrive on, and each slot
meets one top and one bottom edge.  So the path enters $v_i$ by a top edge
when $i$ is even and by a bottom edge when $i$ is odd, and leaves by the other
kind.

For the induction, suppose that $v_i = x_i$.  If $i$ is even, the path leaves by the
bottom edge to $\mu_B(x_i)$.  That vertex is not $p$, which meets no bottom
edge.  So it is either $q$, where the path ends and the sequence stops, or
$v_{i+1}$, and then $v_{i+1} = x_{i+1}$.  If $i$ is odd, the path leaves by
the top edge to $\mu_A(x_i)$.  That vertex is not $q$, which meets no top
edge.  It is not $p$ either, since $\mu_A(x) = p$ only for $x = x_0$, and
$x_i \neq x_0$ because $i \geq 1$ and a path repeats no vertex.  So it is $v_{i+1}$, and $v_{i+1} = x_{i+1}$.
By induction the inner vertices, in order, are $x_0, x_1, \ldots$, and the
sequence stops when the path reaches $q$.  A path repeats no vertex, so
neither does the sequence.  The last inner vertex is
joined to $q$ by a bottom edge, so it is $\mu_B(q)$.

If $J$ has a cycle, the
slots on it are not on the path, and (J3) fails.  If $J$ has no cycle, $J$ is
the path, and (J3) holds.
\end{proof}

\begin{lemma}[when the union is a walk]
\label{lem:app-join}
The union $A \cup B$ is a walk if and only if (J1) and (J3) hold.
\end{lemma}

\begin{proof}
Let $G = A \cup B$.  The sets $A$ and $B$ are disjoint, because
$E_{\mathrm{top}}$ and $E_{\mathrm{bot}}$ are, so
$\deg_G = \deg_A + \deg_B$ at every vertex.  The proof has five steps.

\emph{Step 1: degrees off row $m$.}  A vertex in a row before $m$ has no edge
of $E_{\mathrm{bot}}$, by Lemma~\ref{lem:app-edges}(a).  So its degree in $G$
is its degree in $A$, which is $1$ at $p$ and $0$ or $2$ elsewhere by (D3).
In the same way a vertex in a row after $m$ has degree $1$ in $G$ at $q$ and
$0$ or $2$ elsewhere.

\emph{Step 2: degrees on row $m$.}  For a vertex $(m,c)$, $\deg_B(m,c)$ is
$0$ or $1$ by Lemma~\ref{lem:app-shape}(i).  If $c \in L(B)$, it is $1$, and
$\deg_G(m,c)$ is $0$ or $2$ exactly when $\deg_A(m,c) = 1$, that is, when
$c \in L(A)$.  If $c \notin L(B)$, it is $0$, and $\deg_G(m,c)$ is $0$ or $2$
exactly when $\deg_A(m,c) \neq 1$, that is, when $c \notin L(A)$.  Together
with step~1, $G$ satisfies (W1) if and only if (J1) holds.  So if (J1) fails,
$G$ is not a walk.  From now on assume (J1), and write $L = L(A) = L(B)$.  It
remains to show that $G$ has no cycle if and only if (J3) holds.

\emph{Step 3: how the partial paths meet.}  The partial paths of $A$ lie in
rows $0$ to $m$, and those of $B$ in rows $m$ to $\nverts-1$.  Two partial
paths of $A$ share no vertex, because they are different components of $A$,
and the same holds for $B$.  A partial path of $A$ and one of $B$ can share only a
vertex $(m,c)$ of row $m$.  Then $\deg_B(m,c) \geq 1$, so $c \in L$, and
$(m,c)$ has degree one in both $A$ and $B$.  It is therefore an end of both
paths and an inner vertex of neither.  By Lemma~\ref{lem:app-shape}(iii) it is
an end of exactly one partial path of $A$ and exactly one of $B$.  Each
partial path of $A$ stands for one top edge of $J$, the one between its two
ends, and each partial path of $B$ stands for one bottom edge.  This is a
one-to-one correspondence between partial paths and edges of $J$.

\emph{Step 4: the walk inside $G$.}  Let $p, x_0, x_1, \ldots, x_k, q$ be the
path of $J$ given by Lemma~\ref{lem:app-sequence}.  Replace each of its edges
by the partial path it stands for, and call these partial paths its pieces.
Consecutive pieces share exactly their common end, because a piece of $A$ and
a piece of $B$ share only common ends, and the path of $J$ repeats no vertex.
Two pieces that are not consecutive share no vertex.  Two pieces from the same drawing share nothing
by step~3, and a piece of $A$ and a piece of $B$ can share only a common end
$(m,c)$.  In that case they are the top edge and the bottom edge of $J$ at
$c$, both on the path, and the path passes through $c$ along exactly those two
edges, so the pieces are consecutive.

The pieces therefore connect, end to end, into a path $Q$ in $G$ from $p$ to
$q$.  No edge of $G$ leaves $Q$.  Its ends
have degree one in $G$ by step~1, and its inner vertices have degree two in
$Q$ and at most two in $G$ by steps~1 and~2.  So $Q$ is a whole component
of $G$.

\emph{Step 5: cycles.}  Suppose (J3) holds.  Then $J$ is the path, by
Lemma~\ref{lem:app-sequence}, so by step~3 every partial path of $A$ and of
$B$ is a piece of $Q$.  Hence $G = Q$, and $G$ is a walk.  Suppose (J3) fails.
Then $J$ has a cycle, again by Lemma~\ref{lem:app-sequence}, and a slot $c$ of
$L$ lies on it.  The vertex $(m,c)$ is not on $Q$.  It is not an inner vertex
of any piece, because it has degree one in $A$ and in $B$.  It is not an end of
any piece, because the ends of the pieces are $p$, $q$ and the slots
$x_0, \ldots, x_k$, and $c$ is not on the path of $J$.  But
$\deg_G(m,c) = 2$, so $G$ has a component other than $Q$ with an edge, and by
(W1) and Lemma~\ref{lem:app-walks} that component is a cycle.  So $G$ is not a walk.
\end{proof}

\subsection{Completing the proof}

\begin{proof}[Proof of Lemma~\ref{lem:glue}]
Let $\mathcal{P}$ be the set of pairs $(A, B)$ in which $A$ is a partial
drawing of $E_{\mathrm{top}}$ from $p$, $B$ is a partial drawing of
$E_{\mathrm{bot}}$ from $q$, and their frontier states satisfy (J1), (J2) and
(J3).  Map each walk $W$ to the pair $\Phi(W) = (W \cap E_{\mathrm{top}},
W \cap E_{\mathrm{bot}})$.  We show that $\Phi$ is a one-to-one correspondence
between walks and $\mathcal{P}$.

\emph{$\Phi(W)$ is a pair of partial drawings.}  Let $A = W \cap
E_{\mathrm{top}}$.  Conditions (D1) and (D2) carry over from $W$ to $A$.  Every edge
at $p$ lies in $E_{\mathrm{top}}$, by Lemma~\ref{lem:app-edges}(a), so
$\deg_A(p) = \deg_W(p) = 1$.  A vertex other than $p$ all of whose edges lie in
$E_{\mathrm{top}}$ is in a row before $m$, so it is not $q$, and its degree in
$A$ is its degree in $W$, which is $0$ or $2$.  So $A$ satisfies (D3).  The
same argument, with Lemma~\ref{lem:app-edges}(b), shows that
$B = W \cap E_{\mathrm{bot}}$ is a partial drawing of $E_{\mathrm{bot}}$
from~$q$.

\emph{$\Phi(W)$ lies in $\mathcal{P}$.}  The union $A \cup B$ is $W$, a walk,
so the states satisfy (J1) and (J3) by Lemma~\ref{lem:app-join}, and (J2) by
Lemma~\ref{lem:app-shape}(iii).

\emph{$\Phi$ is one to one.}  The two parts partition the edges, so
$W = A \cup B$ is recovered from $\Phi(W)$.

\emph{Every pair in $\mathcal{P}$ is reached.}  For $(A, B)$ in
$\mathcal{P}$, the union $W = A \cup B$ is a walk by
Lemma~\ref{lem:app-join}.  Since $A \subseteq E_{\mathrm{top}}$ and
$B \subseteq E_{\mathrm{bot}}$, $\Phi(W) = (A, B)$.

So $\sawcount{\nverts}$, the number of walks, equals the number of pairs in
$\mathcal{P}$.  Whether a pair lies in $\mathcal{P}$ depends only on its two
frontier states.  Grouping the pairs by their states, and counting the top
drawings by the definition of $u$ and the bottom drawings by
Lemma~\ref{lem:app-turn}, gives
\[
  \sawcount{\nverts} \;=\; \sum_{(\sigma,\beta)} u[\sigma]\, y[\bar\beta],
\]
where the sum runs over the pairs of a top state $\sigma$ and a bottom state
$\beta$ that satisfy (J1) to (J3).  A pair in which either state belongs to no partial drawing adds zero to the
sum, so it does not matter whether such pairs are included.
Write $\tau = \bar\beta$.  Turning is its
own inverse, so $\beta = \bar\tau$, and $\tau$ runs over all states as
$\beta$ does.  The sum becomes $\sum u[\sigma]\, y[\tau]$ over the pairs for
which $\sigma$ and $\bar\tau$ satisfy (J1) to (J3).  That is the statement of the joining lemma.
\end{proof}

The hypothesis $\nverts \geq 3$ is used only through
$1 \leq m \leq \nverts-2$, and it cannot be dropped.  At $\nverts = 1$ the single vertex is both corners, no
state has a loose end, the sum is zero, and $\sawcount{1} = 1$.

\subsection{The cut between two rows}
\label{app:rowcut}

When $\nverts$ is even, the cut can run between two rows.  Then the edges that
cross it are forced: a walk uses exactly those at the slots holding a loose
end.

\begin{proposition}[cut between two rows]
\label{prop:rowcut}
Let $\nverts \geq 4$ be even and $m = \nverts/2 - 1$, so that the cut runs
between rows $m$ and $m+1$.  Let the top part $E'_{\mathrm{top}}$ be the
edges with both ends in rows $0$ to $m$, let $C$ be the $\nverts$ vertical
edges between rows $m$ and $m+1$, and let the bottom part $E'_{\mathrm{bot}}$
be the edges with both ends in rows $m+1$ to $\nverts-1$.  For a frontier
state $\sigma$ of row $m$, let $u[\sigma]$ be the number of partial drawings
of $E'_{\mathrm{top}}$ from $p$ with frontier state $\sigma$.  Read the state
of a partial drawing of $E'_{\mathrm{bot}}$ from $q$ on row $m+1$, with slot
$c$ at column $c$, so that slot $c$ of one row faces slot $c$ of the other
across an edge of $C$.  Then $\sawcount{\nverts} = \sum u[\sigma]\, u[\tau]$
over the pairs of states for which $\sigma$ and $\bar\tau$ satisfy (J1) to
(J3).
\end{proposition}

Here $L(X)$, the loose ends and the joins of a partial drawing $X$ are read on
row $m$ when $X$ is a drawing of $E'_{\mathrm{top}}$, and on row $m+1$ when it
is a drawing of $E'_{\mathrm{bot}}$.  The conditions (J1) to (J3), the
alternating sequence and the graph of joins are defined as before, and
Lemma~\ref{lem:app-sequence} holds unchanged, because it concerns only the two
states.  Property~(S) here is the claim that the sweep computes $u$: its count array after the
last horizontal edge of row $m$, with the counts of sweep states that share
one frontier state added up, is $u$.  The drawing check confirms this state by
state at 4 and 6 vertices per side.

For a column $c$, write $e_c$ for the
edge of $C$ at column $c$, and for a set $L$ of columns write $C_L$ for the
set of edges $e_c$ with $c \in L$.

\begin{proof}
\emph{Where the edges lie.}  A vertex $(r,c)$ has its horizontal edges in row
$r$ and its vertical edges between rows $r-1$, $r$ and $r+1$.  So
\begin{itemize}[(a$'$)]
\item[(a$'$)] every edge at a vertex of a row $r < m$ lies in
  $E'_{\mathrm{top}}$, because all three rows are at most $m$;
\item[(b$'$)] every edge at a vertex of a row $r > m+1$ lies in
  $E'_{\mathrm{bot}}$, because all three rows are at least $m+1$;
\item[(c$'$)] the vertex $(m,c)$ has exactly one edge outside
  $E'_{\mathrm{top}}$, the edge $e_c$, and the vertex $(m+1,c)$ has exactly
  one edge outside $E'_{\mathrm{bot}}$, the same edge $e_c$; and
\item[(d$'$)] the half turn maps $E'_{\mathrm{bot}}$ onto
  $E'_{\mathrm{top}}$, $C$ onto itself, $q$ to $p$, and row $m+1$ onto row
  $m$ with column $c$ going to column $\nverts-1-c$, because
  $\nverts-1-(m+1) = m$.
\end{itemize}
Because $\nverts \geq 4$, we have $m \geq 1$ and $m+1 \leq \nverts-2$, so
$p$, on row $0$, and $q$, on row $\nverts-1$, lie on neither of the rows $m$
and $m+1$.  By (a$'$) to (c$'$), the vertices all of whose edges lie in
$E'_{\mathrm{top}}$ are those of the rows before $m$, and those all of whose
edges lie in $E'_{\mathrm{bot}}$ are those of the rows after $m+1$.  Each
corner is among the vertices of its own part.

\emph{Shape and turn.}  Lemma~\ref{lem:app-shape} holds for a partial
drawing of $E'_{\mathrm{top}}$ from $p$, with boundary row $m$, and for a
partial drawing of $E'_{\mathrm{bot}}$ from $q$, with boundary row $m+1$.  The
proof is the same, with (a$'$) and (b$'$) in place of
Lemma~\ref{lem:app-edges}(a) and~(b).  The one change is in part~(i): a vertex
of the boundary row has degree at most two by (D1), and it may have degree two
in either drawing.  Lemma~\ref{lem:app-turn} holds with $E'_{\mathrm{bot}}$
and $E'_{\mathrm{top}}$ in place of $E_{\mathrm{bot}}$ and
$E_{\mathrm{top}} \setminus H$, by (d$'$), with the same proof.  So for every
state $\beta$, the number of partial drawings of $E'_{\mathrm{bot}}$ from $q$
with frontier state $\beta$ on row $m+1$ is $u[\bar\beta]$.

\emph{The crossing edges are forced.}  Let $W$ be a walk, and let
$A = W \cap E'_{\mathrm{top}}$, $B = W \cap E'_{\mathrm{bot}}$ and
$X = W \cap C$.  Then $A$ is a partial drawing of $E'_{\mathrm{top}}$ from
$p$.  Conditions (D1) and (D2) carry over from $W$ to $A$.  Every edge at $p$ lies
in $E'_{\mathrm{top}}$ by (a$'$), so $\deg_A(p) = 1$.  A vertex other than $p$
all of whose edges lie in $E'_{\mathrm{top}}$ is in a row before $m$, so it is
not $q$, and its degree in $A$ is its degree in $W$, which is $0$ or $2$.  In
the same way, by (b$'$), $B$ is a partial drawing of $E'_{\mathrm{bot}}$ from
$q$.  By (c$'$), the degree of $(m,c)$ in $W$ is $\deg_A(m,c)$, plus one if
$e_c \in X$.  This vertex is not a corner, so the total is $0$ or $2$.  Hence
$e_c \in X$ exactly when $\deg_A(m,c) = 1$, that is, when $c \in L(A)$.  The
same count at $(m+1,c)$ shows that $e_c \in X$ exactly when $c \in L(B)$.  So
$L(A) = L(B)$, and $X = C_L$ for $L = L(A)$.

\emph{When the union is a walk.}  Let $A$ be a partial drawing of $E'_{\mathrm{top}}$ from $p$
and $B$ a partial drawing of $E'_{\mathrm{bot}}$ from $q$ with
$L(A) = L(B) = L$, and let $G = A \cup C_L \cup B$.  We show that $G$ is a
walk if and only if (J3) holds, in the five steps of
Lemma~\ref{lem:app-join}.  The sets $A$, $C_L$ and $B$ are disjoint, so the
degree of a vertex in $G$ is the sum of its degrees in the three.

\emph{Step 1: degrees off rows $m$ and $m+1$.}  A vertex in a row before $m$
has all of its edges in $E'_{\mathrm{top}}$, by (a$'$).  So its degree in $G$
is its degree in $A$, which is $1$ at $p$ and $0$ or $2$ elsewhere by (D3).
In the same way, by (b$'$), a vertex in a row after $m+1$ has degree $1$ in
$G$ at $q$ and $0$ or $2$ elsewhere.

\emph{Step 2: degrees on rows $m$ and $m+1$.}  By (c$'$), the degree of
$(m,c)$ in $G$ is $\deg_A(m,c)$, plus one if $c \in L$.  If $c \in L$, then
$\deg_A(m,c) = 1$ and the total is $2$.  If $c \notin L$, then
$\deg_A(m,c)$ is $0$ or $2$, and so is the total.  Row $m+1$ is the same, with
$B$ in place of $A$.  Together with step~1, $G$ satisfies (W1).

\emph{Step 3: how the partial paths meet.}  The partial paths of $A$ lie in rows $0$
to $m$, and those of $B$ in rows $m+1$ to $\nverts-1$, so a partial path of
$A$ and one of $B$ share no vertex.  Two partial paths of the same drawing
share no vertex, because they are different components of it.  For $c \in L$,
the edge $e_c$ connects $(m,c)$, which is an end of exactly one partial path of
$A$, to $(m+1,c)$, which is an end of exactly one partial path of $B$, by
Lemma~\ref{lem:app-shape}(iii).  Two edges of $C_L$ share no vertex.  Each
partial path of $A$ stands for one top edge of $J$, the one between its two
ends, with $(m,c)$ read as slot $c$.  Each partial path of $B$ stands for one
bottom edge, with $(m+1,c)$ read as slot $c$.  This is a one-to-one
correspondence between partial paths and edges of $J$.

\emph{Step 4: the walk inside $G$.}  Let $p, x_0, x_1, \ldots, x_k, q$ be the
path of $J$ given by Lemma~\ref{lem:app-sequence}.  Replace each of its edges
by the partial path it stands for, and at each slot $x_i$ insert the edge
$e_{x_i}$, between the partial path of $A$ that ends at $(m,x_i)$ and the
partial path of $B$ that ends at $(m+1,x_i)$.  Call these partial paths and
edges the pieces, in this order.  Consecutive pieces share exactly one vertex,
their common end.

Two pieces that are not consecutive share no vertex.  Two partial paths share
none, by step~3.  The edge $e_{x_i}$ meets a partial path of $A$ only at
$(m,x_i)$, which has degree one in $A$ and so lies on exactly one partial path
of $A$, its neighbour on one side.  In the same way it meets only one partial
path of $B$, its neighbour on the other side.  It shares no vertex with another
edge of $C_L$.  The pieces therefore connect, end to end, into a path $Q$ in $G$ from
$p$ to $q$.  Its ends have degree one in $G$ by step~1, and its inner vertices
have degree two in $Q$ and at most two in $G$ by steps~1 and~2.  So $Q$ is a
whole component of $G$.

\emph{Step 5: cycles.}  Suppose (J3) holds.  Then $J$ is the path, by
Lemma~\ref{lem:app-sequence}.  So every partial path of $A$ and of $B$ is a
piece of $Q$ by step~3, and every slot of $L$ is one of the $x_i$, so every
edge of $C_L$ is a piece too.  Hence $G = Q$, and $G$ is a walk.

Suppose (J3) fails.  Then $J$ has a cycle, again by Lemma~\ref{lem:app-sequence}, and
a slot $c$ of $L$ lies on it, off the path of $J$.  The vertex $(m,c)$ is not
on $Q$.  It lies on no partial path of $B$, because those lie in rows after
$m$.  It has degree one in $A$, so it lies on exactly one partial path of $A$,
as an end: the one that stands for the top edge of $J$ at $c$.  That edge is
on the cycle and not on the path of $J$, so this partial path is not a piece
of $Q$.  It lies on no edge $e_{x_i}$ of $Q$, because those are in the columns
$x_0, \ldots, x_k$ and $c$ is not one of them.  But $(m,c)$ has degree
two in $G$ by step~2, so $G$ has a component other than $Q$ with an edge, and
by (W1) and Lemma~\ref{lem:app-walks} that component is a cycle.  So $G$ is
not a walk.

\emph{Counting.}  Let $\mathcal{P}'$ be the set of pairs $(A, B)$ in which $A$
is a partial drawing of $E'_{\mathrm{top}}$ from $p$, $B$ is a partial drawing
of $E'_{\mathrm{bot}}$ from $q$, and their frontier states satisfy (J1), (J2)
and (J3).  Map each walk $W$ to $\Phi'(W) = (W \cap E'_{\mathrm{top}},
W \cap E'_{\mathrm{bot}})$.  We show that $\Phi'$ is a one-to-one
correspondence between walks and $\mathcal{P}'$.

\emph{$\Phi'(W)$ lies in $\mathcal{P}'$.}  By the paragraph on crossing edges,
$\Phi'(W) = (A, B)$ is a pair of partial drawings with $L(A) = L(B) = L$, and
$W = A \cup C_L \cup B$.  So (J1) holds.  The union $A \cup C_L \cup B$ is a
walk, so (J3) holds by the paragraph on when the union is a walk, and (J2)
holds by Lemma~\ref{lem:app-shape}(iii).

\emph{$\Phi'$ is one to one.}  Again by the paragraph on crossing edges,
$W = A \cup C_{L(A)} \cup B$ is recovered from $\Phi'(W) = (A, B)$.

\emph{Every pair in $\mathcal{P}'$ is reached.}  Let $(A, B)$ lie in
$\mathcal{P}'$.  By (J1), $L(A) = L(B) = L$, and by the paragraph on when the
union is a walk, $W = A \cup C_L \cup B$ is a walk.  The set $C_L$ is disjoint from
$E'_{\mathrm{top}}$ and from $E'_{\mathrm{bot}}$, and so are $B$ and $A$
respectively.  So $W \cap E'_{\mathrm{top}} = A$ and
$W \cap E'_{\mathrm{bot}} = B$, that is, $\Phi'(W) = (A, B)$.  A pair whose
loose-end sets differ fails (J1) and is not in $\mathcal{P}'$, and by the
paragraph on crossing edges it is not the image of any walk either.

So $\sawcount{\nverts}$ equals the number of pairs in $\mathcal{P}'$.
Whether a pair lies in $\mathcal{P}'$ depends only on its two frontier
states.  Grouping the pairs by their states, and counting the top drawings by
the definition of $u$ and the bottom drawings by the turned form of
Lemma~\ref{lem:app-turn}, gives
$\sawcount{\nverts} = \sum u[\sigma]\, u[\bar\beta]$ over the pairs
$(\sigma, \beta)$ that satisfy (J1) to (J3).  Writing $\tau = \bar\beta$, as
in the proof of Lemma~\ref{lem:glue}, gives the statement.
\end{proof}

At $\nverts = 2$ the start corner is on the boundary row and the proposition
fails: the sum is zero and $\sawcount{2} = 2$.

\subsection{The separately written lemma check}

The separately written lemma check of Table~\ref{tab:programs} was written
during an external review of the proof, from the definitions of this appendix
alone, and it shares no code with the prototypes.  It does not test (S).  It
confirms that the sum of the joining lemma equals $\sawcount{\nverts}$ at
3, 5 and 7 vertices per side and that the sum of
Proposition~\ref{prop:rowcut} does at 4 and 6.  It also confirms
Lemma~\ref{lem:app-turn}.

The same program decides (J3) two ways, by following the
alternating sequence and by testing whether the graph of joins $J$ is
connected, and the two agree on every pair of states that hold loose
ends in the same slots.  At 3 to 5 vertices per side it confirms, pair by
pair, that the legal pairs are exactly the pairs whose union is a walk.  It
also checks Lemma~\ref{lem:app-sequence} on every pair of pairings of up to
nine loose ends, crossing ones included, which is 893\,025 pairs at nine.

\section{The transition rule}
\label{app:rule}

This appendix writes out the transition rule of Section~\ref{sec:background}
for \seq{A007764}, as the engine applies it.  Section~\ref{sec:variants}
describes the changes for the Hamiltonian counts.  The rule works on the
strings of Figure~\ref{fig:frontier}, one symbol per slot: \texttt{.} for a
free slot, \texttt{(} for a left end, \texttt{)} for a right end and
\texttt{*} for the blocked position.  Table~\ref{tab:rule} gives the
horizontal edge decisions.

\begin{table}[t]
\caption{The transition rule for \seq{A007764} at the horizontal edge between
slots $i$ and $i+1$.  The symbols are those of Figure~\ref{fig:frontier}:
\texttt{.} free, \texttt{(} left end, \texttt{)} right end, \texttt{*} the
blocked position.  Columns $a$ and $b$ give the symbols of slots $i$ and
$i+1$.  Skipping the edge always gives one successor: the same state, with
\texttt{.} in place of a \texttt{*} at slot $i$.  Taking the edge gives the
successor whose slots $i$ and $i+1$ the third column shows, or none.  Each successor receives the count of
the state, and the counts of equal successors are added.  The \emph{partner}
of a loose end is the other end of its pair, found by nesting, and the
corner-linked end has none.  When both slots hold loose ends, taking the edge
joins their two partners into one pair, and if one of the two slots holds the
corner-linked end, the partner of the other becomes the corner-linked end.}
\label{tab:rule}
\small
\begin{tabular}{@{}ccL{86pt}L{150pt}@{}}
\toprule
$a$ & $b$ & Slots $i$, $i+1$ after taking & Note \\
\midrule
\texttt{*} & any & no successor & slot $i$ already has two edges \\
\texttt{(} & \texttt{)} & no successor & the edge would close a cycle \\
\texttt{.} & \texttt{.} & \texttt{(}\,\texttt{)} & a new partial path \\
\texttt{.} & \texttt{(} & \texttt{(}\,\texttt{*} & the loose end moves left \\
\texttt{.} & \texttt{)} & \texttt{)}\,\texttt{*} & the loose end moves left \\
\texttt{(} & \texttt{.} & \texttt{.}\,\texttt{(} & the loose end moves right \\
\texttt{)} & \texttt{.} & \texttt{.}\,\texttt{)} & the loose end moves right \\
\texttt{(} & \texttt{(} & \texttt{.}\,\texttt{*} & the partner of slot $i+1$ becomes \texttt{(} \\
\texttt{)} & \texttt{)} & \texttt{.}\,\texttt{*} & the partner of slot $i$ becomes \texttt{)} \\
\texttt{)} & \texttt{(} & \texttt{.}\,\texttt{*} & no other symbol changes \\
\bottomrule
\end{tabular}
\end{table}

The sweep starts from the state with \texttt{)} at slot $0$ and \texttt{.}
elsewhere: the \texttt{)} is the start corner, treated as a corner-linked end
before it has an edge.  In every row but the last, the decision on the horizontal edge
between slots $c$ and $c+1$ is followed by the decision on the vertical edge
below slot $c$, and the row ends with the vertical edge below slot
$\nverts-1$.  Each vertical decision is forced: a loose end continues
down and keeps its symbol, and a free slot takes no edge.  A \texttt{*}, which
a vertical decision meets only at the last column, becomes \texttt{.}, so each
of these rows ends with no blocked position.  The last row has no vertical
decisions, and its last edge is not taken when slot $\nverts-1$ already holds a
loose end, because the end corner has only one edge.  After that edge, the
count of the state with \texttt{)} at slot $\nverts-1$ and \texttt{.}
elsewhere is $\sawcount{\nverts}$.

%% file: main.bbl
\begin{thebibliography}{84}
\providecommand{\natexlab}[1]{#1}
\providecommand{\url}[1]{{#1}}
\providecommand{\urlprefix}{URL }
\providecommand{\doi}[1]{\url{https://doi.org/#1}}
\providecommand{\eprint}[2][]{\url{#2}}
 \bibcommenthead

\bibitem[{Angel et~al.(2024)Angel, Ioannidis, Margolin, Setty, and
  Woods}]{angel2024reef}
Angel S, Ioannidis E, Margolin E, et~al (2024) Reef: Fast succinct
  non-interactive zero-knowledge regex proofs. In: 33rd USENIX Security
  Symposium (USENIX Security '24). USENIX Association, pp 3801--3818

\bibitem[{Arun et~al.(2024)Arun, Setty, and Thaler}]{arun2024jolt}
Arun A, Setty S, Thaler J (2024) Jolt: {SNARKs} for virtual machines via
  lookups. In: Advances in Cryptology -- EUROCRYPT 2024, LNCS, vol 14656.
  Springer, pp 3--33, \doi{10.1007/978-3-031-58751-1_1}

\bibitem[{Bairavasundaram et~al.(2008)Bairavasundaram, Goodson, Schroeder,
  Arpaci-Dusseau, and Arpaci-Dusseau}]{bairavasundaram2008corruption}
Bairavasundaram LN, Goodson GR, Schroeder B, et~al (2008) An analysis of data
  corruption in the storage stack. In: 6th USENIX Conference on File and
  Storage Technologies (FAST '08). USENIX Association, pp 223--238,
  \urlprefix\url{https://www.usenix.org/legacy/event/fast08/tech/full_papers/bairavasundaram/bairavasundaram.pdf},
  extended version: ACM Transactions on Storage 4(3), 2008,
  doi:10.1145/1416944.1416947

\bibitem[{Barsi and Maestrini(1973)}]{barsi1973rrns}
Barsi F, Maestrini P (1973) Error correcting properties of redundant residue
  number systems. IEEE Transactions on Computers C-22(3):307--315.
  \doi{10.1109/T-C.1973.223711}

\bibitem[{Blanco and Zeilberger(2026)}]{blanco2026hamiltonian}
Blanco P, Zeilberger D (2026) Counting (and randomly generating) {H}amiltonian
  cycles in rectangular grids. Maple Transactions 6(3).
  \doi{10.5206/mt.v6i3.27177},
  {\href{https://arxiv.org/abs/2603.24315}{{arXiv:2603.24315}}}

\bibitem[{Blum et~al.(1994)Blum, Evans, Gemmell, Kannan, and
  Naor}]{blum1994memories}
Blum M, Evans WS, Gemmell P, et~al (1994) Checking the correctness of memories.
  Algorithmica 12(2--3):225--244. \doi{10.1007/BF01185212}

\bibitem[{Bousquet-M{\'e}lou et~al.(2005)Bousquet-M{\'e}lou, Guttmann, and
  Jensen}]{bousquetmelou2005saw}
Bousquet-M{\'e}lou M, Guttmann AJ, Jensen I (2005) Self-avoiding walks crossing
  a square. Journal of Physics A: Mathematical and General 38(42):9159--9181.
  \doi{10.1088/0305-4470/38/42/001},
  {\href{https://arxiv.org/abs/cond-mat/0506341}{{arXiv:cond-mat/0506341}}}
  {[cond-mat.stat-mech]}

\bibitem[{Bryant et~al.(2023)Bryant, Nawrocki, Avigad, and
  Heule}]{bryant2023cpog}
Bryant RE, Nawrocki W, Avigad J, et~al (2023) Certified knowledge compilation
  with application to verified model counting. In: 26th International
  Conference on Theory and Applications of Satisfiability Testing (SAT 2023),
  LIPIcs, vol 271. Schloss Dagstuhl -- Leibniz-Zentrum f{\"u}r Informatik, pp
  6:1--6:20, \doi{10.4230/LIPIcs.SAT.2023.6}

\bibitem[{Cai and Maran(2022)}]{cai2022cycles}
Cai JY, Maran A (2022) Counting cycles on planar graphs in subexponential time.
  In: Computing and Combinatorics (COCOON 2022), LNCS, vol 13595. Springer, pp
  268--279, \doi{10.1007/978-3-031-22105-7_24}, journal version: Algorithmica
  86(2):656--693, 2024, doi:10.1007/s00453-023-01182-4,
  {\href{https://arxiv.org/abs/2208.09948}{{arXiv:2208.09948}}}

\bibitem[{Cavelan and Ciorba(2019)}]{cavelan2019stencil}
Cavelan A, Ciorba FM (2019) Algorithm-based fault tolerance for parallel
  stencil computations. In: 2019 IEEE International Conference on Cluster
  Computing (CLUSTER). IEEE, pp 1--11, \doi{10.1109/CLUSTER.2019.8891034},
  {\href{https://arxiv.org/abs/1909.00709}{{arXiv:1909.00709}}}

\bibitem[{Clisby and Jensen(2012)}]{clisby2012transfer}
Clisby N, Jensen I (2012) A new transfer-matrix algorithm for exact
  enumerations: self-avoiding polygons on the square lattice. Journal of
  Physics A: Mathematical and Theoretical 45(11):115202.
  \doi{10.1088/1751-8113/45/11/115202},
  {\href{https://arxiv.org/abs/1111.5877}{{arXiv:1111.5877}}}

\bibitem[{Conway(2017)}]{conway2017design}
Conway AR (2017) The design of efficient dynamic programming and transfer
  matrix enumeration algorithms. Journal of Physics A: Mathematical and
  Theoretical 50(35):353001. \doi{10.1088/1751-8121/aa8120}, arXiv title: ``The
  design of efficient algorithms for enumeration'',
  {\href{https://arxiv.org/abs/1610.09806}{{arXiv:1610.09806}}} {[math.CO]}

\bibitem[{Conway et~al.(1993)Conway, Enting, and
  Guttmann}]{conway1993algebraic}
Conway AR, Enting IG, Guttmann AJ (1993) Algebraic techniques for enumerating
  self-avoiding walks on the square lattice. Journal of Physics A: Mathematical
  and General 26(7):1519--1534. \doi{10.1088/0305-4470/26/7/012},
  {\href{https://arxiv.org/abs/hep-lat/9211062}{{arXiv:hep-lat/9211062}}}

\bibitem[{Demirovi{\'c} et~al.(2024)Demirovi{\'c}, McCreesh, McIlree,
  Nordstr{\"o}m, Oertel, and Sidorov}]{demirovic2024dp}
Demirovi{\'c} E, McCreesh C, McIlree MJ, et~al (2024) Pseudo-boolean reasoning
  about states and transitions to certify dynamic programming and decision
  diagram algorithms. In: 30th International Conference on Principles and
  Practice of Constraint Programming (CP 2024), LIPIcs, vol 307. Schloss
  Dagstuhl -- Leibniz-Zentrum f{\"u}r Informatik, pp 9:1--9:21,
  \doi{10.4230/LIPIcs.CP.2024.9}

\bibitem[{Di~Francesco et~al.(1997)Di~Francesco, Golinelli, and
  Guitter}]{difrancesco1997meanders}
Di~Francesco P, Golinelli O, Guitter E (1997) Meanders and the
  {T}emperley--{L}ieb algebra. Communications in Mathematical Physics
  186(1):1--59. \doi{10.1007/BF02885671},
  {\href{https://arxiv.org/abs/hep-th/9602025}{{arXiv:hep-th/9602025}}}

\bibitem[{Dixit et~al.(2021)Dixit, Pendharkar, Beadon, Mason, Chakravarthy,
  Muthiah, and Sankar}]{dixit2021sdc}
Dixit HD, Pendharkar S, Beadon M, et~al (2021) Silent data corruptions at
  scale. arXiv preprint arXiv:2102.11245

\bibitem[{Dorn et~al.(2010)Dorn, Penninkx, Bodlaender, and
  Fomin}]{dorn2010spherecut}
Dorn F, Penninkx E, Bodlaender HL, et~al (2010) Efficient exact algorithms on
  planar graphs: Exploiting sphere cut decompositions. Algorithmica
  58(3):790--810. \doi{10.1007/s00453-009-9296-1}

\bibitem[{Enting(1980)}]{enting1980finite}
Enting IG (1980) Generating functions for enumerating self-avoiding rings on
  the square lattice. Journal of Physics A: Mathematical and General
  13(12):3713--3722. \doi{10.1088/0305-4470/13/12/021}

\bibitem[{Freivalds(1977)}]{freivalds1977probabilistic}
Freivalds R (1977) Probabilistic machines can use less running time. In:
  Information Processing 77, Proceedings of the IFIP Congress 77.
  North-Holland, pp 839--842

\bibitem[{Fujiishi(2026{\natexlab{a}})}]{fujiishi2026}
Fujiishi T (2026{\natexlab{a}}) fukashigi-challenge: {GPU} program, residues
  and run records for a(28) and a(29).
  \url{https://github.com/ActiveTK/fukashigi-challenge}, accessed December 12,
  2026

\bibitem[{Fujiishi(2026{\natexlab{b}})}]{fujiishi2026blog}
Fujiishi T (2026{\natexlab{b}}) Updating the computation record of the
  ``{Fukashigi}'' problem: $27 \times 27$ and $28 \times 28$.
  \url{https://note.activetk.jp/etc/fukashigi-challenge}, in Japanese; title
  translated. Accessed December 12, 2026

\bibitem[{Goldwasser et~al.(2015)Goldwasser, Kalai, and
  Rothblum}]{goldwasser2015muggles}
Goldwasser S, Kalai YT, Rothblum GN (2015) Delegating computation: Interactive
  proofs for muggles. Journal of the ACM 62(4):27:1--27:64.
  \doi{10.1145/2699436}

\bibitem[{{Google LLC}(2026)}]{google:sdc}
{Google LLC} (2026) Silent data corruption. Google Cloud Platform Console Help,
  \url{https://support.google.com/cloud/answer/10759085}, undated page.
  Accessed October 17, 2026

\bibitem[{{Great Internet Mersenne Prime
  Search}(2020{\natexlab{a}})}]{gimps:news2020}
{Great Internet Mersenne Prime Search} (2020{\natexlab{a}}) {BIG} changes are
  here! {Prime95} version 30.3 released. News item of September 10, 2020,
  \url{https://www.mersenne.org/}; archived at
  \url{https://web.archive.org/web/20201001042723/https://www.mersenne.org/},
  accessed October 18, 2026

\bibitem[{{Great Internet Mersenne Prime
  Search}(2020{\natexlab{b}})}]{prime95:whatsnew}
{Great Internet Mersenne Prime Search} (2020{\natexlab{b}}) {Prime95} release
  notes (whatsnew.txt), through version 30.3.
  \url{https://www.mersenne.org/download/whatsnew_303b6.txt}, accessed October
  18, 2026

\bibitem[{{Great Internet Mersenne Prime Search}(2026)}]{gimps:math}
{Great Internet Mersenne Prime Search} (2026) Mathematics and research
  strategy. \url{https://www.mersenne.org/various/math.php}, section ``PRP
  (Probable Prime) Testing''. Accessed October 18, 2026

\bibitem[{Guttmann and Jensen(2022)}]{guttmann2022domain}
Guttmann AJ, Jensen I (2022) Self-avoiding walks and polygons crossing a domain
  on the square and hexagonal lattices. Journal of Physics A: Mathematical and
  Theoretical 55(48):485201. \doi{10.1088/1751-8121/aca3de},
  {\href{https://arxiv.org/abs/2208.06744}{{arXiv:2208.06744}}} {[math-ph]}

\bibitem[{Guttmann and Jensen(2023)}]{guttmann2023gerrymander}
Guttmann AJ, Jensen I (2023) The gerrymander sequence, or {A348456}. Advances
  in Applied Mathematics 148:102520. \doi{10.1016/j.aam.2023.102520},
  {\href{https://arxiv.org/abs/2211.14482}{{arXiv:2211.14482}}} {[math.CO]}

\bibitem[{Guttmann et~al.(2022)Guttmann, Jensen, and
  Owczarek}]{guttmann2022within}
Guttmann AJ, Jensen I, Owczarek AL (2022) Self-avoiding walks contained within
  a square. Journal of Physics A: Mathematical and Theoretical 55(42):425201.
  \doi{10.1088/1751-8121/ac9439},
  {\href{https://arxiv.org/abs/2207.09731}{{arXiv:2207.09731}}}

\bibitem[{Haber and Stornetta(1991)}]{haber1991timestamp}
Haber S, Stornetta WS (1991) How to time-stamp a digital document. Journal of
  Cryptology 3(2):99--111. \doi{10.1007/BF00196791}

\bibitem[{{Hetzner Online GmbH}(2021)}]{hetzner:ax101}
{Hetzner Online GmbH} (2021) Dedicated root server {AX101}. Product page,
  archived by the Internet Archive on June 14, 2021,
  \url{https://web.archive.org/web/20210614052833/https://www.hetzner.com/dedicated-rootserver/ax101},
  the live address no longer serves the page. Accessed October 17, 2026

\bibitem[{Heule(2018)}]{heule2018schur}
Heule MJH (2018) Schur number five. In: Proceedings of the Thirty-Second AAAI
  Conference on Artificial Intelligence (AAAI-18), vol~32. AAAI Press, pp
  6598--6606, \doi{10.1609/aaai.v32i1.12209}

\bibitem[{Heule et~al.(2016)Heule, Kullmann, and Marek}]{heule2016pythagorean}
Heule MJH, Kullmann O, Marek VW (2016) Solving and verifying the {B}oolean
  {P}ythagorean triples problem via cube-and-conquer. In: Theory and
  Applications of Satisfiability Testing (SAT 2016), LNCS, vol 9710. Springer,
  pp 228--245, \doi{10.1007/978-3-319-40970-2_15}

\bibitem[{Hochschild et~al.(2021)Hochschild, Turner, Mogul, Govindaraju,
  Ranganathan, Culler, and Vahdat}]{hochschild2021cores}
Hochschild PH, Turner P, Mogul JC, et~al (2021) Cores that don't count. In:
  Proceedings of the Workshop on Hot Topics in Operating Systems (HotOS '21),
  pp 9--16, \doi{10.1145/3458336.3465297}

\bibitem[{Huang and Abraham(1984)}]{huang1984abft}
Huang KH, Abraham JA (1984) Algorithm-based fault tolerance for matrix
  operations. IEEE Transactions on Computers C-33(6):518--528.
  \doi{10.1109/TC.1984.1676475}

\bibitem[{Iwashita(2013)}]{ggcount}
Iwashita H (2013) {GGCount}: A {C++} program for fast computation of the number
  of paths in a grid graph. \url{https://github.com/kunisura/GGCount}

\bibitem[{Iwashita et~al.(2012)Iwashita, Kawahara, and
  Minato}]{iwashita2012zdd}
Iwashita H, Kawahara J, Minato Si (2012) {ZDD}-based computation of the number
  of paths in a graph. TCS Technical Report TCS-TR-A-12-60, Division of
  Computer Science, Graduate School of Information Science and Technology,
  Hokkaido University, Sapporo, Japan,
  \urlprefix\url{https://www-alg.ist.hokudai.ac.jp/~thomas/TCSTR/tcstr_12_60/tcstr_12_60.pdf},
  report Series A, September 18, 2012

\bibitem[{Iwashita et~al.(2013)Iwashita, Nakazawa, Kawahara, Uno, and
  Minato}]{iwashita2013grid}
Iwashita H, Nakazawa Y, Kawahara J, et~al (2013) Efficient computation of the
  number of paths in a grid graph with minimal perfect hash functions. TCS
  Technical Report TCS-TR-A-13-64, Division of Computer Science, Graduate
  School of Information Science and Technology, Hokkaido University, Sapporo,
  Japan,
  \urlprefix\url{https://www-alg.ist.hokudai.ac.jp/~thomas/TCSTR/tcstr_13_64/tcstr_13_64.pdf},
  report Series A, April 26, 2013

\bibitem[{Jacobsen(2007)}]{jacobsen2007exact}
Jacobsen JL (2007) Exact enumeration of {H}amiltonian circuits, walks and
  chains in two and three dimensions. Journal of Physics A: Mathematical and
  Theoretical 40(49):14667--14678. \doi{10.1088/1751-8113/40/49/003},
  {\href{https://arxiv.org/abs/0709.2322}{{arXiv:0709.2322}}}
  {[cond-mat.stat-mech]}

\bibitem[{J{\"a}kel(2023)}]{jaekel2023d9}
J{\"a}kel C (2023) A computation of the ninth {D}edekind number. Journal of
  Computational Algebra 6--7:100006. \doi{10.1016/j.jaca.2023.100006},
  {\href{https://arxiv.org/abs/2304.00895}{{arXiv:2304.00895}}}

\bibitem[{Jensen(2003)}]{jensen2003parallel}
Jensen I (2003) A parallel algorithm for the enumeration of self-avoiding
  polygons on the square lattice. Journal of Physics A: Mathematical and
  General 36(21):5731--5745. \doi{10.1088/0305-4470/36/21/304},
  {\href{https://arxiv.org/abs/cond-mat/0301468}{{arXiv:cond-mat/0301468}}}

\bibitem[{Jensen and Guttmann(1999)}]{jensen1999polygons}
Jensen I, Guttmann AJ (1999) Self-avoiding polygons on the square lattice.
  Journal of Physics A: Mathematical and General 32(26):4867--4876.
  \doi{10.1088/0305-4470/32/26/305},
  {\href{https://arxiv.org/abs/cond-mat/9905291}{{arXiv:cond-mat/9905291}}}

\bibitem[{Karavaev(2011{\natexlab{a}})}]{karavaev2011cycles}
Karavaev AM (2011{\natexlab{a}}) Encoding of states in the transfer matrix
  method for counting {H}amiltonian cycles on rectangular grids, cylinders and
  tori. Informatsionnye Protsessy 11(4):476--499.
  \urlprefix\url{https://web.archive.org/web/20180424143624/http://www.jip.ru/2011/476-499-2011.pdf},
  in Russian; title translated

\bibitem[{Karavaev(2011{\natexlab{b}})}]{karavaev2011paths}
Karavaev AM (2011{\natexlab{b}}) An improved transfer matrix method for
  counting {H}amiltonian paths on rectangular grids and cylinders.
  Informatsionnye Protsessy 11(3):336--347.
  \urlprefix\url{https://web.archive.org/web/20180423221254/http://www.jip.ru/2011/336-347-2011.pdf},
  in Russian; title translated

\bibitem[{Kauers et~al.(2022)Kauers, Koutschan, and
  Spahn}]{kauers2022gerrymander}
Kauers M, Koutschan C, Spahn G (2022) How does the gerrymander sequence
  continue? Journal of Integer Sequences 25(9):Article 22.9.7.
  \urlprefix\url{https://cs.uwaterloo.ca/journals/JIS/VOL25/Kauers/kauers6.html}

\bibitem[{{KIOXIA Corporation}(2023)}]{kioxia:cd7r}
{KIOXIA Corporation} (2023) {KIOXIA CD7-R} series (2.5-inch): Data center
  {NVMe} read intensive {SSD}, product brief.
  \url{https://www.kioxia.com/content/dam/kioxia/shared/business/ssd/data-center-ssd/asset/productbrief/dSSD-CD7-R-U.2-product-brief.pdf},
  rev.~1.2. Accessed October 17, 2026

\bibitem[{Knuth(2008)}]{knuth2008fasc1b}
Knuth DE (2008) {The Art of Computer Programming}, volume 4, pre-fascicle {1B}:
  A draft of section 7.1.4: Binary decision diagrams.
  \url{https://www-cs-faculty.stanford.edu/~knuth/fasc1b.ps.gz}, zeroth
  printing (revision 6), December 22, 2008. Read from the Internet Archive
  capture of January 16, 2009

\bibitem[{Knuth(2011)}]{knuth2011taocp4a}
Knuth DE (2011) {The Art of Computer Programming}, Volume 4A: Combinatorial
  Algorithms, Part 1. Addison-Wesley, Upper Saddle River, NJ

\bibitem[{Korf(2004)}]{korf2004frontier}
Korf RE (2004) Best-first frontier search with delayed duplicate detection. In:
  Proceedings of the 19th National Conference on Artificial Intelligence
  (AAAI-04). AAAI Press, pp 650--657,
  \urlprefix\url{https://cdn.aaai.org/AAAI/2004/AAAI04-103.pdf}

\bibitem[{Kothapalli et~al.(2022)Kothapalli, Setty, and
  Tzialla}]{kothapalli2022nova}
Kothapalli A, Setty S, Tzialla I (2022) Nova: Recursive zero-knowledge
  arguments from folding schemes. In: Advances in Cryptology -- CRYPTO 2022,
  LNCS, vol 13510. Springer, pp 359--388, \doi{10.1007/978-3-031-15985-5_13}

\bibitem[{Krishna et~al.(1992)Krishna, Lin, and Sun}]{krishna1992rrns}
Krishna H, Lin KY, Sun JD (1992) A coding theory approach to error control in
  redundant residue number systems --- part {I}: Theory and single error
  correction. IEEE Transactions on Circuits and Systems II: Analog and Digital
  Signal Processing 39(1):8--17. \doi{10.1109/82.204106}

\bibitem[{Li and Gallot(2022)}]{li2022modexp}
Li D, Gallot Y (2022) An efficient modular exponentiation proof scheme. arXiv
  preprint arXiv:2209.15623

\bibitem[{Lund et~al.(1992)Lund, Fortnow, Karloff, and
  Nisan}]{lund1992algebraic}
Lund C, Fortnow L, Karloff H, et~al (1992) Algebraic methods for interactive
  proof systems. Journal of the ACM 39(4):859--868. \doi{10.1145/146585.146605}

\bibitem[{Mandelbaum(1972)}]{mandelbaum1972residue}
Mandelbaum D (1972) Error correction in residue arithmetic. IEEE Transactions
  on Computers C-21(6):538--545. \doi{10.1109/TC.1972.5009006}

\bibitem[{McConnell et~al.(2011)McConnell, Mehlhorn, N{\"a}her, and
  Schweitzer}]{mcconnell2011certifying}
McConnell RM, Mehlhorn K, N{\"a}her S, et~al (2011) Certifying algorithms.
  Computer Science Review 5(2):119--161. \doi{10.1016/j.cosrev.2010.09.009}

\bibitem[{McCreesh et~al.(2026)McCreesh, Nordstr{\"o}m, Oertel, and
  Tan}]{mccreesh2026enumeration}
McCreesh C, Nordstr{\"o}m J, Oertel A, et~al (2026) Proof logging for projected
  enumeration (and counting?) problems in {VeriPB}. In: 32nd International
  Conference on Principles and Practice of Constraint Programming (CP 2026),
  LIPIcs, vol 379. Schloss Dagstuhl -- Leibniz-Zentrum f{\"u}r Informatik, pp
  43:1--43:21, \doi{10.4230/LIPIcs.CP.2026.43}

\bibitem[{O'Connor et~al.(2020)O'Connor, Aumasson, Neves, and
  Wilcox-O'Hearn}]{oconnor2020blake3}
O'Connor J, Aumasson JP, Neves S, et~al (2020) {BLAKE3}: One function, fast
  everywhere.
  \url{https://github.com/BLAKE3-team/BLAKE3-specs/blob/master/blake3.pdf},
  specification, version 20211102173700. Accessed December 12, 2026

\bibitem[{{OEIS Foundation Inc.}(2026{\natexlab{a}})}]{oeis:A001184}
{OEIS Foundation Inc.} (2026{\natexlab{a}}) Entry {A001184}: Number of simple
  {H}amiltonian paths connecting opposite corners of a $(2n+1) \times (2n+1)$
  grid. The On-Line Encyclopedia of Integer Sequences,
  \url{https://oeis.org/A001184}, version~\#19, January 30, 2022. Accessed
  September 6, 2026

\bibitem[{{OEIS Foundation Inc.}(2026{\natexlab{b}})}]{oeis:A003763}
{OEIS Foundation Inc.} (2026{\natexlab{b}}) Entry {A003763}: Number of
  (undirected) {H}amiltonian cycles on a $2n \times 2n$ square grid of points.
  The On-Line Encyclopedia of Integer Sequences,
  \url{https://oeis.org/A003763}, version~\#93, May 30, 2026. b-file accessed
  September 6, 2026

\bibitem[{{OEIS Foundation Inc.}(2026{\natexlab{c}})}]{oeis:A007764}
{OEIS Foundation Inc.} (2026{\natexlab{c}}) Entry {A007764}: Number of
  nonintersecting (or self-avoiding) rook paths joining opposite corners of an
  $n \times n$ grid. The On-Line Encyclopedia of Integer Sequences,
  \url{https://oeis.org/A007764}, version~\#149, December 9, 2026. Accessed
  December 12, 2026

\bibitem[{{OEIS Foundation Inc.}(2026{\natexlab{d}})}]{oeis:A120443}
{OEIS Foundation Inc.} (2026{\natexlab{d}}) Entry {A120443}: Number of
  (undirected) {H}amiltonian paths in the $n \times n$ grid graph. The On-Line
  Encyclopedia of Integer Sequences, \url{https://oeis.org/A120443},
  version~\#65, May 30, 2026. Accessed September 6, 2026

\bibitem[{{OEIS Foundation Inc.}(2026{\natexlab{e}})}]{oeis:A121788}
{OEIS Foundation Inc.} (2026{\natexlab{e}}) Entry {A121788}: ``crossing
  {H}amiltonian walks'' on the square lattice. The On-Line Encyclopedia of
  Integer Sequences, \url{https://oeis.org/A121788}, version~\#9, January 10,
  2019. Accessed September 6, 2026

\bibitem[{{OEIS Foundation Inc.}(2026{\natexlab{f}})}]{oeis:A140517}
{OEIS Foundation Inc.} (2026{\natexlab{f}}) Entry {A140517}: Number of cycles
  in an $n \times n$ grid. The On-Line Encyclopedia of Integer Sequences,
  \url{https://oeis.org/A140517}, version~\#53, February 16, 2025. Accessed
  August 31, 2026

\bibitem[{{OEIS Foundation Inc.}(2026{\natexlab{g}})}]{oeis:A348456}
{OEIS Foundation Inc.} (2026{\natexlab{g}}) Entry {A348456}: Number of ways to
  dissect a $2n \times 2n$ chessboard into two polyominoes each of area $2n^2$.
  The On-Line Encyclopedia of Integer Sequences,
  \url{https://oeis.org/A348456}, version~\#55, October 24, 2025. Accessed
  September 6, 2026

\bibitem[{{OEIS Foundation Inc.}(2026{\natexlab{h}})}]{oeis:A007764history}
{OEIS Foundation Inc.} (2026{\natexlab{h}}) History of entry {A007764}. The
  On-Line Encyclopedia of Integer Sequences,
  \url{https://oeis.org/history?seq=A007764}, revisions~\#143 to \#149.
  Accessed December 12, 2026

\bibitem[{Pettersson(2014)}]{pettersson2014hamiltonian}
Pettersson VH (2014) Enumerating {H}amiltonian cycles. The Electronic Journal
  of Combinatorics 21(4):P4.7. \doi{10.37236/4510}

\bibitem[{Pietrzak(2019)}]{pietrzak2019vdf}
Pietrzak K (2019) Simple verifiable delay functions. In: 10th Innovations in
  Theoretical Computer Science Conference (ITCS 2019), LIPIcs, vol 124. Schloss
  Dagstuhl -- Leibniz-Zentrum f{\"u}r Informatik, pp 60:1--60:15,
  \doi{10.4230/LIPIcs.ITCS.2019.60}

\bibitem[{Preu{\ss}er(2016)}]{preusser2016q27}
Preu{\ss}er TB (2016) The {Q27} project. \url{https://github.com/preusser/q27},
  news item of September 19, 2016. Accessed December 9, 2026

\bibitem[{Preu{\ss}er and Engelhardt(2017)}]{preusser2017queens}
Preu{\ss}er TB, Engelhardt MR (2017) Putting queens in carry chains, no.~27.
  Journal of Signal Processing Systems 88(2):185--201.
  \doi{10.1007/s11265-016-1176-8}, published online September 3, 2016, in print
  August 2017

\bibitem[{Sch{\"o}ll et~al.(2016)Sch{\"o}ll, Braun, Kochte, and
  Wunderlich}]{scholl2016sparse}
Sch{\"o}ll A, Braun C, Kochte MA, et~al (2016) Efficient algorithm-based fault
  tolerance for sparse matrix operations. In: 46th Annual IEEE/IFIP
  International Conference on Dependable Systems and Networks (DSN 2016). IEEE,
  pp 251--262, \doi{10.1109/DSN.2016.31}

\bibitem[{Schram et~al.(2011)Schram, Barkema, and
  Bisseling}]{schram2011sawdoubler}
Schram RD, Barkema GT, Bisseling RH (2011) Exact enumeration of self-avoiding
  walks. Journal of Statistical Mechanics: Theory and Experiment
  2011(06):P06019. \doi{10.1088/1742-5468/2011/06/P06019},
  {\href{https://arxiv.org/abs/1104.2184}{{arXiv:1104.2184}}}

\bibitem[{Schroeder et~al.(2009)Schroeder, Pinheiro, and
  Weber}]{schroeder2009dram}
Schroeder B, Pinheiro E, Weber WD (2009) {DRAM} errors in the wild: A
  large-scale field study. In: Proceedings of the Eleventh International Joint
  Conference on Measurement and Modeling of Computer Systems
  (SIGMETRICS/Performance '09). ACM, pp 193--204, \doi{10.1145/1555349.1555372}

\bibitem[{Setty(2020)}]{setty2020spartan}
Setty S (2020) Spartan: Efficient and general-purpose {zkSNARKs} without
  trusted setup. In: Advances in Cryptology -- CRYPTO 2020, LNCS, vol 12172.
  Springer, pp 704--737, \doi{10.1007/978-3-030-56877-1_25}

\bibitem[{Setty et~al.(2024)Setty, Thaler, and Wahby}]{setty2023lasso}
Setty S, Thaler J, Wahby R (2024) Unlocking the lookup singularity with
  {Lasso}. In: Advances in Cryptology -- EUROCRYPT 2024, LNCS, vol 14656.
  Springer, pp 180--209, \doi{10.1007/978-3-031-58751-1_7}, first circulated as
  Cryptology ePrint Archive, Paper 2023/1216,
  \url{https://eprint.iacr.org/2023/1216}

\bibitem[{Spaans(2013)}]{spaans2013}
Spaans RG (2013) {A007764-fast.c}.
  \url{https://github.com/stubbscroll/OEIS/blob/master/A007764-fast.c}

\bibitem[{Stoyan and Strehl(1995)}]{stoyan1995hamiltonian}
Stoyan R, Strehl V (1995) Enumeration of {H}amiltonian circuits in rectangular
  grids. S{\'e}minaire Lotharingien de Combinatoire 34:B34f.
  \urlprefix\url{https://www.mat.univie.ac.at/~slc/wpapers/s34erlangen.html}

\bibitem[{Thaler(2013)}]{thaler2013timeoptimal}
Thaler J (2013) Time-optimal interactive proofs for circuit evaluation. In:
  Advances in Cryptology -- CRYPTO 2013, LNCS, vol 8043. Springer, pp 71--89,
  \doi{10.1007/978-3-642-40084-1_5}

\bibitem[{{The bbchallenge Collaboration} et~al.(2025){The bbchallenge
  Collaboration}, Blanchard, Briggs, Deka, Fenner, Forster, Georgiev, House,
  Hunter, {Iijil}, K{\k{a}}dzio{\l}ka, Kropitz, Ligocki, {mxdys},
  Na{\'s}ciszewski, {savask}, St{\'e}rin, Xu, Yuen, and
  Zimmermann}]{bbchallenge2025bb5}
{The bbchallenge Collaboration}, Blanchard J, Briggs D, et~al (2025)
  Determination of the fifth {Busy Beaver} value. arXiv preprint
  arXiv:2509.12337

\bibitem[{{The Linux man-pages project}(2026)}]{manpages:posixfadvise}
{The Linux man-pages project} (2026) posix\_fadvise(2): predeclare an access
  pattern for file data. Linux man-pages 6.19, February 8, 2026,
  \url{https://man7.org/linux/man-pages/man2/posix_fadvise.2.html}, accessed
  October 18, 2026

\bibitem[{Van~Hirtum et~al.(2024)Van~Hirtum, De~Causmaecker, Goemaere, Kenter,
  Riebler, Lass, and Plessl}]{vanhirtum2024d9}
Van~Hirtum L, De~Causmaecker P, Goemaere J, et~al (2024) A computation of the
  ninth {D}edekind number using {FPGA} supercomputing. ACM Transactions on
  Reconfigurable Technology and Systems 17(3):40:1--40:28.
  \doi{10.1145/3674147},
  {\href{https://arxiv.org/abs/2304.03039}{{arXiv:2304.03039}}}

\bibitem[{Wang et~al.(2023)Wang, Zhang, Wei, Wang, Wu, and Luo}]{wang2023sdc}
Wang S, Zhang G, Wei J, et~al (2023) Understanding silent data corruptions in a
  large production {CPU} population. In: Proceedings of the 29th Symposium on
  Operating Systems Principles (SOSP '23), pp 216--230,
  \doi{10.1145/3600006.3613149}

\bibitem[{Watson and Hastings(1966)}]{watson1966selfchecked}
Watson RW, Hastings CW (1966) Self-checked computation using residue
  arithmetic. Proceedings of the IEEE 54(12):1920--1931.
  \doi{10.1109/PROC.1966.5275}

\bibitem[{Yao and Li(2025)}]{nqueens2025gpu}
Yao G, Li Y (2025) High-performance {N}-queens solver on {GPU}: Iterative {DFS}
  with zero bank conflicts. arXiv preprint arXiv:2511.12009

\bibitem[{Zhou and Hansen(2004)}]{zhou2004sdd}
Zhou R, Hansen EA (2004) Structured duplicate detection in external-memory
  graph search. In: Proceedings of the 19th National Conference on Artificial
  Intelligence (AAAI-04). AAAI Press, pp 683--688,
  \urlprefix\url{https://cdn.aaai.org/AAAI/2004/AAAI04-108.pdf}

\end{thebibliography}
